\documentclass[%
 reprint,
 superscriptaddress,
 amsmath,amssymb,
 aps,
]{revtex4-2}
\usepackage{booktabs}
\usepackage{xcolor}
\usepackage{graphicx}
\usepackage{dcolumn}
\usepackage{bm}
\usepackage{zref-savepos}
\usepackage[T1]{fontenc}
\usepackage{multirow}
\usepackage{enumitem}
\usepackage[colorlinks=true,citecolor=blue,filecolor=blue,linkcolor=blue,urlcolor=blue]{hyperref}
\newcommand{\dd}{\mathrm{d}}
\newcommand{\me}{m_e}
\newcommand{\mc}{m_\chi}
\newcommand{\Mbar}{\overline{|\mathcal M|^2}}
\newcommand{\slsh}[1]{\not\!#1}

\begin{document}

\preprint{APS/123-QED}

\title{Projected Sensitivities to New Physics in RELICS with Electronic Recoils}

\date{\today}

\newcommand{\tsinghuaphy}{\affiliation{Department of Physics \& Center for High Energy Physics, Tsinghua University, Beijing 100084, China}}
\newcommand{\tsinghuakeylab}{\affiliation{State Key Laboratory of Low-Dimensional Quantum Physics, Tsinghua University, Beijing 100084, China}}
\newcommand{\tsinghuaephy}{\affiliation{Key Laboratory of Particle and Radiation Imaging (Ministry of Education) \& Department of Engineering Physics, Tsinghua University, Beijing 100084, China}}
\newcommand{\ustc}{\affiliation{State Key Laboratory of Particle Detection and Electronics, University of Science and Technology of China, Hefei 230026, China}}
\newcommand{\ustcimp}{\affiliation{
		Department of Modern Physics, University of Science and Technology of China, Hefei 230026, China}}
\newcommand{\westlake}{\affiliation{School of Science, Westlake University, Hangzhou 310030, China}}
\newcommand{\sysuphy}{\affiliation{School of Physics, Sun Yat-sen University, Guangzhou 510275, China}}
\newcommand{\sysuifcen}{\affiliation{Sino-French Institute of Nuclear Engineering and Technology, Sun Yat-sen University, Zhuhai 519082, China}}
\newcommand{\cuhk}{\affiliation{School of Science and Engineering, The Chinese University of Hong Kong (Shenzhen), Shenzhen, Guangdong, 518172, China}}
\newcommand{\buaasp}{\affiliation{School of Physics, Beihang University, Beijing 100083, China}}
\newcommand{\buaalab}{\affiliation{Beijing Key Laboratory of Advanced Nuclear Materials and Physics, Beihang University, Beijing 100191, China}}
\newcommand{\sanmen}{\affiliation{CNNC Sanmen Nuclear Power Company, Zhejiang 317112, China}}

\author{Yuyong~Yue}\sysuifcen
\author{Huayu~Dai}\cuhk
\author{Chang~Cai}\tsinghuaphy
\author{Jiangyu~Chen}\sysuifcen
\author{Rundong~Fang}\email[Corresponding author: ]{rundongfang@buaa.edu.cn}\thanks{Now at Peking University}\buaasp
\author{Fei~Gao}\tsinghuaphy\tsinghuakeylab
\author{Hongrui~Gao}\tsinghuaphy
\author{Jingfan~Gu}\tsinghuaphy
\author{Jiheng~Guo}\buaasp
\author{Xiaoran~Guo}\ustc\ustcimp
\author{Xu~Han}\tsinghuaphy
\author{Yanzhou~Hao}\tsinghuaphy
\author{Zhen~Hu}\tsinghuaphy
\author{Yang~Lei}\tsinghuaphy
\author{Kaihang~Li}\tsinghuaphy
\author{Shengchao~Li}\westlake
\author{Siyin~Li}\westlake
\author{Yuechen~Li}\cuhk
\author{Qing~Lin}\ustc\ustcimp
\author{Jiajun~Liu}\sysuphy
\author{Wenchao~Liu}\cuhk
\author{Zhu~Liu}\westlake
\author{Yuanyuan~Ren}\cuhk
\author{Zhaowei~Song}\westlake
\author{Lijun~Tong}\ustc\ustcimp
\author{Yuhuang~Wan}\tsinghuaphy
\author{Jun~Wang}\westlake
\author{Wei~Wang}\sysuphy\sysuifcen
\author{Xiaoping~Wang}\buaasp\buaalab
\author{Xiaoyu~Wang}\westlake
\author{Yuehuan~Wei}\sysuifcen
\author{Xiang~Xiao}\sysuphy
\author{Lingfeng~Xie}\tsinghuaphy
\author{Jijun~Yang}\westlake
\author{Litao~Yang}\tsinghuaephy
\author{Jingqiang~Ye}\email[Corresponding author: ]{yejingqiang@cuhk.edu.cn}\cuhk
\author{Jiachen~Yu}\ustc\ustcimp
\author{Qian~Yue}\tsinghuaephy
\author{Tianyuan~Zha}\cuhk
\author{Honghui~Zhang}\cuhk
\author{Zhicai~Zhang}\tsinghuaephy
\author{Yifei~Zhao}\tsinghuaphy

\collaboration{RELICS Collaboration}
\thanks{\emph{Collaboration email: } relics@tsinghua.edu.cn}
\noaffiliation             

\begin{abstract}
We investigate the projected sensitivity of the REactor neutrino LIquid xenon Coherent Scattering experiment (RELICS) to physics beyond the Standard Model through electronic recoils. The intense reactor antineutrino and photon fluxes enable searches for neutrino magnetic moment, millicharged particles, axion-like particles (ALPs), and dark photons. We model the relevant signal spectra and backgrounds and incorporate detector efficiency and energy resolution into a binned profile-likelihood analysis. For a nominal exposure of about 5 kg$\cdot$yr, the projected median sensitivity of 90\% confidence-level upper limit on neutrino magnetic moment is $5.6\times10^{-11}\,\mu_\mathrm{B}$, while the sensitivity to the millicharged-particle charge reaches approximately $3.4\times10^{-6}\,e$ at low masses. At higher recoil energies, the projected sensitivities to the ALP–photon and ALP–electron couplings reach $1.6\times10^{-5}\,\mathrm{GeV}^{-1}$ and $1.2\times10^{-7}$, respectively, in their most sensitive mass regions. We also evaluate ALP production through nuclear transitions, constraining products of nucleon and electromagnetic couplings. For dark photons with masses between 1 keV and 1 MeV, the projected kinetic-mixing limits span $(1.4-2.9)\times10^{-5}$. These results establish the electronic-recoil channel as a complementary probe of neutrino electromagnetic properties and reactor-produced hidden-sector particles, extending the physics reach of RELICS beyond coherent elastic neutrino–nucleus scattering.
\end{abstract}

\maketitle

\section{Introduction}
\label{sec:intro}
The Standard Model (SM) of particle physics has been remarkably successful, yet its inability to explain neutrino masses, dark matter, and the baryon asymmetry of the universe motivates extensive searches for Beyond the Standard Model (BSM) physics. Liquid xenon (LXe) time projection chambers (TPCs) have emerged as leading detectors in this frontier due to their large homogeneous target mass, excellent self-shielding, and low energy thresholds. While dual-phase LXe TPCs like XENONnT, PandaX-4T, and LZ are primarily optimized for dark matter direct detection, they have successfully utilized their electronic-recoil (ER) datasets to constrain neutrino electromagnetic properties and hidden-sector particles~\cite{XENON:2022ltv, PandaX:2024cic, LZ:2025zpw}. 

These achievements highlight the versatility of xenon-based detectors as platforms for probing both SM neutrino properties and new physics scenarios.

The REactor neutrino LIquid xenon Coherent Scattering experiment~(RELICS) is a reactor-based neutrino experiment whose primary objective is to investigate coherent elastic neutrino–nucleus scattering (CE$\nu$NS) using a dual-phase liquid xenon time projection chamber~(TPC). Its electronic-recoil channel provides complementary sensitivity to neutrino electromagnetic properties and hypothetical particles produced in the reactor. In this work, we investigate the projected sensitivity to BSM physics using the ER channel of RELICS-10, the initial phase of the program. We define two energy regions of interest: a low-energy recoil (LowER) region, $[1,20]~{\rm keV}_{\rm er}$, optimized for neutrino–electron scattering and signals enhanced at low recoil energies, and a high-energy recoil (HighER) region, $[10,3000]~{\rm keV}_{\rm er}$, which is particularly relevant for absorption-like signatures and broader continuum spectra. In the LowER region, we focus on an effective neutrino magnetic moment (NMM) and millicharged particles (MCPs), which can be produced in the reactor core via interactions of prompt photons with the core materials and subsequently scatter off electrons in the LXe target~\cite{TEXONO:2018nir}. In the HighER region, we study axion-like particles (ALPs) and dark photons (DPs), representative light bosons that can be produced in the reactor and either scatter off or be absorbed by xenon atoms~\cite{AristizabalSierra:2020rom, Koch:1986aq}. These scenarios illustrate the broad discovery potential of the ER channel in RELICS for a variety of well-motivated BSM models.

This work is organized as follows. Section~\ref{sec:relics10} presents the RELICS-10 detector. Section~\ref{sec:signal} describes theoretical models and expected signal spectra for the BSM scenarios considered. Section~\ref{sec:background} details the evaluation of ER background components in RELICS. Section~\ref{sec:sensitivity} presents the statistical methods and the projected sensitivities. Finally, we conclude in Section~\ref{sec:conclusion}.

\section{RELICS-10}
\label{sec:relics10}

RELICS-10 constitutes the first phase of the RELICS program. To accommodate constraints at the reactor site, the collaboration has revised the initial deployment from the originally envisaged RELICS-50~\cite{RELICS:2024opj} configuration to a smaller detector and adopted a phased implementation strategy. This initial phase will establish detector operation, characterize backgrounds in the reactor environment, and develop calibration and analysis methods to guide subsequent phases.

RELICS-10 is planned to operate at the Sanmen Nuclear Power Plant in Zhejiang, China, at a baseline of approximately 25\,m from a reactor core with a thermal power of 3\,GW. The corresponding reactor antineutrino flux is of order \(10^{13}\,\mathrm{cm^{-2}\,s^{-1}}\). In addition to providing the antineutrino source for CE$\nu$NS and neutrino–electron scattering, the reactor offers an intense photon source that can produce hypothetical weakly interacting particles.

The detector contains a cylindrical TPC with a drift region 140\,mm in height and 161\,mm in diameter, corresponding to an active liquid xenon volume of approximately 2.85\,L and an active mass of 8.27\,kg. The total liquid xenon inventory is approximately 31.3\,kg. Top and bottom arrays of 56 Hamamatsu R8520 photomultiplier tubes (PMTs) detect prompt scintillation light\,(S1) and delayed electroluminescence light\,(S2). Ionization electrons drift toward the liquid surface, are extracted into the gas phase, and generate S2 signals through electroluminescence. Field-shaping rings maintain the drift-field uniformity, while an overflow chamber controls the liquid level to support stable electron extraction.

The S1 and S2 signals provide complementary information for event reconstruction and energy measurement. For the CE$\nu$NS search, an ionization-only analysis is envisaged to extend sensitivity to low-energy nuclear recoils~\cite{RELICS:2024opj}. The ER analysis considered in this work broadens the physics reach of RELICS-10 to neutrino electromagnetic properties and reactor-produced particles. The detector response, event-selection efficiency, and residual backgrounds are incorporated into the sensitivity analysis presented in the following sections.

\begin{figure}[!h]
    \centering
    \includegraphics[width=0.90\linewidth]{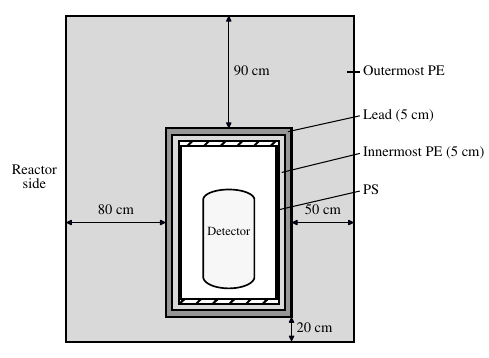}
    \caption{Vertical cross-section of the shielding and detector system along the reactor direction. The outermost PE thicknesses are 90\,cm (top), 80\,cm (reactor side), 50\,cm (other lateral sides), and 20\,cm (bottom). The middle 5-cm lead layer and the innermost 5-cm PE layer are indicated. The PS muon veto layer (2\,cm on lateral sides, 4\,cm on top and bottom) encloses the detector. The $20\,\mathrm{cm}\times20\,\mathrm{cm}$ pipeline penetrations located on the side opposite to the reactor, as well as the external container and circulation systems, are omitted for visual clarity.}
    \label{fig:shielding_layout}
\end{figure}

The RELICS detector is designed to operate on the surface without overburden. To accommodate the spatial constraints at the reactor site, a compact solid shielding system is adopted, replacing the massive water tank in the initial design~\cite{RELICS:2024opj}. As illustrated in Fig.~\ref{fig:shielding_layout}, the shielding consists of an asymmetric three-layer structure. The outermost polyethylene (PE) layer acts as a neutron moderator, with asymmetric thicknesses tailored to external sources: 90\,cm on the top for cosmic-ray-induced backgrounds, and 80\,cm on the reactor side for reactor-induced backgrounds. The other lateral sides and bottom have thicknesses of 50\,cm and 20\,cm, respectively, balancing the lower background flux against laboratory space constraints. The middle layer is a uniform 5-cm-thick lead layer to attenuate gamma rays from both the external environment and the outer PE layer. The innermost layer is a 5-cm-thick PE layer to absorb secondary low-energy particles from the lead. An active muon veto composed of polystyrene-based plastic scintillator (PS) layers (2\,cm thick on the lateral sides and 4\,cm on the top and bottom) encloses the detector inside this passive shielding. These dimensions were optimized to maximize background reduction within the available space.

\section{Signal}
\label{sec:signal}

\subsection{General signal analysis framework}
\label{sec:general_signal} 

The signal analysis in this work follows a common framework that
connects particle production in the reactor to the observable ER signals in the RELICS detector.
Depending on the underlying new-physics scenario, the relevant
particles originate either directly from reactor processes or from
interactions of the intense reactor photon flux with the surrounding
material. They subsequently propagate from the reactor core to the
detector and generate ER signals through scattering, absorption, or
decay.

For the scenarios considered in this work, the signal production can
be broadly classified into three categories. First, reactor
antineutrinos directly provide the incident flux for
neutrino-electron scattering, including both the SM
contribution and a possible contribution from an effective NMM. Second, MCPs, ALPs, and DPs can be produced through
interactions of reactor photons with charged particles or nuclei in
the reactor fuel. Finally, ALPs coupled to nucleons can also be
produced in nuclear transitions associated with neutron capture and
nuclear de-excitation. In the following, we introduce the common
ingredients entering these signal calculations, while the
model-dependent production and detection processes are specified in
Sec.~\ref{sec:signal_models}.

For new particles produced by the continuous reactor photon spectrum,
we start from the prompt photon spectrum generated in the reactor
core, parameterized as~\cite{bechteler1984spectrum}
\begin{equation}
    \frac{d\Phi_\gamma^{0}}{dE_\gamma}
    =
    \frac{5.8\times10^{17}}{\mathrm{MeV\,s}}
    \left(\frac{P}{\mathrm{MW}}\right)
    \exp\left(-\frac{E_\gamma}{0.91~\mathrm{MeV}}\right),
    \label{eq:prompt_photon_flux}
\end{equation}
where $P$ is the reactor thermal power and $E_\gamma$ is the photon 
energy.  This parameterization has been widely used in previous
reactor searches~\cite{Koch:1986aq, Faissner:1992ny, Altmann:1995bw, Park:2017prx, Danilov:2018bks, TEXONO:2018nir, AristizabalSierra:2020rom, Papoulias:2022hyd, Smirnov:2021wgi, CONNIE:2024off, NEON:2024kwv} for light weakly coupled particles and is adopted
here to facilitate comparison with previous studies. This parameterization is valid for $E_\gamma \gtrsim 0.2$ MeV, thus we apply a 0.2 MeV cut to the prompt photon spectrum.

As photons propagate through the reactor core, secondary photons
can be generated through Compton scattering,
$\gamma e^- \to \gamma e^-$. We include these secondary photons
iteratively. Given the photon spectrum after the $(i-1)$-th
scattering, the contribution generated by the $i$-th scattering is
obtained as~\cite{Du:2023zlt, Demidov:2025qte, Ai:2026cgp}
\begin{equation}
    \frac{d\Phi_\gamma^{i}}{dE_\gamma}
    =
    \int dE_\gamma'
    \frac{d\Phi_\gamma^{i-1}}{dE_\gamma'}
    \frac{1}{\sigma_{\rm tot}(E_\gamma')}
    \frac{d\sigma_{\rm C}(E_\gamma',E_\gamma)}
         {dE_\gamma},
    \label{eq:secondary_photon_flux}
\end{equation}
where $\sigma_{\rm C}$ denotes the Compton-scattering cross section 
and $\sigma_{\rm tot}$ is the total photon interaction cross section 
in the reactor core. Following previous reactor studies,
we approximate the material in reactor core by uranium when evaluating
the cross section~\cite{AristizabalSierra:2020rom, Berger2010XCOM}. The photon
spectrum entering the new-particle production calculation is then
given by~\cite{Du:2023zlt, Demidov:2025qte, Ai:2026cgp}
\begin{equation}
    \frac{d\Phi_\gamma}{dE_\gamma}
    =
    \sum_{i=0}^{N_s}
    \frac{d\Phi_\gamma^{i}}{dE_\gamma},
    \label{eq:total_photon_flux}
\end{equation}
where the zeroth-order contribution is the prompt spectrum in 
Eq.~(\ref{eq:prompt_photon_flux}). The iteration is terminated once 
the contribution from the $N_s$-th scattering becomes negligible 
compared with the prompt component. The secondary contribution mainly 
enhances the photon flux in the sub-MeV region, while its effect at 
higher energies is small.

For a generic new particle $X$ produced through interactions of
reactor photons with the surrounding material, its differential flux
at the detector can be expressed as
\begin{equation}
    \frac{d\Phi_X}{dE_X}
    =
    \frac{1}{4\pi L^2}
    P_{\rm surv}(E_X)
    \int dE_\gamma\,
    \frac{1}{\sigma_{\rm tot}}
    \frac{d\sigma_{\rm prod}}{dE_X}
    \frac{d\Phi_\gamma}{dE_\gamma},
    \label{eq:generic_X_flux}
\end{equation}
where $L$ is the distance from the reactor core to the detector,
$d\sigma_{\rm prod}/dE_X$ is the differential production cross
section for $X$, and $\mathcal{P}_{\rm surv}$ denotes its survival
probability during propagation. 

For a stable particle, we take
$\mathcal{P}_{\rm surv}=1$. For an unstable particle with mass $m_X$,
momentum $p_X$, and total decay width $\Gamma_X$, the survival
probability is
\begin{equation}
\begin{aligned}
    \mathcal{P}_{\rm surv}(E_X)&=
    \exp\left(
        -\frac{m_X\Gamma_X L}{p_X}
    \right) =
    \exp\left(-\frac{L}{\ell_X}\right), \\
    \ell_X&=\frac{p_X}{m_X\Gamma_X},
    \label{eq:survival_probability}
\end{aligned}
\end{equation}
where $\ell_X$ is the decay length in the laboratory frame.
Equation~(\ref{eq:generic_X_flux}) therefore provides the common
production and propagation framework for MCPs, photon- and
electron-coupled ALPs, and DPs. ALPs produced through nuclear
transitions instead have discrete energy spectra and are treated
separately in Sec.~\ref{sec:signal_models}.

Once the incident particles reach RELICS, they can generate ER
signals through scattering, absorption, or decay. 
For a scattering
process, the differential event spectrum can be written schematically
as
\begin{equation}
    \frac{dS_X^{\rm scat}}{dE_{\rm dep}}
    =
    T N_T
    \int dE_X\,
    \frac{d\Phi_X}{dE_X}
    \frac{d\sigma_{\rm det}(E_X,E_{\rm dep})}
         {dE_{\rm dep}},
    \label{eq:generic_scattering_signal}
\end{equation}
where $T$ is the exposure time, $N_T$ is the number of relevant target
particles in the fiducial volume, and $E_{\rm dep}$ denotes the
energy deposited in the detector. 
For absorption processes, the
corresponding absorption cross section is used. For unstable
particles that decay inside the detector, the event rate is instead
determined by the decay probability within the detector volume.

The relation between the incident-particle energy and the deposited
energy depends on the detection channel. For elastic
particle--electron scattering, as relevant for neutrino magnetic
moments and MCPs, the observable is the electron recoil energy,
$E_{\rm dep}=E_r$. For the ALP and DP channels in which the all of the
final states are visible, we approximate the
total deposited energy by the energy of the incident particle,
$E_{\rm dep}\simeq E_X$. 
Meanwhile, those final states can produce multiple scattering signals in the detector, therefore, we do not use single scattering cut in HighER analysis.
The model-specific production cross
sections, decay widths, detection processes, and resulting ER spectra
are presented in the following subsection and the Appendix.

\subsection{Signal models}
\label{sec:signal_models}

In this section, we apply the general framework introduced in Sec.~\ref{sec:general_signal} to the new-physics scenarios considered in this work. For each scenario, we specify the relevant interaction, identify the dominant production mechanism in the reactor, describe the propagation and detection processes, and derive the corresponding ER signal spectrum in RELICS.

\subsubsection{Neutrino magnetic moment}

Although neutrinos are electrically neutral, they can interact
electromagnetically through a nonzero magnetic moment. The corresponding
effective interaction is described by
\begin{equation}
    \mathcal{L}_{\rm mag}
    =
    -\frac{\mu_{ij}}{2}
    F_{\alpha\beta}
    \bar{\nu}_i \sigma^{\alpha\beta} \nu_j ,
    \label{eq:nmm_lagrangian}
\end{equation}
where $\mu_{ij}$ denotes the neutrino magnetic-moment matrix.
In the SM extended to include massive Dirac neutrinos, the neutrino
magnetic moment is proportional to the neutrino mass and is therefore
extremely small, while significantly larger values can arise in BSM physics~\cite{Lindner:2017uvt, Giunti:2024gec}.

For the short reactor--detector baseline of RELICS, neutrino
oscillation effects are negligible, and we therefore characterize
the magnetic interaction of reactor electron antineutrinos by an
effective magnetic moment $\mu_{\nu_e}$. The corresponding
contribution to elastic antineutrino--electron scattering,
$\bar{\nu}_e e^- \to \bar{\nu}_e e^-$, is given by~\cite{Vogel:1989iv}
\begin{equation}
    \frac{d\sigma_{\rm mag}}{dE_r}
    =
    \alpha \mu_{\nu_e}^2
    \left(
        \frac{1}{E_r}
        -
        \frac{1}{E_\nu}
    \right),
    \label{eq:nmm_xsec}
\end{equation}
where $E_r$ is the electron recoil energy. The characteristic
$1/E_r$ dependence enhances the magnetic-moment contribution at low
recoil energies, making the low-energy ER channel particularly
sensitive to $\mu_{\nu_e}$.

\begin{figure}[!h]
    \centering
    \includegraphics[width=0.9\linewidth]{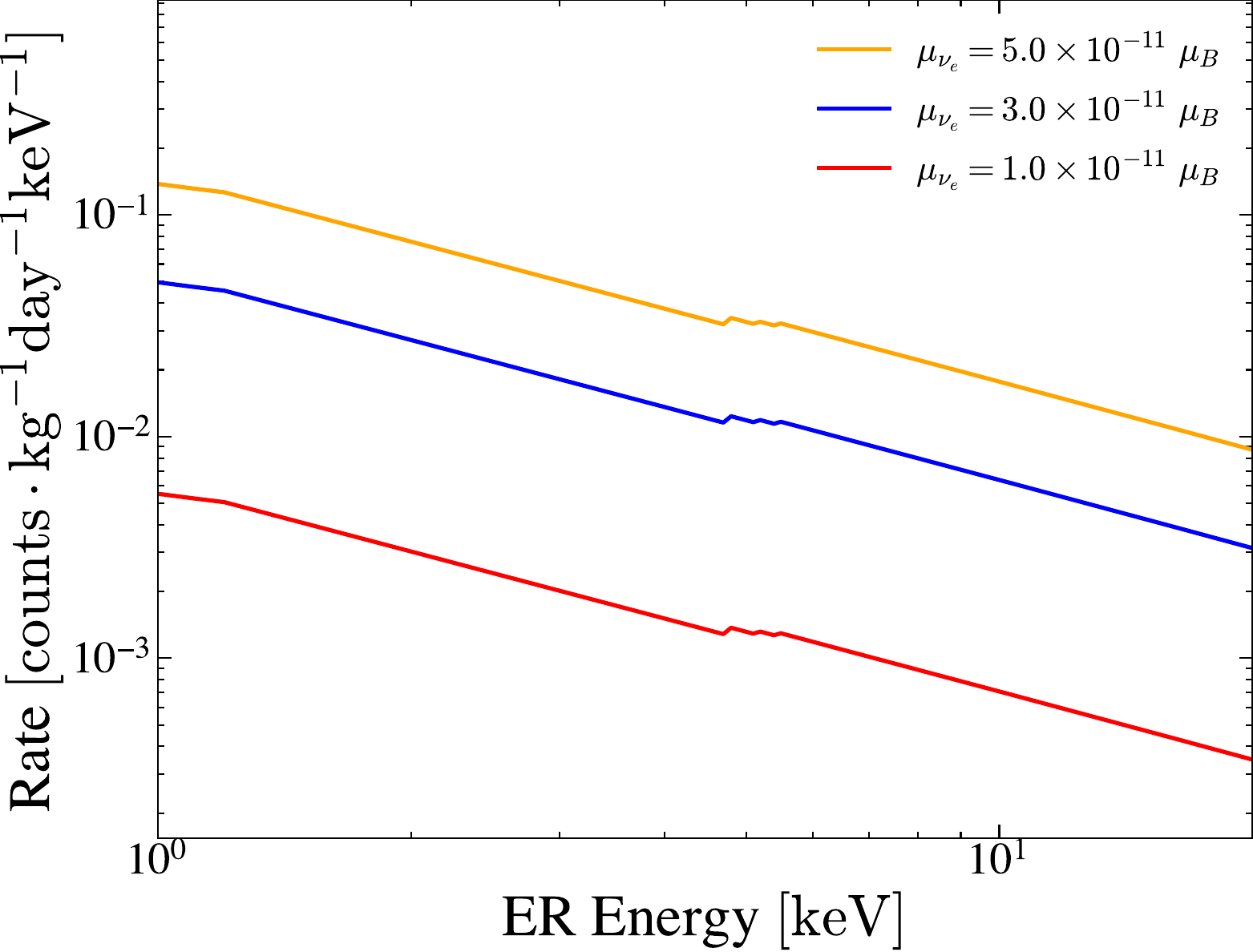}
    \caption{Expected event rate spectra as functions of ER energy for NMM. The NMM spectra are evaluated for assumed $\mu_{\nu_e}=1\times10^{-11}\,\mu_B$ (red), $3\times10^{-11}\,\mu_B$ (blue), and $5\times10^{-11}\,\mu_B$ (orange).
}
    \label{fig:sig_nmm}
\end{figure}

The expected ER spectra for different neutrino magnetic moment scenarios are shown in Fig~\ref{fig:sig_nmm}.
The enhancement of the magnetic-moment contribution toward low
recoil energies motivates the use of the low-energy ER channel in
the NMM search. The signal of NMM is proportional to $\mu^2_{\nu_e}$.

\subsubsection{Millicharged particles}

MCPs are hypothetical particles carrying a small electric charge $\varepsilon e$, with $\varepsilon \ll 1$. Such a small effective charge can arise naturally, for example, through kinetic mixing~\cite{Holdom:1985ag,Holdom:1986eq,Foot:1991kb} or mass mixing~\cite{Kors:2004dx,Cheung:2007ut,Feldman:2007wj}. In this work, we consider a minimal scenario in which the MCP is a Dirac fermion $\chi$ coupled to the SM photon through
\begin{equation}
\mathcal{L}_{\rm MCP}
=
-\varepsilon e A_\mu \bar{\chi}\gamma^\mu\chi ,
\label{eq}
\end{equation}
where $A_\mu$ denotes the electromagnetic field, and $\chi$ is the MCPs.

In the reactor environment, MCPs can be produced in pairs through the photon-induced process
\begin{equation}
\gamma + e^- \rightarrow e^- + \chi + \bar{\chi}.
\end{equation}
The MCP flux at RELICS is obtained using the general photon-induced production framework introduced in Sec.~\ref{sec:signal}, with the corresponding differential production cross section $d\sigma_{\rm prod}/dE_\chi$. Since MCPs are stable over the reactor--detector baseline in the parameter space considered here, we take $\mathcal{P}_{\rm surv}=1$.

An important ingredient of the MCP signal prediction is the
pair-production cross section. Previous reactor studies have employed
an approximate expression for
$\gamma e^- \rightarrow e^-\chi\bar{\chi}$~\cite{TEXONO:2018nir, CONNIE:2024off}.
We instead calculate the differential cross section directly from the
corresponding matrix elements without employing this approximation.
We find that the approximate treatment gives a substantially larger
differential production cross section over the relevant kinematic
region and can therefore overestimate the expected MCP flux and
signal rate. Details of our calculation and a comparison with the
previous approximation are presented in
Appendix~\ref{app:mcp-production}.

After propagating to the detector, MCPs can be detected through elastic scattering with atomic electrons,
\begin{equation}
\chi + e^- \rightarrow \chi + e^- .
\end{equation}
In calculating the signal, we adopt a stepping approximation, assuming that an atomic electron contributes to the scattering rate only if the recoil energy exceeds its binding energy $E_{b_i}$.

For recoil energies above the corresponding electron binding energies, we approximate the target electrons as free and initially at rest. The differential cross section for MCP--electron elastic scattering is then given by~\cite{Magill:2018tbb}
\begin{equation}
\begin{aligned}
\frac{d\sigma_{\rm MCP}}{dE_r}
&=
\frac{\pi\alpha^2\varepsilon^2}
{(E_\chi^2-m_\chi^2)m_e^2E_r^2}
\bigg[
m_e\left(2E_\chi^2+E_r^2\right)
\\
&
-E_r\left(
m_e(2E_\chi+m_e)+m_\chi^2
\right)
\bigg],
\label{eq:MCP-crossSX}
\end{aligned}
\end{equation}
where $E_\chi$ and $m_\chi$ denote the MCP energy and mass, respectively.

\begin{figure}
\centering
\includegraphics[width=0.9\linewidth]{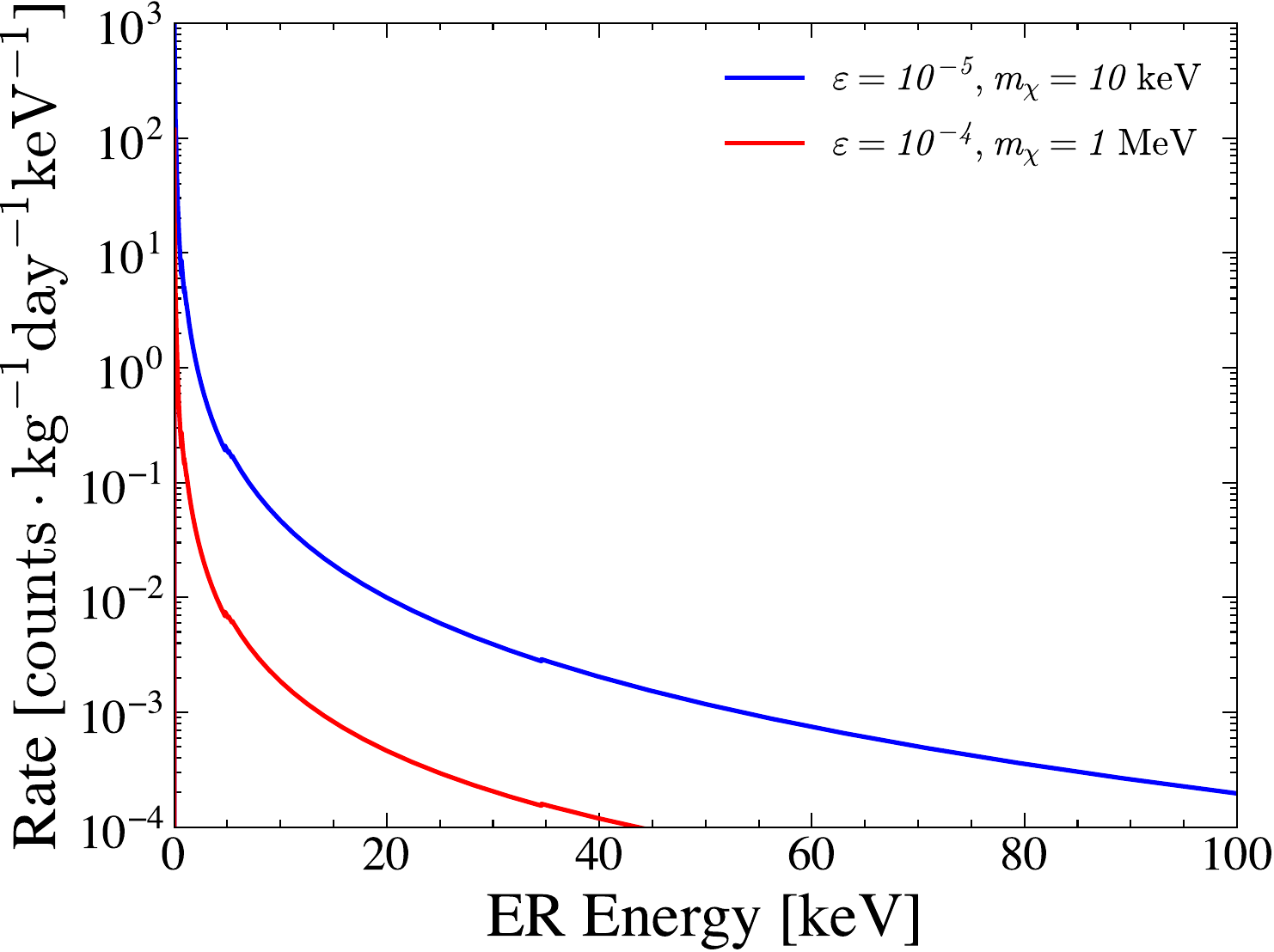}
\caption{
Expected ER spectra from MCP--electron scattering for two benchmark parameter choices: $\varepsilon=10^{-5}$ and $m_\chi=10~{\rm keV}$ (blue), and $\varepsilon=10^{-4}$ and $m_\chi=1~{\rm MeV}$ (red).
}
\label{fig:signal-MCP}
\end{figure}

As shown in Eq.~\eqref{eq:MCP-crossSX}, the MCP--electron scattering cross section exhibits a characteristic $E_r^{-2}$ enhancement at low recoil energies, arising from the $t$-channel photon exchange. Consequently, the MCP-induced ER spectrum increases rapidly toward lower recoil energies, making the low-energy ER channel of RELICS particularly sensitive to MCPs. Fig.~\ref{fig:signal-MCP} shows the expected ER spectra for two representative benchmark parameter choices. The signal of the MCPs is proportional to $\varepsilon^4$.

\subsubsection{Dark photon}

DPs are hypothetical massive gauge bosons associated with an additional $U(1)$ gauge symmetry~\cite{Holdom:1985ag,Holdom:1986eq,Foot:1991kb, Kors:2004dx,Cheung:2007ut,Feldman:2007wj}. They can interact with SM particles through kinetic mixing with the SM photon or through Stueckelberg-type constructions. At low energies, the interaction between a dark photon $A'$ and a SM fermion $f$ can be parameterized as
\begin{equation}
\mathcal{L}_{\rm DP}
=
\epsilon e Q_f A'_\mu \bar{f}\gamma^\mu f ,
\label{eq}
\end{equation}
where $\epsilon$ denotes the effective kinetic-mixing parameter and $Q_f$ is the electric charge of the SM fermion in units of $e$.

In the reactor environment, dark photons can be produced through the Compton-like process
\begin{equation}
\gamma + e^- \rightarrow A' + e^- .
\label{eq}
\end{equation}
The DP flux at RELICS is obtained using the general photon-induced production and propagation framework introduced in Sec.~\ref{sec:signal}. After reaching the detector, dark photons can generate ER signals through inverse Compton-like scattering
\begin{equation}
	A' + e^- \rightarrow \gamma + e^- ,
\end{equation}
absorption which analogous to photoelectric absorption~\cite{Pospelov:2008jk, Bloch:2016sjj}, or decay process
\begin{equation}
	A' \rightarrow e^-e^+ ,
\end{equation}
when $m_{A'} > 2 m_e$.

\begin{figure}
	\centering
	\includegraphics[width=0.9\linewidth]{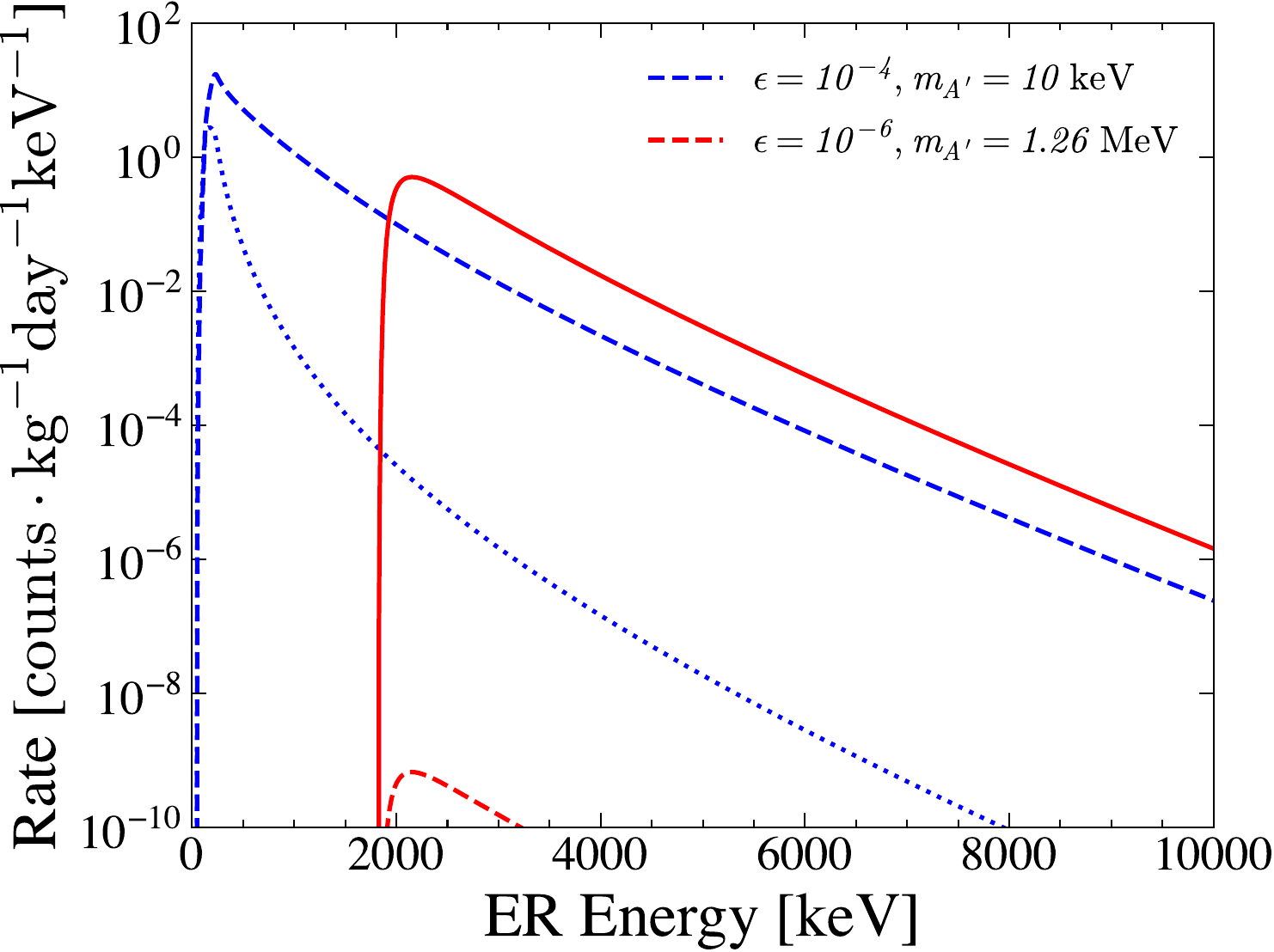}
	\caption{
		Expected ER spectra for dark photons. The solid, dashed, and dotted lines represent the contributions from DP decay, inverse Compton-like scattering, and absorption, respectively. The benchmark parameters are $\epsilon=10^{-4}$ and $m_{A'}=10~{\rm keV}$ (blue), and $\epsilon=10^{-6}$ and $m_{A'}=1.26~{\rm MeV}$ (red).}
	\label{fig:signal-DP}
\end{figure}

Figure~\ref{fig:signal-DP} shows the expected ER spectra for two representative DP benchmark points. For $m_{A'}<2m_e$, the decay into an electron--positron pair is kinematically forbidden, and the signal is dominated by the scattering and absorption channels. 
When $P_{\rm surv} \approx 1$, the signal of the DP is proportional to $\epsilon^4$.
Once $m_{A'}>2m_e$, the $e^-e^+$ decay channel opens and can become the dominant contribution to the observable signal. 
For sufficiently small values of $\epsilon$, the decay length of the DP, $\ell_X$, is much larger than the distance $L$ between the reactor core and the detector. Consequently, the survival probability satisfies $P_{\rm surv}\approx 1$, and the signal retains its $\epsilon^4$ scaling. In contrast, for larger values of $\epsilon$, the signal becomes increasingly suppressed due to the reduced survival probability of the DPs.

\subsubsection{Axion-like particles}

ALPs are well-motivated extensions of the SM. The QCD axion was originally introduced as a dynamical solution to the strong CP problem~\cite{Peccei:1977hh,Peccei:1977ur,Weinberg:1977ma,Wilczek:1977pj}. More generally, light pseudoscalar particles with similar properties arise naturally in a broad class of BSM theories~\cite{Witten:1984dg} and are commonly referred to as ALPs.

In this work, we consider ALP interactions with photons, electrons, and nucleons. The relevant interaction Lagrangians are
\begin{equation}
\begin{aligned}
\mathcal{L}_{\rm int} &= \frac{1}{4} g_{a\gamma\gamma}  a \tilde{F}^{\mu\nu} F_{\mu\nu}\qquad &(\text{ALP-photon}),\\
\mathcal{L}_{\rm int} &= i  g_{aee} a \bar{e}\gamma^{5} e \qquad &(\text{ALP-electron}),\\
\mathcal{L}_{\rm int} &=  i a \bar{N} \gamma^{5} (g^{(0)}_{ann} + \tau_3 g^{(1)}_{ann}) N\qquad &(\text{ALP-nucleon}),
\end{aligned}
\end{equation}
where $a$ denotes the ALP field, $F_{\mu\nu}$ is the electromagnetic field-strength tensor, and $e$ and $N$ denote the electron and nucleon fields, respectively. The parameters $g_{ann}^{(0)}$ and $g_{ann}^{(1)}$ denote the isoscalar and isovector ALP--nucleon couplings.

For the photon- and electron-coupled scenarios, ALPs are produced from the continuous reactor photon spectrum, and their fluxes at RELICS are evaluated using the general production and propagation framework introduced in Sec.~\ref{sec:signal}. The ALP--photon and ALP--electron couplings are considered separately, i.e., we set $g_{aee}=0$ when studying $g_{a\gamma\gamma}$ and vice versa. In contrast, ALPs coupled to nucleons are produced through nuclear transitions and therefore exhibit discrete energy spectra. These three scenarios are discussed separately below.

For a nonzero ALP-photon coupling $g_{a\gamma\gamma}$, ALPs can be produced in the reactor through the Primakoff process~\cite{Aloni:2019ruo, AristizabalSierra:2020rom},
\begin{equation}
	\gamma + N \rightarrow a + N ,
	\label{eq}
\end{equation}
where $N$ denotes a nucleus in the reactor fuel.
Then, at RELICS, photon-coupled ALPs can be detected through the inverse Primakoff process,
\begin{equation}
	a+N\rightarrow\gamma+N,
\end{equation}
and the decay process,
\begin{equation}
a\rightarrow\gamma\gamma.
\end{equation}

\begin{figure}
	\centering
	\includegraphics[width=0.9\linewidth]{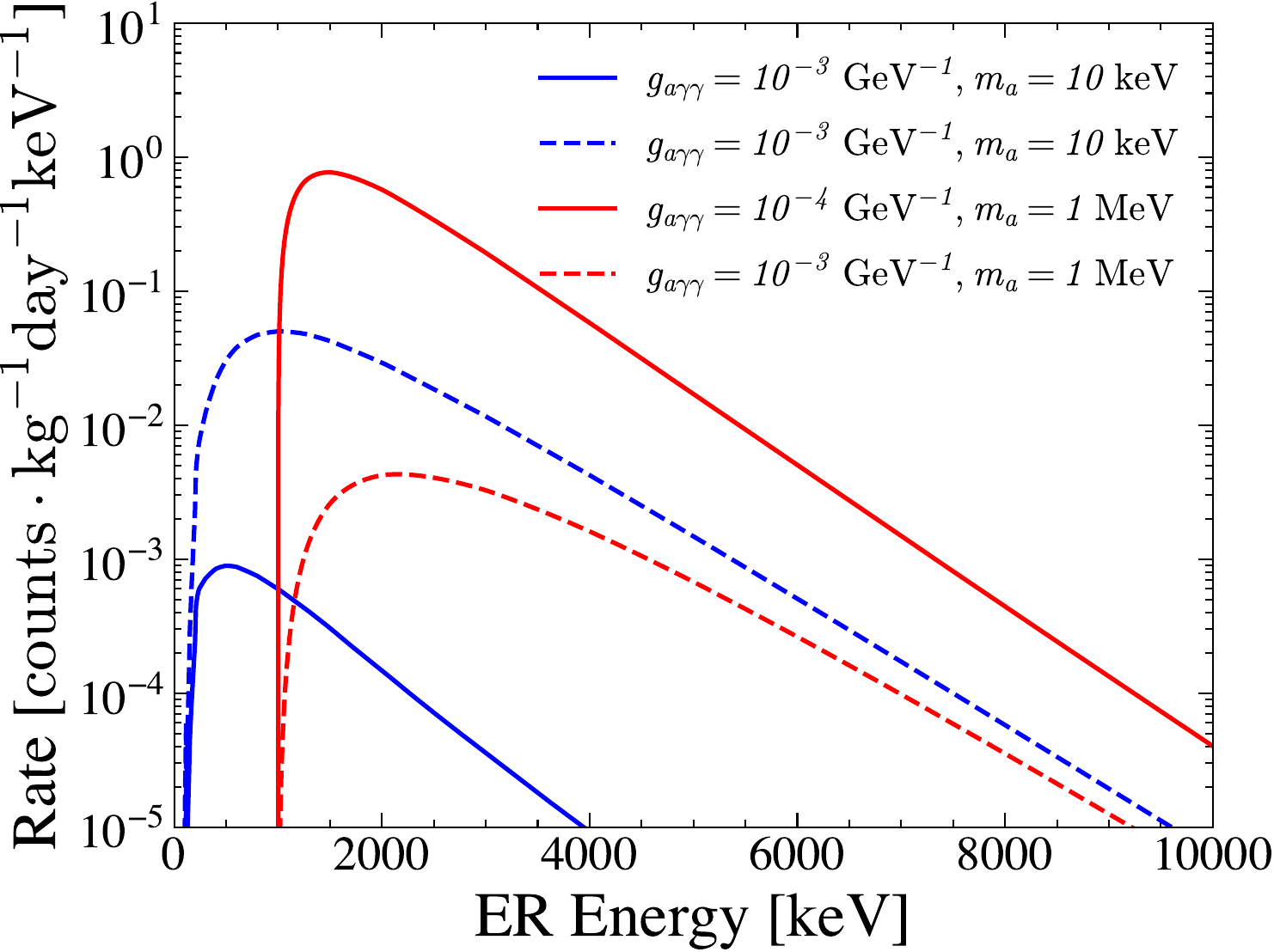}
	\caption{
		Expected ER spectra for ALPs coupled to photons. The solid and dashed lines represent the contributions from ALP decay and inverse Primakoff scattering, respectively. The ALP masses are $m_a=10~{\rm keV}$ (blue) and $m_a=1~{\rm MeV}$ (red). For the red solid curve, $g_{a\gamma\gamma}=10^{-4}~{\rm GeV}^{-1}$, while $g_{a\gamma\gamma}=10^{-3}~{\rm GeV}^{-1}$ is used for the other curves.
	}
	\label{fig:ALP-photon}
\end{figure}

Fig.~\ref{fig:ALP-photon} shows the expected ER spectra from inverse Primakoff scattering and ALP decay. For the benchmark choices shown, the inverse Primakoff process provides the dominant contribution at small ALP masses, whereas the decay contribution increases rapidly with $m_a$ and becomes dominant at masses of order $0.1~{\rm MeV}$ and above.
The dependence between the signal and the coupling constant is similar to the DP case.

For a nonzero ALP--electron coupling $g_{aee}$, ALPs can be produced in the reactor through the Compton-like process~\cite{Brodsky:1986mi, AristizabalSierra:2020rom}
\begin{equation}
	\gamma+e^-\rightarrow a+e^- .
	\label{eq}
\end{equation}
At the detector, electron-coupled ALPs can generate ER signals through the axioelectric~\cite{Dimopoulos:1986mi, Avignone:1988bv, Pospelov:2008jk, Derevianko:2010kz, AristizabalSierra:2020rom} and inverse Compton-like processes,
\begin{equation}
\begin{aligned}
a+e^-+N\rightarrow e^-+N\\
a+e^-\rightarrow \gamma+e^-.
\end{aligned}
\end{equation}
Meanwhile, when $m_a\geq2m_e$, the decay channel
\begin{equation}
	a\rightarrow e^+e^-,
\end{equation}
will be kinematically accessible. Above this threshold, the decay contribution can rapidly become the dominant signal channel.

\begin{figure}
	\centering
	\includegraphics[width=0.9\linewidth]{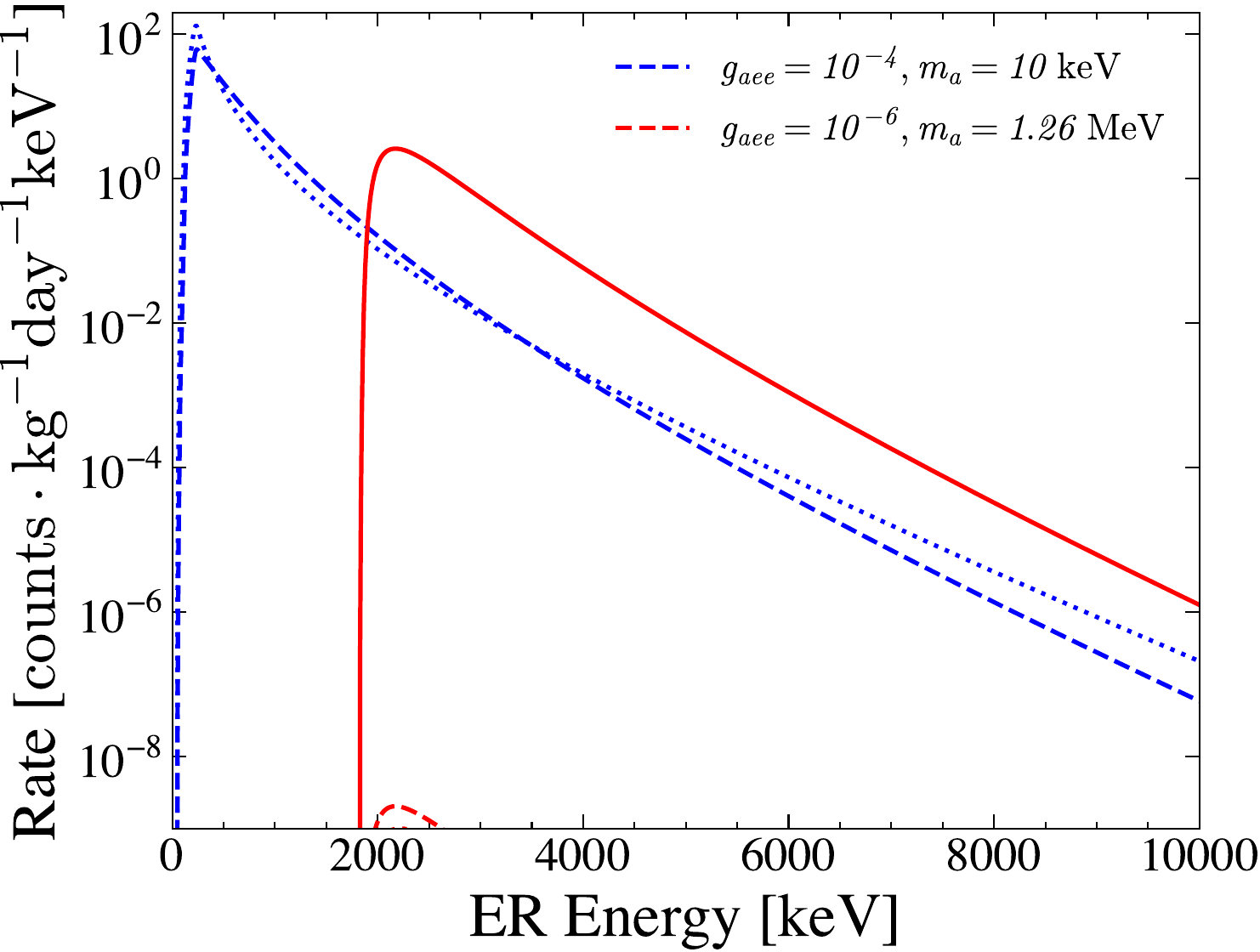}
	\caption{
		Expected ER spectra for ALPs coupled to electrons. The solid, dashed, and dotted lines represent the contributions from ALP decay, inverse Compton-like scattering, and the axioelectric process, respectively. The benchmark parameters are $g_{aee}=10^{-4}$ and $m_a=10~{\rm keV}$ (blue), and $g_{aee}=10^{-6}$ and $m_a=1.26~{\rm MeV}$ (red).
	}
	\label{fig:signal-ALP-electron}
\end{figure}

Figure~\ref{fig:signal-ALP-electron} shows the expected ER spectra from the axioelectric, inverse Compton-like, and decay channels. For $m_a<2m_e$, where the $e^+e^-$ decay channel is closed, the axioelectric and inverse Compton-like contributions can be comparable, with their relative importance depending on the ALP energy. In particular, the axioelectric process is more important at low energies, whereas inverse Compton-like scattering becomes comparable to or larger than the axioelectric contribution at higher energies. For $m_a>2m_e$, the decay contribution can dominate over the scattering and absorption channels.

In contrast to the photon- and electron-coupled scenarios discussed above, ALPs coupled to nucleons can be produced through nuclear transitions in the reactor. We consider ALP emission associated with neutron capture~\cite{Donnelly:1978ty, Barroso:1981bp, TEXONO:2006spf},
\begin{equation}
	n+(Z,A)\rightarrow(Z,A+1)+\gamma/a,
\end{equation}
and nuclear de-excitation,
\begin{equation}
	(Z,A)^*\rightarrow(Z,A)+\gamma/a.
\end{equation}
Following Ref.~\cite{TEXONO:2006spf}, the nuclear transitions included in our analysis and their corresponding photon yields are summarized in Table~\ref{table:ALP_nucleon_production}.

\begin{table}
	\caption
	{
		A summary of magnetic transitions and their estimated photon yields per fission at a typical 2.9~GW power reactor. The data is take from Ref.~\cite{TEXONO:2006spf}.}
	\begin{tabular}{lccc}
		\hline
		Channel & $\rm{E _{\gamma}} (keV)$  
		& Transitions & {$\Phi_{\gamma}$} (fission$^{-1}$)\\  
		\hline
		p(n,$\gamma$)d & 2230 & Isovector M1 & 0.25  \\ 
		\hline
		$^{10}$B(n,$\alpha$)$^{7}$Li$^*$ & 478 & 
		M1 $(\frac{1}{2}^{-}) \to (\frac{3}{2}^{-})$ & 0.28 \\ 
		\hline
		$^{91}$Y$^*$ & 555 & 
		M4 $(\frac{9}{2}^{+}) \to (\frac{1}{2}^{-})$ & 0.024  \\
		\hline
		$^{97}$Nb$^*$ & 743 & 
		M4 $(\frac{1}{2}^{-}) \to (\frac{9}{2}^{+})$ & 0.055  \\
		\hline
		$^{135}$Xe$^*$ & 526 & 
		M4 $(\frac{11}{2}^{-}) \to (\frac{3}{2}^{+})$ & 0.0097  \\
		\hline
		$^{137}$Ba$^*$ & 662 & 
		M4 $(\frac{11}{2}^{-}) \to (\frac{3}{2}^{+})$ & 0.0042  \\
		\hline
	\end{tabular}
	\label{table:ALP_nucleon_production}
\end{table} 

\begin{figure}
	\centering
	\includegraphics[width=0.9\linewidth]{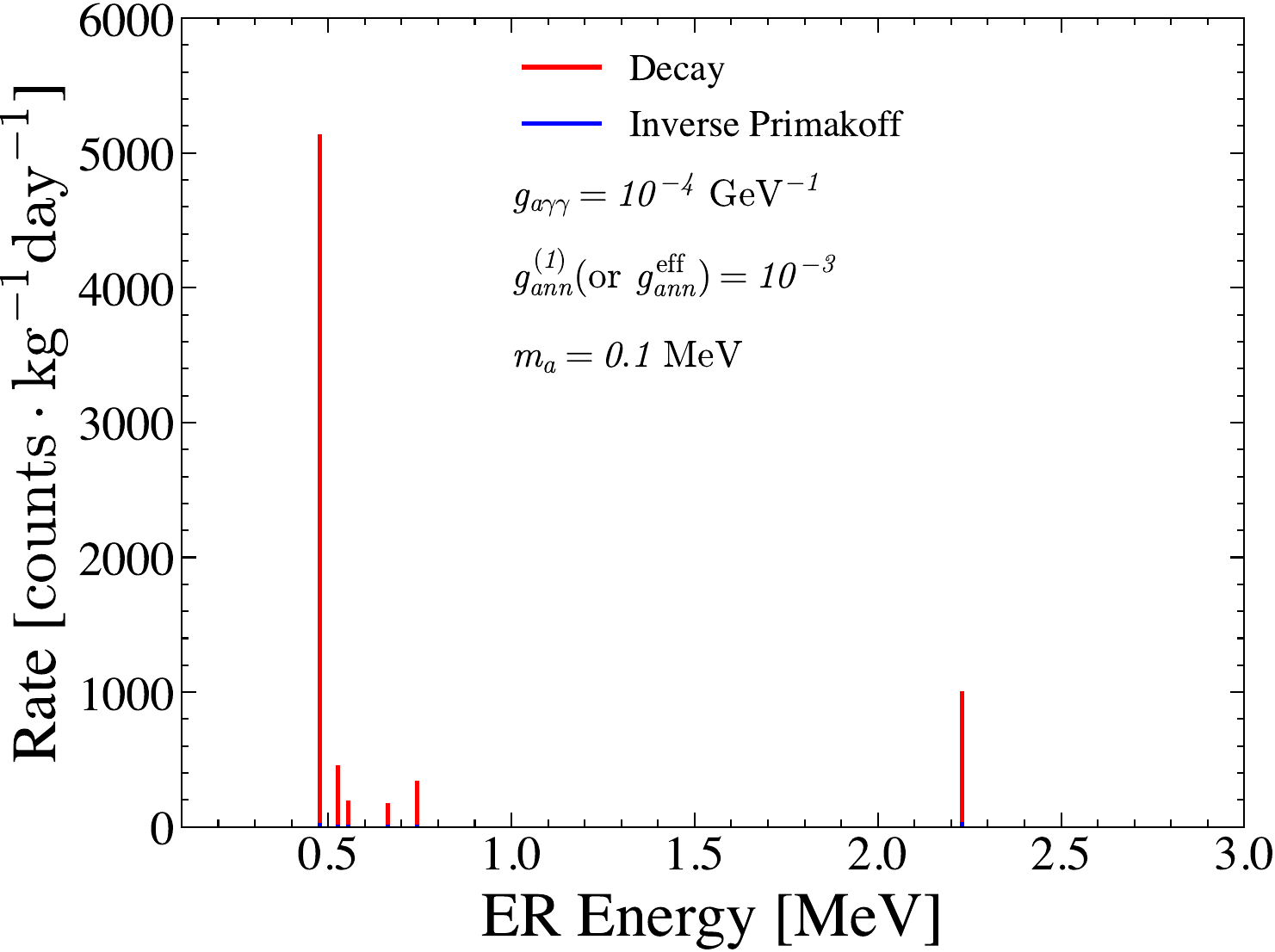}
    \includegraphics[width=0.9\linewidth]{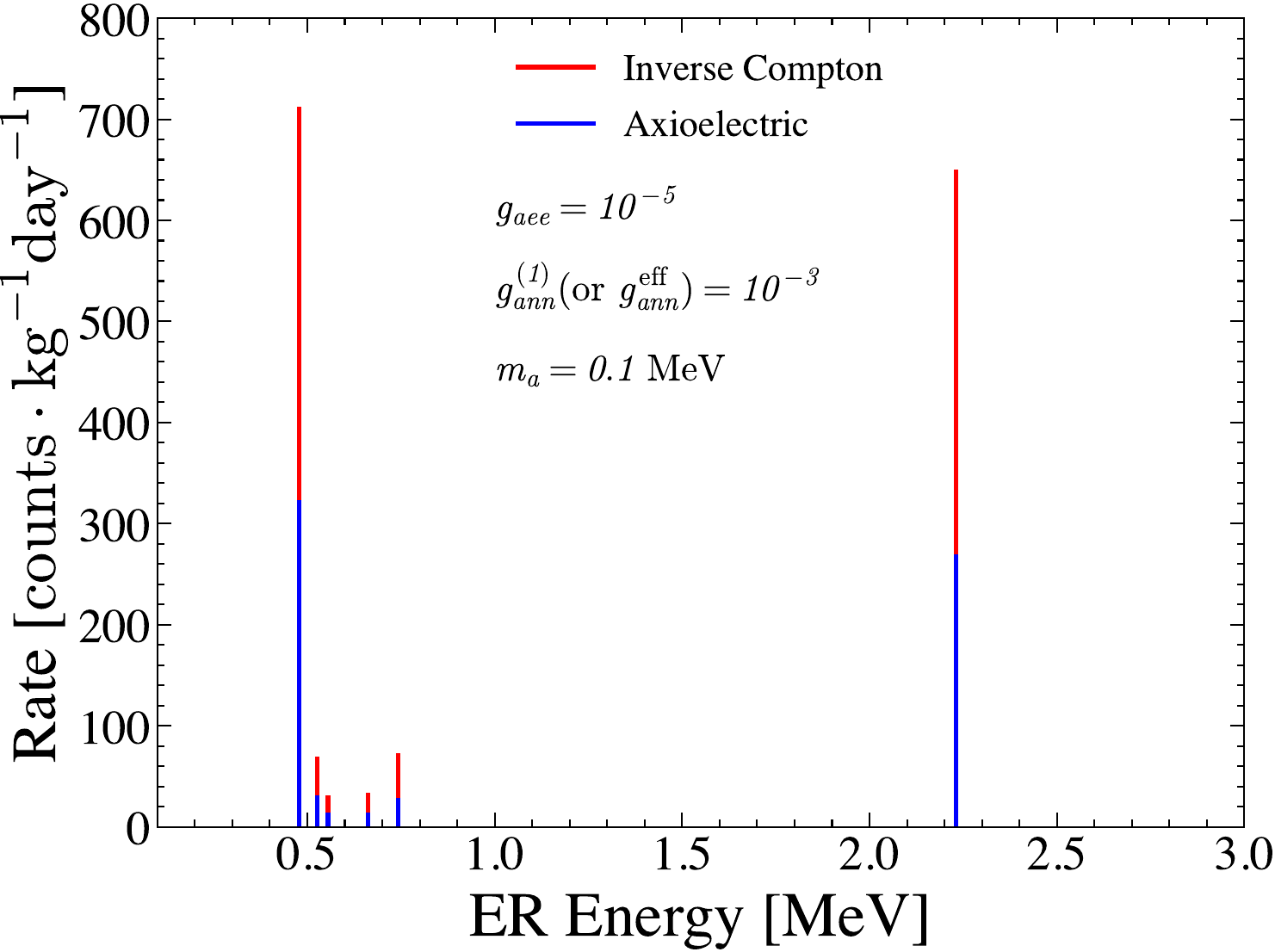}
	\caption{
		Expected ER spectra for ALP-nucleon coupling. The parameters are chosen to be $m_a = 0.1$ MeV, $g_{a nn} = 10^{-3}$.
        Upper panel: detecting the ALP through ALP-photon coupling, the red (blue) lines represent the signals from decay (inverse Primakoff) process. Here we take $g_{a\gamma\gamma} = 10^{-4}\ {\rm GeV}^{-1}$, and $g_{aee} = 0$.
        Lower panel: detecting the ALP through ALP-electron coupling, the red (blue) lines represent the signals from inverse Compton-like (axioelectric) process. Here we take $g_{a\gamma\gamma} = 0$, and $g_{aee} = 10^{-5}$.
        }
	\label{fig:signal-ALP_gann}
\end{figure}

The elements in the reactor core are different from that of target, which strongly depress the ALP absorption. Therefore, we still rely on the ALP-photon or ALP-electron coupling during detection.
Fig.~\ref{fig:signal-ALP_gann} shows the expected ER spectra ALP-nucleon coupling. We can find that the signals have a discrete spectrum rather than a continuous spectrum. The signal is proportional to $g^2_{a nn} g^2_{a\gamma\gamma}$ or $g^2_{a nn} g^2_{aee}$ for $P_{\rm surv} \approx 1$.

\section{Backgrounds}
\label{sec:background}

The ER background limits the sensitivity of the new-physics searches in the ER channel. As described in Sec.~\ref{sec:relics10}, the RELICS detector is designed to operate on the surface and is protected by a dedicated solid shielding system and an active PS muon veto. To evaluate the ER background, dedicated Monte Carlo~(MC) simulations are performed using the RelicsSim framework, which is built upon the Geant4-based BambooMC toolkit~\cite{RELICS:2024opj,Chen:2021asx}.

Both the LowER and HighER regions of interest (ROIs), as defined in Sec.~\ref{sec:intro}, are considered in this work. For all backgrounds evaluated via MC simulations, the quoted uncertainties are statistical only; the SM elastic neutrino--electron scattering (E$\nu$ES) contribution is obtained from a theoretical calculation and has no assigned statistical uncertainty. Several selection criteria are applied to the simulated data. The muon veto is a global selection applied to data; in the MC simulations it is explicitly applied only to the muon-induced sample, while its effect on other backgrounds is neglected because the veto dead time is small (see Sec.~\ref{sec:background:muon}).

\begin{figure}
    \centering
    \includegraphics[width=0.9\linewidth]{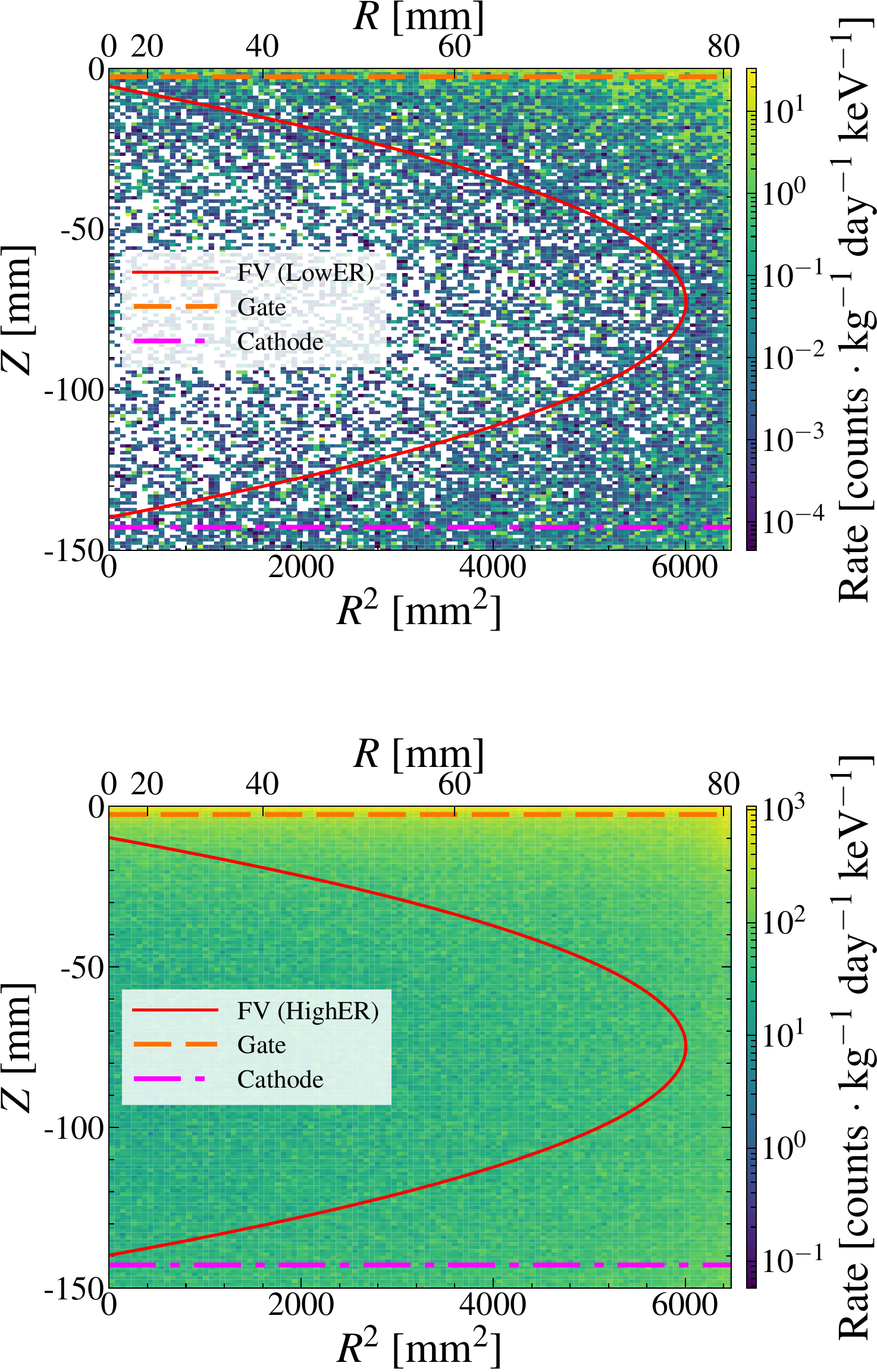}
    \caption{Spatial distributions of the combined ER background from environmental gamma rays, lead shielding, other materials, CRNs, and cosmic-ray muons in the active LXe volume for the LowER and HighER regions. All analysis cuts except the FV selection have been applied, including the muon veto. The red contours indicate the boundaries of the optimized ellipsoidal FVs, corresponding to masses of \(4.91\,\mathrm{kg}\) (LowER) and \(4.46\,\mathrm{kg}\) (HighER). The vertical coordinate $Z = 0$ denotes the liquid xenon surface, and the radial coordinate $R$ extends from the TPC axis to the lateral wall.}
    \label{fig:ER_distribution}
\end{figure}

\begin{enumerate}[label=(\roman*)]
    \item Fiducial volume (FV): To suppress the spatially nonuniform background near the TPC boundaries, independent ellipsoidal FV cuts are optimized for the LowER and HighER regions. Following the approach in Ref.~\cite{PANDA-X:2024dlo}, the optimization assumes unity signal efficiency and a normalized exposure time and maximizes the figure of merit \(M_{\mathrm{FV}}/\sqrt{B}\), where \(M_{\mathrm{FV}}\) is the fiducial mass and \(B\) is the integrated background within the FV. The resulting FV boundaries are overlaid in Fig.~\ref{fig:ER_distribution} and correspond to fiducial masses of \(4.91\,\mathrm{kg}\) (LowER) and \(4.46\,\mathrm{kg}\) (HighER). In the Geant4 simulation, multi-scatter events are assigned the position of the cluster with the maximum energy deposition. To account for potential spatial deviations from the charge-weighted S2 center in real data, a conservative clearance of \(0.3\,\mathrm{cm}\) is maintained between the FV boundaries and the TPC boundaries to reduce the risk of background underestimation.

    \item Single scatter: For NMM and MCP signal searches in the low-energy ROI ([1, 20] keV), this criterion is applied to reduce multi-scatter backgrounds. These signals are expected to produce a single energy deposition in RELICS because their interaction cross sections are tiny and the probability of multiple scatters is negligible. Events are classified as multiple scatters if their second-largest energy deposition exceeds 5\% of the largest, and are removed by the single-scatter cut for LowER searches. However, the single-scatter cut is not applied to HighER searches, as both ALP and DP signals are expected to generate multiple scatters through a primary ER signal together with a secondary gamma that deposits additional energy.
\end{enumerate}

The backgrounds considered in this work can be divided into seven categories. 

\subsection{Environmental gamma}
\label{sec:background:gamma}

Radioisotopes in concrete structures, such as $^{60}\mathrm{Co}$, $^{40}\mathrm{K}$, and $^{208}\mathrm{Tl}$, can emit $\gamma$-rays with energies up to 2.614\,MeV~\cite{PROSPECT:2015eri}. Gamma-ray spectra measured in reactor environments (e.g., Fig.~13a in Ref.~\cite{PROSPECT:2015eri}) show that the background extends above this natural limit due to reactor-related activities. However, the RELICS detector is located outside the reactor building, where these high-energy reactor gammas are heavily attenuated by concrete structures. In our simulation, we group this natural radioactivity and the residual reactor-induced gammas together as the environmental gamma background, and conservatively extend the simulated energy range up to 3\,MeV.

The input gamma flux and energy spectrum are derived from background measurements at the Advanced Test Reactor (ATR)~\cite{PROSPECT:2015eri}. The simulation geometry includes the detector, the shielding system, the concrete floor, and distant external surfaces representing the reactor building, to account for backscattering. Since the detector is housed in an outdoor container, the incident gammas are conservatively generated uniformly from these selected surfaces. The 5-cm-thick lead layer suppresses the ER background rate from environmental gammas by approximately an order of magnitude in both ROIs. The corresponding background rates in both ROIs are summarized in Table~\ref{tab:background_summary}.

\subsection{Lead shielding}
\label{sec:background:lead}

To reduce the ER background from environmental gamma rays, the RELICS detector includes a 5-cm-thick lead layer. However, this layer introduces an intrinsic ER background dominated by the $^{210}\mathrm{Pb}$ decay chain. Although $^{210}\mathrm{Pb}$ emits a low-energy beta (63~keV), its daughter $^{210}\mathrm{Bi}$ emits a continuous beta spectrum up to 1.16~MeV. The resulting bremsstrahlung deposits energy in the LXe target across both ROIs.

The $^{210}\mathrm{Pb}$ activity in the lead sample was measured with the GeTHU-I high-purity germanium (HPGe) detector at the China Jinping Underground Laboratory (CJPL)~\cite{zeng2014characteristics}. The measured activity is $(1567 \pm 21)\,\mathrm{Bq}\,\mathrm{kg}^{-1}$, which dominates over all other contaminants in the lead. Therefore, only the $^{210}\mathrm{Pb}$ chain is included in the simulation. Assuming secular equilibrium, this measured activity is applied to the whole chain to provide a conservative estimate. The resulting background rates are summarized in Table~\ref{tab:background_summary}.

\subsection{Other materials}
\label{sec:background:material}

In addition to the lead shield, other materials including the PE shielding, the PS muon veto, and detector components also contribute to the ER background. The simulated contaminants include $^{40}\mathrm{K}$, $^{60}\mathrm{Co}$, $^{137}\mathrm{Cs}$, and the $^{238}\mathrm{U}$ and $^{232}\mathrm{Th}$ decay chains. The $^{238}\mathrm{U}$ chain is divided into early and late segments at $^{222}\mathrm{Rn}$, and the $^{232}\mathrm{Th}$ chain is split between $^{228}\mathrm{Ac}$ and $^{228}\mathrm{Th}$ to account for potential disequilibrium~\cite{tudyka2021systematic,PandaX-4T:2021lbm}. We use the late chain activities for the U and Th chains. The $^{210}\mathrm{Pb}$ contaminant is omitted for all materials except lead, as its surface deposition leads to highly nonuniform and difficult-to-quantify contamination.

Except for the PMT bases and flanges, all radioactivity inputs are derived from measurements using the GeTHU-I HPGe detector at CJPL, as detailed in the previous subsection. The PMT-base and flange values are taken from Table 12 of the PandaX-4T screening study~\cite{PandaX-4T:2021lbm}. For isotopes with only upper-limit measurements, the limits are directly adopted as inputs to ensure a conservative background estimation. The detailed activities are listed in Appendix~\ref{app:material}.

The material ER background rates are summarized in Table~\ref{tab:background_summary}. In both ROIs, the PE shield, PMTs, and steel structures dominate the component contributions. In the LowER region, their contributions are 30.6\%, 26.9\%, and 25.0\%, respectively. In the HighER region, they are 29.2\%, 28.4\%, and 22.5\%.  Among the nuclides, the late $^{238}\mathrm{U}$ chain and $^{60}\mathrm{Co}$ are the leading contributors, accounting for 33.7\% and 32.5\% in LowER, and 33.9\% and 32.4\% in HighER. Their high-energy gamma emissions populate the HighER region via full-energy peaks and multiple scatters, while their single-scatter Compton continua significantly contribute to the LowER region. The detailed decompositions by detector component and by contaminant nuclide are provided in Appendix~\ref{app:material}.

\subsection{Neutron-induced background}
\label{sec:background:CRN}

The neutron background in the RELICS experiment has two sources: reactor neutrons and cosmic-ray neutrons (CRNs). Reactor neutrons are strongly attenuated by the reactor containment and surrounding structures. In this work, we focus on the dominant CRN background. CRNs are produced when cosmic rays interact with atmospheric nuclei via spallation reactions~\cite{becchetti2015measurements, Liu:2021trd}. For the RELICS detector operating on the surface without overburden, these CRNs can reach the detector and interact with the surrounding materials and xenon nuclei.

CRNs and their secondary particles interact with the external PE shielding, the stainless steel vessel, and xenon nuclei through various nuclear reactions, such as inelastic scattering, spallation, and neutron capture. These processes produce prompt MeV-scale gamma rays. Because the LXe target is compact (a $\sim16$\,cm diameter cylinder), these gammas often deposit only part of their energy through Compton scattering before escaping, producing a continuous Compton plateau rather than distinct full-energy peaks (as shown in Fig.~\ref{fig:ER_spectrum}). Events with multiple energy-deposition clusters are retained in the HighER analysis because no event-level single-scattering cut is applied. 

The CRN-induced nuclear reactions in the LXe generate unstable $^{125}\mathrm{Xe}$ and $^{127}\mathrm{Xe}$ isotopes, primarily via neutron capture. The subsequent electron capture (EC) decays of these isotopes emit L-shell characteristic X-rays and Auger electrons, which manifest as a distinct peak at 4–6\,keV in the LowER region after the single-scattering cut.

The CRN flux used in the MC simulation is calculated with the cosmic-ray shower generator (CRY)~\cite{Hagmann:2007ziw}. To normalize delayed events from long-lived activation under uniform primary irradiation, we apply a time-weighting factor \(w(t)=\max(0,1-t/T_{\mathrm{exp}})\), where \(t\) is the time elapsed since the injection of the primary particle in the simulation and \(T_{\mathrm{exp}}\) is the expected operational exposure time of the detector. The factor \(1-t/T_{\mathrm{exp}}\) accounts for the fraction of the exposure during which a primary particle can produce a delayed event before the end of the exposure. The resulting CRN-induced ER background rates in both ROIs are summarized in Table~\ref{tab:background_summary}.

\subsection{Muon-induced backgrounds}
\label{sec:background:muon}

Another cosmic-ray-induced background considered in this work is that from cosmic-ray muons. Muons can lose energy in xenon through ionization and excitation of atomic electrons, producing ER events~\cite{Groom:2001kq}. They can also produce radioactive isotopes by interacting with nuclei in the detector materials and the LXe target, either directly or through secondaries generated in muon-induced showers~\cite{Baudis:2015kqa,Pec:2023yic,Boehm:2000ru}. The decays of these isotopes can also contribute to the ER background, in some cases producing a peak in the low ER energy range~\cite{LUX:2017ojt} (as shown by Geant4 simulations in Fig.~\ref{fig:ER_spectrum}).

The energy and angular distributions of muons used in the MC simulation are calculated based on the Shukla--Sankrith model~\cite{Shukla:2016nio}. The same time-weighting factor defined in Sec.~\ref{sec:background:CRN} is applied to delayed events in the muon-induced sample. The active PS muon veto described in Sec.~\ref{sec:relics10} is applied to the data as a global selection. In our MC study, we conservatively assume a muon tagging efficiency of 99\% for this layer, and events in coincidence with a muon within the window are vetoed. The coincidence windows are optimized to balance background suppression and veto dead time, ensuring the muon-induced ER background is subdominant. These windows are set to 120\,$\mu$s for the LowER region (veto dead time 0.6\%) and 280\,$\mu$s for the HighER region (veto dead time 1.4\%). The effect of this veto on other ER backgrounds is neglected due to the small dead time. 

The performance of the muon veto is summarized in Table~\ref{tab:muon_veto_efficiency}. To isolate the veto effect, the rates without the veto are evaluated with all other selection criteria applied, including the fiducial volume, energy, and the single-scattering cut for LowER only. After applying the region-dependent coincidence windows, the muon-induced background is suppressed by approximately one order of magnitude in both ROIs. The residual muon background is reduced to a level comparable to the material-induced background (see Table~\ref{tab:background_summary}), rendering muons a subdominant background source.

\begin{table}[htbp]
    \centering
    \caption{Performance of the muon veto in the LowER and HighER regions. \(R_{\mathrm{no\,veto}}\) and \(R_{\mathrm{with\,veto}}\) denote the background rates without and with the muon veto, respectively, evaluated with all other selection criteria applied (the single-scattering cut is applied only for LowER). Background rates are given in units of $\mathrm{counts}\,\mathrm{kg}^{-1}\,\mathrm{day}^{-1}$. The coincidence windows and veto dead times are 120\,$\mu$s (0.6\%) for LowER and 280\,$\mu$s (1.4\%) for HighER. The reduction in the last column is defined as \(1 - R_{\mathrm{with\,veto}}/R_{\mathrm{no\,veto}}\), expressed in percent.}
    \label{tab:muon_veto_efficiency}
    \begin{tabular}{lccc}
        \toprule
        Region & \(R_{\mathrm{no\,veto}}\) & \(R_{\mathrm{with\,veto}}\) & Reduction (\%) \\
        \midrule
        LowER  & $44.2 \pm 1.7$ & $4.5 \pm 0.5$ & 89.8 \\
        HighER & $18360 \pm 40$ & $1434 \pm 10$ & 92.2 \\
        \bottomrule
    \end{tabular}
\end{table}

\subsection{Intrinsic backgrounds}
\label{sec:background:internal}

Radioactive elements present in LXe can produce background events within the energy range relevant for detecting new physics signals with electronic recoils. The primary sources of this radioactivity are isotopes of noble gases, such as $^{222}\mathrm{Rn}$ and $^{85}\mathrm{Kr}$. Assuming a $^{\mathrm{nat}}\mathrm{Kr}/\mathrm{Xe}$ concentration of $10~\mathrm{ppt}$, a $^{85}\mathrm{Kr}/^{\mathrm{nat}}\mathrm{Kr}$ abundance of $2 \times 10^{-11}$, and a conservative $^{222}\mathrm{Rn}$ radioactivity of $40~\mu\mathrm{Bq}\cdot\mathrm{kg}^{-1}$~\cite{XENON100:2011ufy}, the intrinsic ER background rates are estimated to be approximately $0.040 \pm 0.001$ and $7.86 \pm 0.01\,\mathrm{counts}\,\mathrm{kg}^{-1}\,\mathrm{day}^{-1}$ in the LowER and HighER regions, respectively. The corresponding rates are included in Table~\ref{tab:background_summary}, but are omitted from Figs.~\ref{fig:ER_distribution} and~\ref{fig:ER_spectrum} because they are negligible compared with the dominant backgrounds (e.g., environmental gamma and lead shielding).

\subsection{E\texorpdfstring{$\nu$}{nu}ES}
\label{sec:background:eves}

The SM E$\nu$ES process constitutes another irreducible background. Because of the weak interaction between neutrinos and electrons, this SM background cannot be reduced by the single-scattering cut or any passive shielding. Reactor antineutrinos are the dominant source of this background for the RELICS detector. In the NMM search, only the additional magnetic-moment contribution is treated as signal, while the SM E$\nu$ES term is treated as background.

To quantify this background, we evaluate the E$\nu$ES event spectrum induced by reactor antineutrinos. The corresponding differential cross section for SM neutrino-electron scattering is~\cite{Vogel:1989iv}
\begin{equation}
	\begin{aligned}
		\frac{d\sigma_{\rm SM}}{dE_r}
		=
		\frac{2G_F^2m_e}{\pi}
		\bigg[
		g_R^2
		+g_L^2
		\left(1-\frac{E_r}{E_\nu}\right)^2
		-g_Lg_R\frac{m_eE_r}{E_\nu^2}
		\bigg],
		\label{eq:nue_sm_xsec}
	\end{aligned}
\end{equation}
where
\begin{equation}
	g_L=\frac{1}{2}+\sin^2\theta_W,
	\qquad
	g_R=\sin^2\theta_W ,
\end{equation}
and $\theta_W$ is the Weinberg angle.

For the reactor antineutrino flux, we adopt the parameterized spectra of Refs.~\cite{Huber:2011wv,Mueller:2011nm} for $E_\nu\gtrsim1.8~{\rm MeV}$, while the low-energy spectrum is taken from Ref.~\cite{Vogel:1989iv}. To approximately account for the binding of atomic electrons in xenon, we adopt a stepping prescription in which an electron contributes only when the recoil energy exceeds its binding energy $E_{b_i}$. The resulting differential event spectrum is
\begin{equation}
	\frac{dS_k}{dE_r}
	=
	T N_{T}
	\sum_i \Theta(E_r-E_{b_i})
	\int_{E_\nu^{\rm min}} dE_\nu\,
	\frac{d\Phi_{\bar{\nu}_e}}{dE_\nu}
	\frac{d\sigma_k}{dE_r},
	\label{eq:nue_signal}
\end{equation}
where $T$ is the exposure time,  and the sum runs over the atomic electrons of xenon. The minimum antineutrino energy required to produce a recoil energy $E_r$ is
\begin{equation}
	E_\nu^{\rm min}
	=
	\frac{1}{2}
	\left(
	E_r+\sqrt{E_r^2+2m_eE_r}
	\right).
\end{equation}

Due to the extremely small cross section of E$\nu$ES, the resulting background rates are estimated to be approximately $0.024$ and $0.74\,\mathrm{counts}\,\mathrm{kg}^{-1}\,\mathrm{day}^{-1}$ in the LowER and HighER regions, respectively. Since this E$\nu$ES contribution is obtained from a theoretical calculation rather than from Monte Carlo statistics, no statistical uncertainty is assigned to it; the quoted values are central predictions. These contributions are negligible compared with the dominant backgrounds (e.g., environmental gamma and lead shielding). The corresponding rates are included in Table~\ref{tab:background_summary}, but are omitted from Fig.~\ref{fig:ER_spectrum} as they are negligible compared to the dominant sources.

\subsection{Summary}
\begin{figure}
    \centering
    \includegraphics[
    width=0.9\linewidth,
    height=0.75\textheight,
    keepaspectratio
]{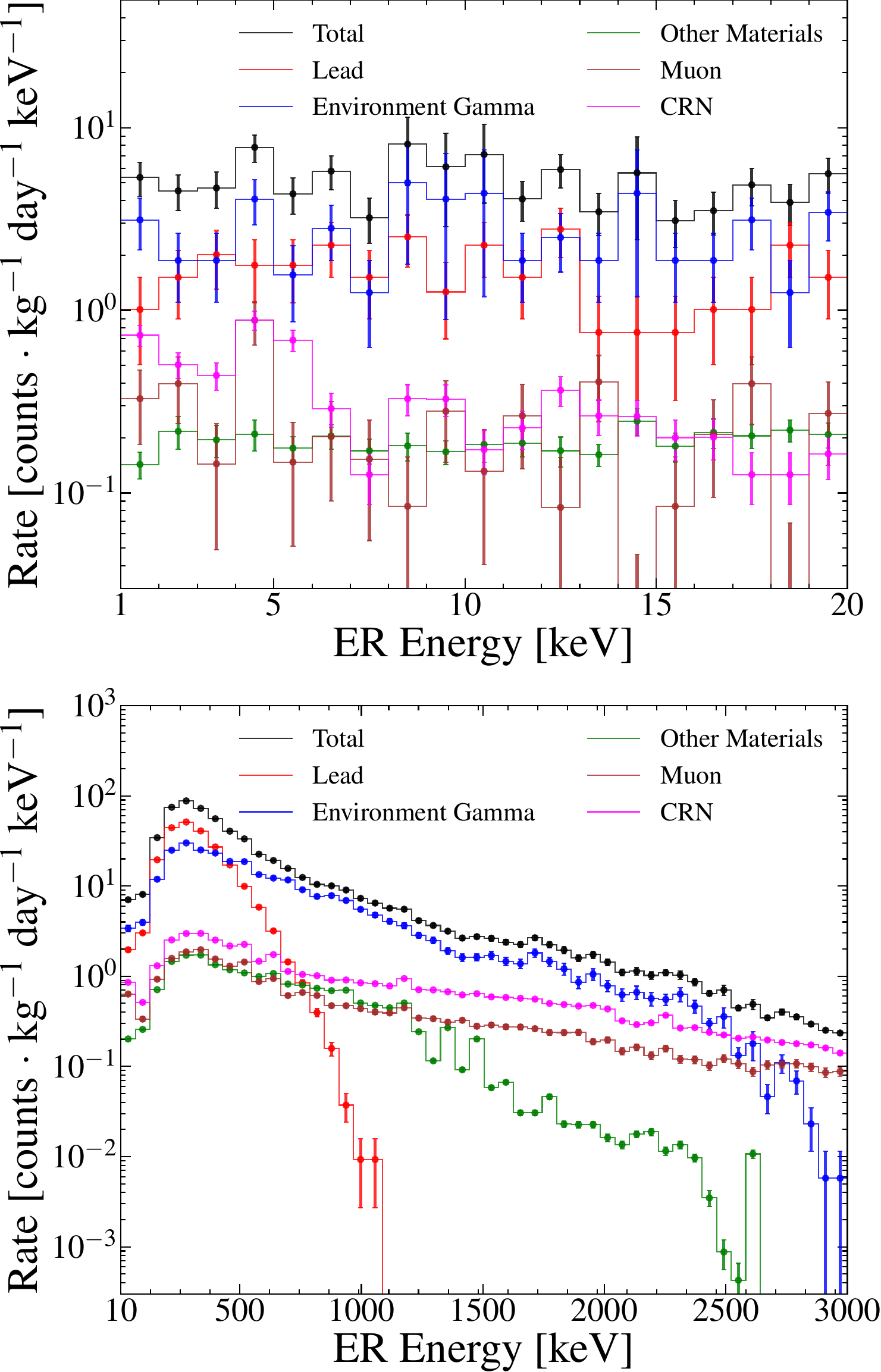}
    \caption{ER background distributions from environmental gamma rays (blue), lead (red), other materials (green), cosmic-ray muons (brown), and CRNs (magenta). The black line represents the sum of the displayed components. The intrinsic background and E$\nu$ES are not shown, as they are negligible compared to the other backgrounds.}
    \label{fig:ER_spectrum}
\end{figure}

The physical background components evaluated in the preceding subsections are summarized in Table~\ref{tab:background_summary}. The total residual physical ER background rates are estimated to be $97.1 \pm 7.7$ and $36611.9 \pm 143.6$ $\mathrm{counts}\,\mathrm{kg}^{-1}\,\mathrm{day}^{-1}$ in the LowER and HighER regions, respectively. The dominant contributions in both ROIs arise from the intrinsic radioactivity of the lead shielding and environmental gamma rays, while contributions from cosmic rays, other materials, intrinsic LXe backgrounds ($^{222}$Rn, $^{85}$Kr), and E$\nu$ES are highly suppressed. The corresponding ER background spectra from the dominant sources are shown in Fig.~\ref{fig:ER_spectrum}.

The rates in Table~\ref{tab:background_summary} represent the listed physical backgrounds; all components except E$\nu$ES are evaluated via Geant4 simulations, while E$\nu$ES is obtained from a theoretical calculation. Beyond these, delayed-electron (DE) events can generate a reconstruction-level background via the accidental pairing of a small S2 signal with an isolated random S1 pulse. A dedicated detector-level simulation, conservatively scaled to the current 4.91 kg fiducial mass, evaluates this effect. Based on the experimental calibration, the DE yield is found to be negligible near the 1 keV threshold. After applying a 20 ms veto window and spacetime-correlation selections, the residual DE background in the LowER region is estimated to be less than \(0.5\,\mathrm{counts}\,\mathrm{kg}^{-1}\,\mathrm{day}^{-1}\). This constitutes less than 1\% of the total physical LowER background and is therefore subdominant.

\begin{table}[htbp]
    \centering
    \caption{Expected physical ER background rates from various sources, integrated over the LowER and HighER ROIs. The total background is the sum of the listed components. The E$\nu$ES rates are theoretical central predictions with no assigned statistical uncertainties and therefore do not contribute to the total uncertainty.}
    \label{tab:background_summary}
    \begin{tabular}{lcc}
        \toprule
        \multirow{2}{*}{Background source}
        & \multicolumn{2}{c}{Rate [$\mathrm{counts}\,\mathrm{kg}^{-1}\,\mathrm{day}^{-1}$]} \\
        \cmidrule(lr){2-3}
        & LowER & HighER \\
        \midrule
        Environmental gamma & $52.2 \pm 7.2$ & $16834 \pm 129$ \\
        Lead shielding      & $30.3 \pm 2.8$ & $14644 \pm 62$ \\
        Other materials     & $3.65 \pm 0.14$ & $1171.1 \pm 2.6$ \\
        Neutron-induced     & $6.42 \pm 0.28$ & $2520.6 \pm 5.7$ \\
        Muon-induced        & $4.51 \pm 0.53$ & $1433.6 \pm 9.7$ \\
        Intrinsic           & $0.040 \pm 0.001$ & $7.86 \pm 0.01$ \\
        E$\nu$ES            & $0.024$ & $0.74$ \\
        \midrule
        \textbf{Total}      & $\mathbf{97.1 \pm 7.7}$ & $\mathbf{36611.9 \pm 143.6}$ \\
        \bottomrule
    \end{tabular}
\end{table}

\section{Sensitivity}
\label{sec:sensitivity}

In this section, the ER sensitivity of RELICS is estimated using a binned profile-likelihood analysis for the potential LowER signals~(NMM and MCPs) and HighER signals~(ALPs and DPs). The same statistical framework is adopted in both energy regions, while the binning scheme is specified separately for LowER and HighER. Following the likelihood-based framework described in \cite{Cowan:2010js}, we take the likelihood function without penalty terms, as
\begin{equation}
\begin{split}
\mathcal{L}\left(\mu_s,\boldsymbol{\mu}_b\right)
&=\prod_{i=1}^{N_{\rm{bin}}}\frac{\lambda_i^{\,n_i}\,e^{-\lambda_i}}{n_i!}
,
\label{eq:binned_likelihood}
\end{split}
\end{equation}
where the expected number of events in bin $i$ is
\begin{equation}
\lambda_i\left(\mu_s,\boldsymbol{\mu}_b\right)
=\mu_s\,s_i+\sum_{j=1}^{J}\mu_{b_j}\,b_{j,i},
\label{eq:lambda}
\end{equation}
with $\mu_s$ the expected signal yield and $\mu_{b_j}$ the expected yield of the $j$-th background component in the ROI. The quantities $s_i$ and $b_{j,i}$ describe the normalized binned spectral shapes of the signal and the $j$-th background, respectively, such that $\sum_i s_i=\sum_i b_{j,i}=1$. 

For hypothesis testing, we define the profile likelihood-ratio test statistic
\begin{equation}
q(\mu_s)
=-2\ln
\frac{
\mathcal{L}(\mu_s,\hat{\hat{\boldsymbol{\mu}}}_b)
}{
\mathcal{L}(\hat{\mu}_s,\hat{\boldsymbol{\mu}}_b)
},
\end{equation}
where $\hat{\mu}_s$ and $\hat{\boldsymbol{\mu}}_b$ are the unconditional maximum-likelihood estimates, while $\hat{\hat{\boldsymbol{\mu}}}_b$ denotes the conditional maximum-likelihood estimates of the background parameters for a fixed $\mu_s$. Since the signal strength is restricted to the physical region $\mu_s\geq0$, the one-sided test statistic for the background-only hypothesis is then given by
\begin{equation}
q_0 =
\begin{cases}
q(0),
& \hat{\mu}_s>0,\\
0, & \hat{\mu}_s\leq0.
\end{cases}
\end{equation}
Under the background-only hypothesis, toy MC experiments are used to obtain the distribution of $q_0$, from which the critical value for the 90\% confidence level\,(C.L.) upper limit construction is determined empirically. The upper limit on $\mu_s$ is then obtained by finding the value for which $q(\mu_s)$ reaches this critical value. The projected sensitivity is taken as the median of the resulting upper limits, with the corresponding quantiles defining the sensitivity ranges, i.e., the Brazil bands. We apply this procedure independently to each signal model considered below.

\begin{figure}
    \centering
    \includegraphics[width=0.9\linewidth]{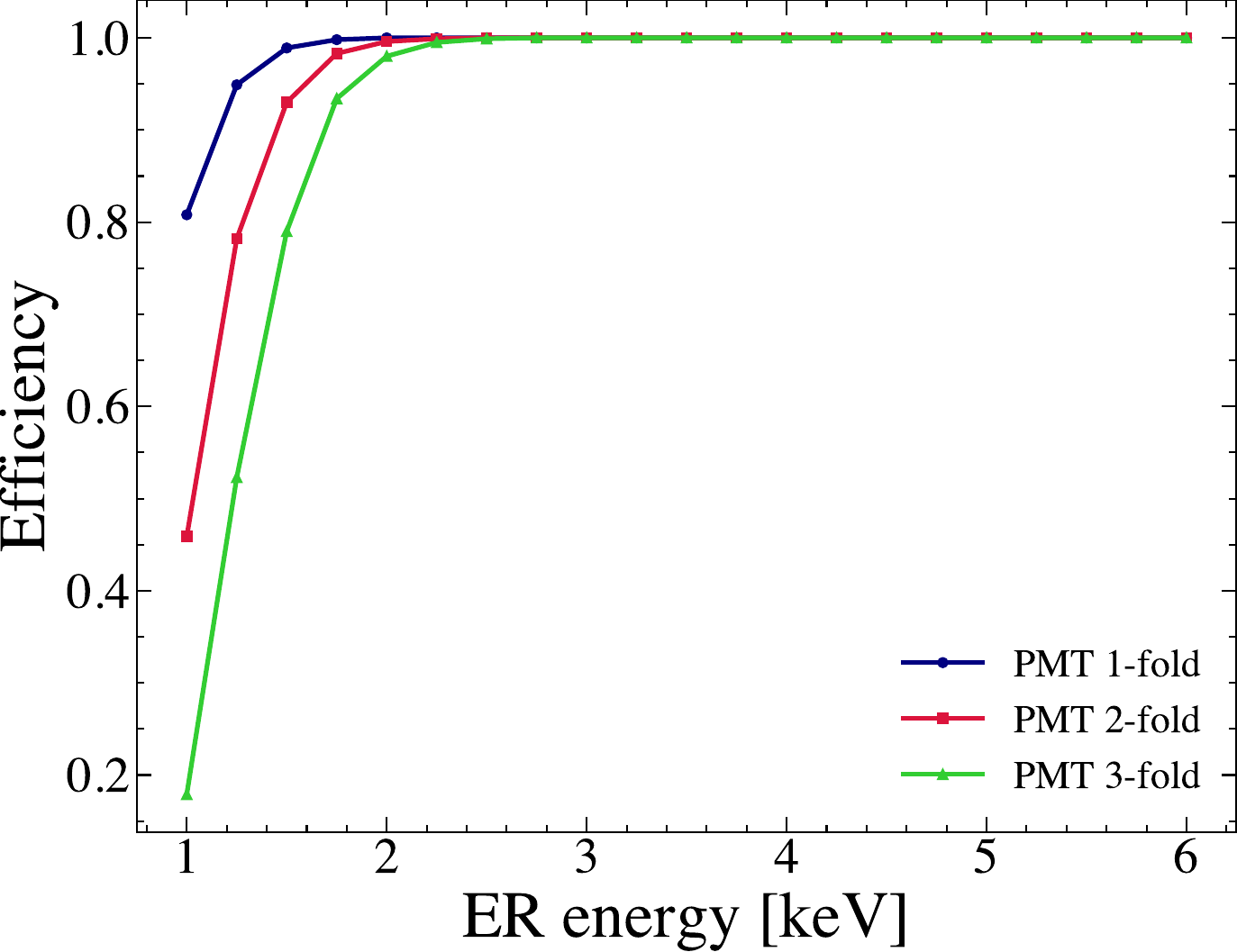}
    \caption{Detection efficiency as a function of ER energy for the PMT 1-fold (blue), 2-fold (red), and 3-fold (green) coincidence requirements. The markers show the efficiencies obtained from the optical simulation, and the interpolated curves give the corresponding energy-dependent efficiencies. }
    \label{fig:det_eff}
\end{figure}

The signal and background spectra introduced in Sec.~\ref{sec:signal} and Sec.~\ref{sec:background} describe the expected ER event rates before detector effects are taken into account. For the sensitivity calculation, these spectra are folded with the detection efficiency (see Fig.~\ref{fig:det_eff}) derived from optical simulations, subsequently convolved with the energy resolution of
the RELICS prototype~\cite{Xie:2025frh},
\begin{equation}
    \frac{\sigma (E_r)}{E_{r}}=\frac{30.6\%}{\sqrt{E_r~(\text{keV})}}+2.6\%.
\end{equation}
The detection efficiency is obtained from an optical simulation of the detector
response, in which events generated uniformly in the liquid xenon volume between
the gate and the cathode are propagated through the optical model with NEST~\cite{Szydagis:2022ikv} light yields and the PMT quantum and collection efficiencies of the prototype; an event is counted as detected when at least three PMTs collect one or more
S1 photons, i.e.\ when the 3-fold requirement is fulfilled. The resulting spectra are used as the signal and background templates in the following statistical analysis. 

Throughout this section, the projected sensitivity is shown as the median expected 90\% C.L. limit (black line), together with the corresponding $1\sigma$~(green) and $2\sigma$~(yellow), expected sensitivity bands, following the Brazil-band convention.

\subsection{LowER}

\begin{figure}
    \centering
    \includegraphics[width=0.9\linewidth]{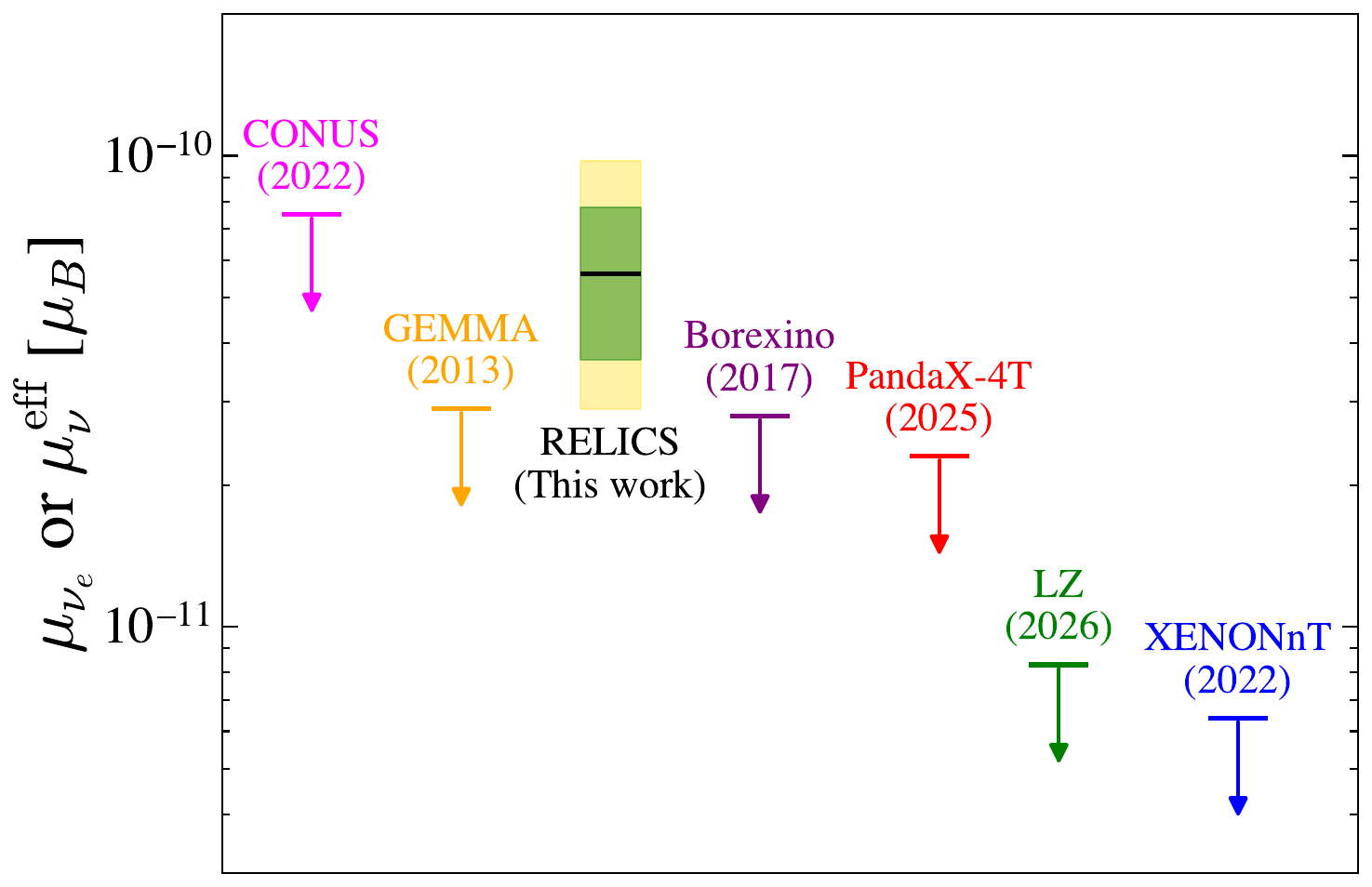}
    \caption{Projected sensitivity to the NMM for the nominal exposure in RELICS. Existing limits from other experiments~\cite{XENON:2022ltv,LZ:2025zpw,PandaX:2024cic,Borexino:2017fbd,Beda:2013mta,CONUS:2022qbb} are shown for comparison.}
    \label{fig:sstv_nmm}
\end{figure}

\begin{figure}
    \centering
    \includegraphics[width=0.9\linewidth]{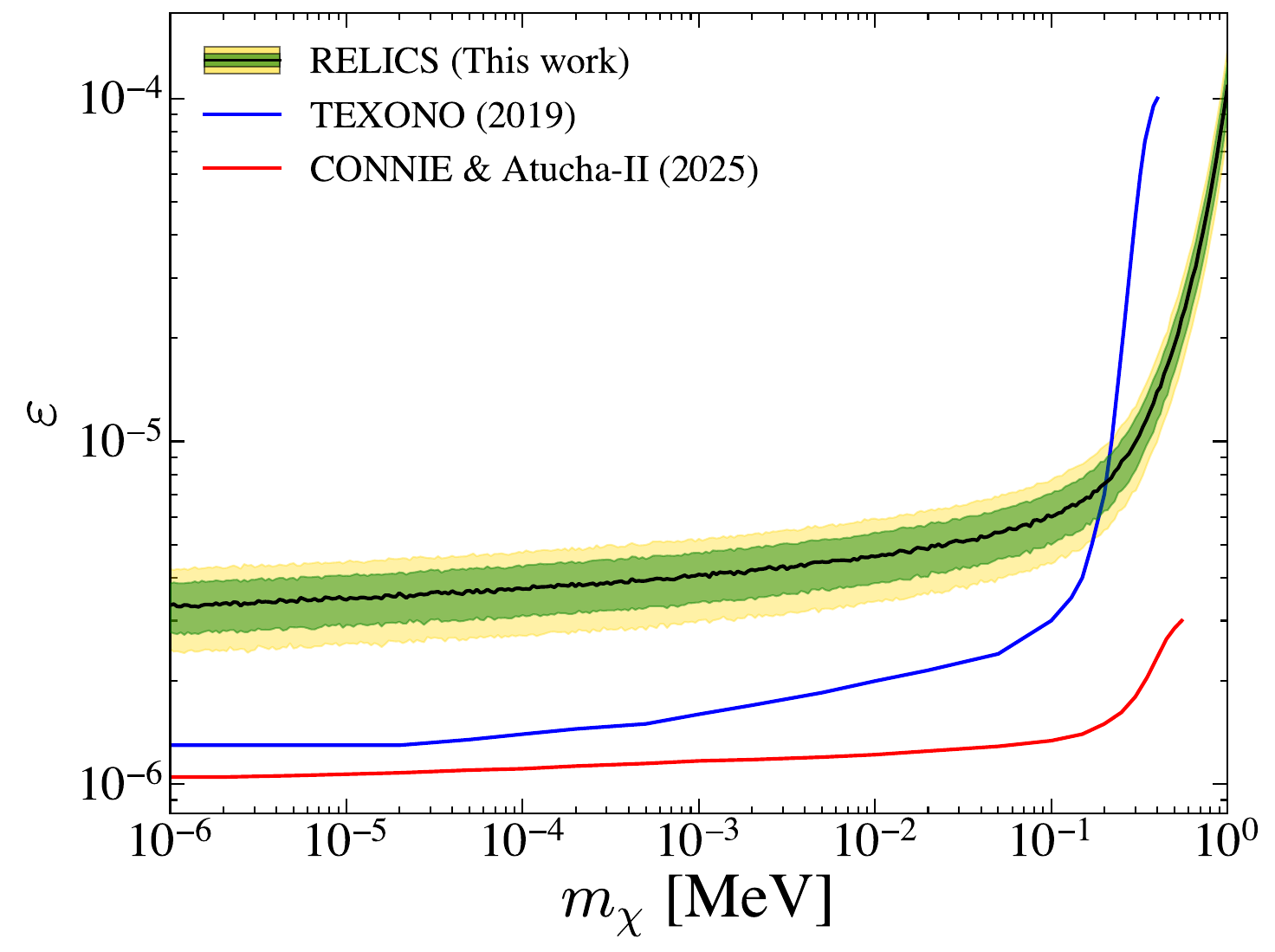}
    \caption{Projected sensitivity to the charge of MCP for the nominal exposure in RELICS. The results from CONNIE and Atucha-II~\cite{CONNIE:2024off} and TEXONO~\cite{TEXONO:2018nir} are included for comparison.}
    \label{fig:sstv_mcp}
\end{figure}

In the LowER analysis, the ROI spans a narrow energy range, so a uniform binning is sufficient to resolve the spectral shape: we divide the ROI into $N_{\rm{bin}}=76$ equally spaced bins with width of $0.25~\mathrm{keV}$. The projected sensitivities are then evaluated with the binned likelihood framework introduced above. For the nominal exposure of $4.91~\mathrm{kg}\cdot\mathrm{yr}$ in LowER, the sensitivities to the NMM and the charge of MCP are shown in Fig.~\ref{fig:sstv_nmm} and Fig.~\ref{fig:sstv_mcp}, respectively.

For the NMM, we find a median sensitivity of $\mu_{\nu_e}\,<\, 5.6\times10^{-11}\mu_B.$ The projected sensitivity is compared with existing reactor-neutrino limits on $\mu_{\nu_e}$ from CONUS~\cite{CONUS:2022qbb} and GEMMA~\cite{Beda:2013mta}, as well as the solar-neutrino limits from Borexino~\cite{Borexino:2017fbd}, PandaX-4T~\cite{PandaX:2024cic}, LZ~\cite{LZ:2025zpw}, and XENONnT~\cite{XENON:2022ltv}, which are reported in terms of the effective magnetic moment $\mu_{\nu}^{\rm eff}$. The projected median of the upper limit is within a factor of $1.9$ of the current best reactor-neutrino constraint from GEMMA, demonstrating the competitive reach of RELICS for NMM. 

For MCPs with masses between 1~eV and 1~MeV, we obtain the upper limits on the MCP charge, $\varepsilon$, as a function of the MCP mass $m_\chi$, and compare them with existing constraints from reactor-based searches, including the recent combined CONNIE and Atucha-II
results~\cite{CONNIE:2024off} and the TEXONO result~\cite{TEXONO:2018nir}. In
the low-mass regime, where $m_\chi$ is small compared with the typical momentum
transfer of the reactor photons, the MCP production rate is nearly independent of the mass and the projected limit flattens at around $\varepsilon<3.4\times10^{-6}$. As $m_\chi$ increases, the flux of MCPs produced in the reactor core decreases, so fewer events are expected and the limit weakens accordingly; the sensitivity remains at
the level of $\lesssim 10^{-5}$ up to $m_\chi\simeq 300$~keV and degrades
beyond it.

The projected RELICS limit is weaker than those reported by CONNIE and Atucha-II; in the low-mass region it is also weaker than the TEXONO limit. This difference is due to their much lower detection thresholds, which give access to the low-energy part of the MCP spectrum that lies below the RELICS threshold; the comparison also depends on the
signal modeling of the reactor MCP, which may overestimate the rate\,(see Appendix~\ref{app:mcp-production}). RELICS therefore provides an independent and complementary probe through low-energy electronic recoils.

\subsection{HighER}

For the HighER analysis, a uniform binning fine enough to resolve the spectrum over such a broad ROI would require a large number of bins and substantial computational cost. 
We instead adopt a non-uniform, equal-probability binning with $N_{\rm{bin}}=600$, in which the bin edges are chosen so that each bin contains approximately the same number of expected background events. 

Compared with uniform binning, this scheme retains the relevant spectral information with far fewer bins, while maintaining sufficient counts per bin in regions with low event rates. In addition, we nominate an exposure of $4.46~\mathrm{kg}\cdot\mathrm{yr}$ according to the slightly smaller FV used in HighER analysis.

\begin{figure*}
    \centering
    \includegraphics[width=0.95\textwidth]{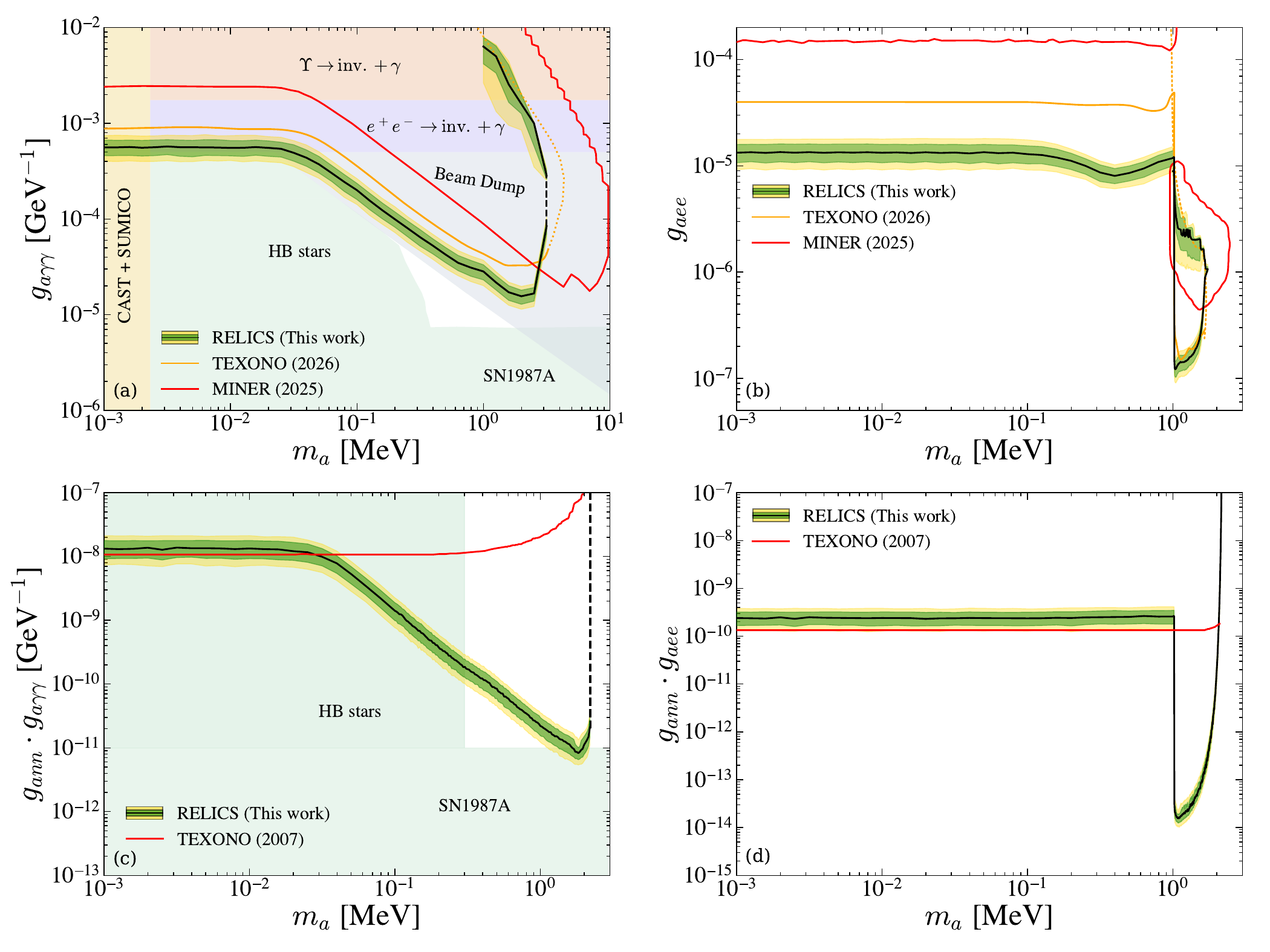}
    \caption{Projected exclusion limits on the ALP couplings for the nominal exposure of RELICS: $g_{a\gamma\gamma}$ (a), $g_{aee}$ (b),
$g_{ann}\cdot g_{a\gamma\gamma}$ (c) and $g_{ann}\cdot g_{aee}$ (d). Shown for
comparison are the reactor-based limits as curves: TEXONO and MINER in (a) and (b), and TEXONO in (c) and (d)~\cite{TEXONO:2026koh,Mirzakhani:2025bqz,TEXONO:2006spf}. Shaded regions show the HB stars and SN~1987A constraints in (a) and (c), together with laboratory constraints from beam-dump experiments, CAST+SUMICO, and invisible searches for $(\Upsilon\to\mathrm{inv.}+\gamma)$ and $(e^+e^-\to\mathrm{inv.}+\gamma)$ in (a)~\cite{Dolan:2017osp,Caputo:2022mah,Waites:2022tov,CAST:2008ixs,Minowa:1998sj,Hearty:1989pq,Jaeckel:2015jla}. The CAST+SUMICO and invisible searches in (a), and the TEXONO curves in (c) and (d) are adapted from Ref.~\cite{AristizabalSierra:2020rom}. The vertical dashed segment in (a) and (c) marks the kinematic endpoint of the RELICS projection, while dotted segments of the TEXONO curves in (a) and (b) denote their high mass back-bending branches. The red contour in (b) outlines the MINER exclusion limit in the decay region.}
    \label{fig:sstv_alps_c}
\end{figure*}

For ALPs, we consider the ALP-photon, ALP-electron and ALP-nucleon couplings,
$g_{a\gamma\gamma}$, $g_{aee}$ and $g_{ann}$, and derive for each of them the
projected exclusion limit as a function of the ALP mass $m_a$. The limits on
$g_{a\gamma\gamma}$ and $g_{aee}$ are shown in
Fig.~\ref{fig:sstv_alps_c}~(a) and~(b), respectively, together with the constraints
from reactor-based searches, direct solar-ALP searches with CAST+SUMICO, searches for invisible final states in radiative Upsilon decays ~$(\Upsilon\to\mathrm{inv.}+\gamma)$ and at electron--positron annihilation~$(e^+e^-\to\mathrm{inv.}+\gamma)$, and from the relevant beam-dump, astrophysical and cosmological observations~\cite{TEXONO:2026koh,Mirzakhani:2025bqz,TEXONO:2006spf,CAST:2008ixs,Minowa:1998sj,Hearty:1989pq,Jaeckel:2015jla,Dolan:2017osp,Caputo:2022mah,Waites:2022tov}. Panels (c) and (d) show the projected limits for the nucleon coupling, quoted as the products $g_{ann}\cdot g_{a\gamma\gamma}$ and
$g_{ann}\cdot g_{aee}$ because ALPs produced through $g_{ann}$ are detected
through their electromagnetic couplings.

For $g_{a\gamma\gamma}$, the projected 90\% C.L. sensitivity of RELICS is nearly mass independent for $m_a\lesssim25\,\mathrm{keV}$, at approximately
$5.5\times10^{-4}\,\mathrm{GeV}^{-1}$. As $m_a$ increases, the two-photon decay contribution becomes increasingly important, and the
projected limit improves by roughly a factor of 35 relative to this low-mass plateau, reaching
$g_{a\gamma\gamma}\lesssim1.6\times10^{-5}\,\mathrm{GeV}^{-1}$ near \(m_a\simeq2\,\mathrm{MeV}\). This is about a factor of two more stringent than the reactor-based TEXONO limit in the same mass region~\cite{TEXONO:2026koh}, and also improves on the MINER constraint
near \(m_a\simeq2\,\mathrm{MeV}\)~\cite{Mirzakhani:2025bqz}. Near this optimum, RELICS lies within a factor of about two of the beam dump and horizontal-branch\,(HB) star boundaries of the cosmological triangle, approaching the remaining parameter
space~\cite{Waites:2022tov,Dolan:2017osp,Caputo:2022mah}. Beyond the optimum, the projected limit weakens as the corresponding ER spectrum approaches the upper ROI boundary. The projection ends at
\(m_a\simeq3.2\,\mathrm{MeV}\), marked by the vertical dashed segment; at larger masses the spectrum lies outside the ROI and no projected limit is quoted.

At fixed $m_a$, increasing the coupling reduces the ALP decay length and therefore the survival probability. Once the decay length becomes comparable to the baseline, a growing fraction of ALPs does not survive the flight to the detector. The expected signal rate thus becomes non-monotonic in the coupling, producing a back-bending high-coupling boundary for RELICS. The dotted segments of the TEXONO curves trace the analogous high-coupling boundary, which
TEXONO identifies as its upper experimental sensitivity boundary arising from the finite survival
probability~\cite{TEXONO:2026koh}.

For $g_{aee}$, the projected 90\% C.L. sensitivity varies only modestly below $m_a=2m_e$, between approximately $8\times10^{-6}$ and $1.3\times10^{-5}$. In this regime, the reach is
governed by axio-electric absorption and inverse Compton-like scattering. The projected limit is at least three times stronger than the corresponding TEXONO limit and approximately an order of
magnitude stronger than the MINER
limit~\cite{TEXONO:2026koh,Mirzakhani:2025bqz}. Once $m_a>2m_e$, the electron-positron decay channel becomes kinematically available and improves the projected limit by almost two orders of
magnitude, reaching a global minimum of
$g_{aee}\sim1.2\times10^{-7}$ near $m_a\simeq1.04\,\mathrm{MeV}$. This
is slightly more stringent than the TEXONO limit of
$1.61\times10^{-7}$ near $1.2\,\mathrm{MeV}$. Beyond the optimum, the projected limit weakens as the signal spectrum approaches the upper ROI boundary, and the projection terminates at its upper
kinematic endpoint. At fixed $m_a$, the similar survival-length effect produces a back-bending high-coupling boundary, closing the decay contour into a sensitivity island for RELICS. The dotted TEXONO curve in Fig.~\ref{fig:sstv_alps_c} (b) traces the analogous contour~\cite{TEXONO:2026koh}.

For ALP-nucleon coupling, the projected 90\% C.L. limit on $g_{ann}\cdot g_{a\gamma\gamma}$ is approximately
$1.3\times10^{-8}\,\mathrm{GeV}^{-1}$ for
$m_a\lesssim25\,\mathrm{keV}$, close to the TEXONO bound~\cite{TEXONO:2006spf}. 
With increasing mass, the projected limit crosses the TEXONO curve near $m_a\simeq30\,\mathrm{keV}$, before
reaching the optimum, $8.3\times10^{-12}\,\mathrm{GeV}^{-1}$ at around $m_{a}=1.8\,\mathrm{MeV}$. At the optimum, the projected limit lies within the SN1987A constraint below the $\sim10^{-11}\,\mathrm{GeV}^{-1}$ boundary~\cite{Caputo:2022mah}. Beyond the optimum, the projected limit turns upward, and is restricted to $m_a\simeq2.2\,\mathrm{MeV}$, the maximum
ALP mass accessible from the $p(n,\gamma)d$ channel in Table \ref{table:ALP_nucleon_production}. The TEXONO limit does not include decay contribution and therefore remains approximately constant at low mass and rises toward higher mass.

For $g_{ann}\cdot g_{aee}$, the projected limit remains near $2.4\times10^{-10}$ below $m_{a}=2m_e$, about a factor of two weaker than the TEXONO curve. Because TEXONO targets discrete nuclear lines while
the present HighER projection uses a broad ROI to cover several signal topologies, this factor-of-two difference should be regarded as indicative. Once the decay channel becomes kinematically accessible above
\(2m_e\), the projected limit improves rapidly and reaches an optimum of
\(1.6\times10^{-14}\) at \(m_a\simeq1.10\,\mathrm{MeV}\). It then
turns upward and weakens toward the high-mass endpoint near \(2.2\,\mathrm{MeV}\).

\begin{figure}[htbp]
    \centering
    \includegraphics[width=0.9\linewidth]{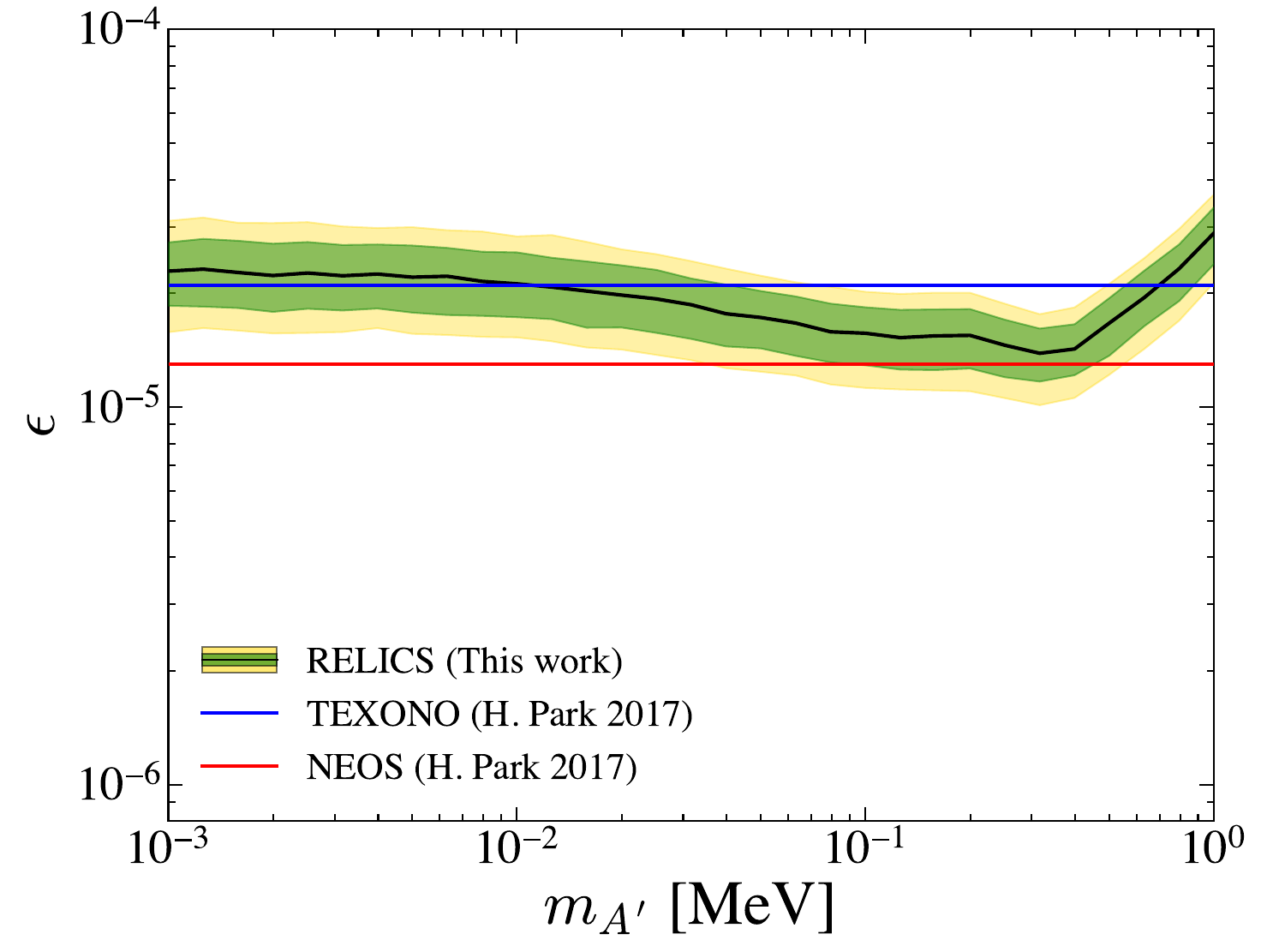}
   \caption{Projected sensitivity to the kinetic mixing parameter
$\epsilon$ of dark photons for the nominal exposure of RELICS. The TEXONO and NEOS constraints at 95\% C.L. are from the reinterpretation by Ref.~\cite{Park:2017prx}.}
\label{fig:sstv_dp}
   
\end{figure}

For DP shown in Fig.~\ref{fig:sstv_dp}, we derive
projected 90\% C.L. upper limits on the kinetic mixing $\epsilon$ for
$1\ \mathrm{keV}\leq m_{A'}\leq1\ \mathrm{MeV}$. The projected limit varies from $2.3\times10^{-5}$ at $1\ \mathrm{keV}$ to a shallow
minimum of $1.4\times10^{-5}$ near
$m_{A'}\simeq320\ \mathrm{keV}$, and rises to
$2.9\times10^{-5}$ at $1\ \mathrm{MeV}$. This behavior follows from the
expected signal yield: for $m_{A'}\ll m_e$, the predicted rate varies only weakly with the DP mass, so the projected limit changes little over most of the range and reaches a shallow minimum near $320\ \mathrm{keV}$. Near this minimum, the signal spectrum shifts toward higher energies, improving its separation from the broad background maximum around $200$--$350\ \mathrm{keV}$, while the signal rate begins to decline. Above the optimum, the reduced rate dominates over the change in spectral shape, and the sensitivity becomes worse.

For comparison, we show the 95\% C.L. TEXONO and NEOS limits obtained from the reinterpretation by Ref.~\cite{Park:2017prx}. These limits are
inferred from total event counts in broad MeV-scale windows. In contrast, the RELICS sensitivity is obtained from a binned likelihood using the HighER energy spectrum. Although the nominal exposure of RELICS is smaller, the additional spectral-shape information compensates for some of this difference. Consequently, the projected RELICS limit lies close to the TEXONO and the NEOS bound. This demonstrates the potential of RELICS to probe DPs over this mass range, complementing existing reactor DP searches.

\section{Conclusion}
\label{sec:conclusion}

We have evaluated the projected sensitivity of RELICS to new physics through ER signals in its dual-phase liquid xenon detector. Using reactor-induced signal models, simulated backgrounds, and detector-response effects, we performed a binned profile-likelihood analysis for a nominal exposure of $\sim5$ kg·yr. The study covers NMM, MCPs, ALPs, and DPs, demonstrating the breadth of the ER channel alongside the primary search for CE$\nu$NS.

In the LowER analysis, the projected median 90\% C.L. upper limit on the NMM is $5.6\times10^{-11}\,\mu_B$, within a factor of 1.9 of the GEMMA reactor constraint. For MCPs, the projected sensitivity on charge reaches approximately $3.4\times10^{-6}\,e$ at low masses and remains at or below approximately $10^{-5}\,e$ for masses up to about 300 keV. These results demonstrate the potential of RELICS to probe interactions that enhance the ER spectrum at low energies.

The HighER analysis extends this reach to reactor-produced light bosons. The projected sensitivities to the ALP–photon and ALP–electron couplings reach approximately $1.6\times10^{-5}\,\mathrm{GeV}^{-1}$ near an ALP mass of 2~MeV and $1.2\times10^{-7}$ near 1.04\,MeV, respectively. Nuclear-transition production provides additional sensitivity to products of ALP–nucleon and electromagnetic couplings, probing complementary production and detection channels. For DPs with masses from 1 keV to 1 MeV, the sensitivity on the kinetic-mixing parameter is expected to lie between $1.4\times10^{-5}$ and $2.9\times10^{-5}$, with the strongest sensitivity near 320 keV.

These projections depend on the assumed reactor fluxes, background model, and detector performance. Measurements of the backgrounds at the experimental site and validation of the detector response will therefore be important for establishing the achievable sensitivity. Further suppression of environmental and material-induced backgrounds, together with improved low-energy detection efficiency and increased exposure, could strengthen the reach. The present study shows that electronic recoils provide a complementary route to investigating neutrino electromagnetic properties and hidden-sector particles with RELICS.

RELICS is supported by National Key R\&D program from the Ministry of Science and Technology of China (No.\,2021YFA1601600), Natural Science Foundation of China (Nos.\,12275267, 12521007, 12405129, 12375095, 12250011, 12305121, W2543014), Ministry of Education of China (No.\,SRICSPYF-ZY2025028), Beijing Natural Science Foundation (Nos.\,QY23088, QY25008), Guangzhou Municipal Science and Technology Project (No.\,2025A04J5409), Zhejiang Provincial Natural Science Foundation of China (No.\,LQKWL26A0501), Pengcheng Peacock Program Supporting Research Funding (Class C, No.\,KQ002778), and the CUHK-Shenzhen University Development Fund (No.\,UDF01003491).

H. Dai and Y. Yue contributed equally to this work.

\appendix

\section{MCP production cross section}
\label{app:mcp-production}

\subsection{Differential cross section}
\label{subsec:MCP_diff_xsec_1}

We consider the Compton-like production process
\begin{equation}
 \gamma(k)+e^-(p)\longrightarrow e^-(p')+\chi(q_1)+\bar\chi(q_2),
 \label{eq:mcp-process}
\end{equation}
where $\chi$ is the MCP.

The target electron is assumed to be initially at rest, the incident photon has laboratory
energy $E_\gamma$, and $E_\chi$ denotes the
energy of the labeled particle $\chi(q_1)$ in the lab frame. 

We choose the direction of the initial photon as the $+z$ axis, and define,
\begin{equation}
\begin{aligned}
 q&= q_1+q_2,\qquad Q^2=q^2,\\
s&=(p+k)^2=\me^2+2\me E_\gamma.
\label{eq:mcp-invariants}	
\end{aligned}
\end{equation}
We use the K\"all\'en function
$\lambda(x,y,z)=x^2+y^2+z^2-2xy-2xz-2yz$ and the speed
$\beta_\chi=\sqrt{1-4\mc^2/Q^2}$ of either produced particle in
the pair rest frame.

Then the differential cross section is given by
\begin{equation}
	d \sigma_{\rm MCP}=w(Q^2)\Mbar\,\dd Q^2\,\dd c_p\,\dd\mu\,\dd\phi,
	\label{eq:mcp-me-to-sigma}
\end{equation}
where 
\begin{equation}
	w(Q^2)=\frac{\lambda^{1/2}(s,\me^2,Q^2)\beta_\chi}
	{2048\pi^4s(s-\me^2)},
	\label{eq:mcp-weight}
\end{equation}
and 
\begin{equation}
\begin{aligned}
	\mathcal M=
	&\frac{\epsilon e^3}{Q^2}\bar u(q_1)\gamma_\mu v(q_2) \varepsilon_\nu(k)\\
	&\quad\times\bar u(p')\gamma^\mu
	\frac{\slsh p+\slsh k+\me}{s-\me^2}
	\gamma^\nu u(p) +\\
	&\frac{\epsilon e^3}{Q^2}\bar u(q_1)\gamma_\mu v(q_2) \varepsilon_\nu(k)\\
	&\quad\times\bar u(p')\gamma^\nu
	\frac{\slsh p-\slsh q+\me}{(p-q)^2-\me^2}
	\gamma^\mu u(p).
\end{aligned}
\end{equation}
The four phase-space variables $(Q^2,c_p,\mu,\phi)$ are defined as follows.
$c_p=\cos\theta_p$ is the cosine of the zenith angle between $\hat{\mathbf k}_{\rm cm}$ and
$\hat{\mathbf q}_{\rm cm}$, where $\hat{\mathbf k}_{\rm cm}$ and
$\hat{\mathbf q}_{\rm cm}$ denote the unit vectors along the incident photon
and pair momenta $q$ in the CM frame.  
$\mu=\cos\theta_\chi$ and
$\phi=\phi_\chi$ represent the cosine of zenith angle and the azimuthal angle of $q_1$ in the rest frame of $\chi \bar{\chi}$ pair (frame with ${\mathbf q} = 0$) where $\hat{\mathbf q}_{\rm cm}$ is chosen to be the z-direction. 

Then, we can boost back to the lab frame, and obtain
\begin{equation}
	E_\chi=A+B\mu+C\sqrt{1-\mu^2}\cos\phi.
	\label{eq:mcp-energy}
\end{equation}
where 
\begin{align}
	A&=\tfrac12\gamma_{\rm cm}(E_Q+\beta_{\rm cm}p_Qc_p),\nonumber\\
	B&=\tfrac12\gamma_{\rm cm}\beta_\chi
	(p_Q+\beta_{\rm cm}E_Qc_p),\nonumber\\
	C&=-\tfrac12\gamma_{\rm cm}\beta_{\rm cm}\beta_\chi
	\sqrt{Q^2}\sqrt{1-c_p^2}.
	\label{eq:mcp-ABC}
\end{align}
and 
\begin{align}
	E_Q&=\frac{s-\me^2+Q^2}{2\sqrt{s}},&
	p_Q&=\frac{\lambda^{1/2}(s,\me^2,Q^2)}{2\sqrt{s}},\nonumber\\
	\beta_{\rm cm}&=\frac{E_\gamma}{E_\gamma+\me},&
	\gamma_{\rm cm}&=\frac{E_\gamma+\me}{\sqrt{s}}.
	\label{eq:mcp-cm-parameters}
\end{align}

Therefore, the differential cross section is given by 
\begin{align}
	\frac{d\sigma_{\rm MCP}}{d E_\chi}
	&=\int_{4\mc^2}^{(\sqrt{s}-\me)^2} d Q^2\,w(Q^2)
	\int_{c_{p,\min}}^{c_{p,\max}} d c_p\nonumber\\
	&\quad\times\int_{\mu_-}^{\mu_+} d\mu\,
	\frac{\Mbar(\phi_+)+\Mbar(\phi_-)}{\sqrt{K(\mu)}},
	\label{eq:mcp-spectrum}
\end{align}
where $\phi_+$ and $\phi_-$ represent the two solutions of Eq.~\eqref{eq:mcp-energy} with fixed $\mu$ and $E_\chi$, where
\begin{equation}
	\phi_+=\arccos\xi,\qquad \phi_-=2\pi-\arccos\xi,
	\label{eq:mcp-azimuth}
\end{equation}
with
\begin{equation}
	\xi(\mu)=\frac{E_\chi-A-B\mu}{C\sqrt{1-\mu^2}},
	\label{eq:mcp-xi}
\end{equation}
and the Jacobian \(1/\sqrt{K(\mu)}\) that transforms $\phi$ to $E_\chi$ is given with
\begin{equation}
 K(\mu)=C^2(1-\mu^2)-(E_\chi-A-B\mu)^2.
\label{eq:mcp-jacobian}
\end{equation}
The region of integration will be discussed in the next subsection.

The maximal and minimal values of $E_\chi$ are given by
\begin{equation}
 E_{\chi,\max}=\gamma_{\rm cm}(E_0+\beta_{\rm cm}p_0),
 \label{eq:mcp-emax}
\end{equation}
and
\begin{equation}
 E_{\chi,\min}=\begin{cases}
 \mc,&\substack{\mc<\me\ \text{and}\\
        E_\gamma\geq2\me\mc/(\me-\mc)},\\[5pt]
 \gamma_{\rm cm}(E_0-\beta_{\rm cm}p_0),&\text{otherwise}.
 \end{cases}
 \label{eq:mcp-emin}
\end{equation}
where 
\begin{equation}
E_0=\frac{s+\mc^2-(\me+\mc)^2}{2\sqrt{s}}
\end{equation}
represents the maximal energy of $\chi$ in the CM frame and $p_0=\sqrt{E_0^2-\mc^2}$.

\begin{figure}
    \centering
    \includegraphics[width=0.9\linewidth]{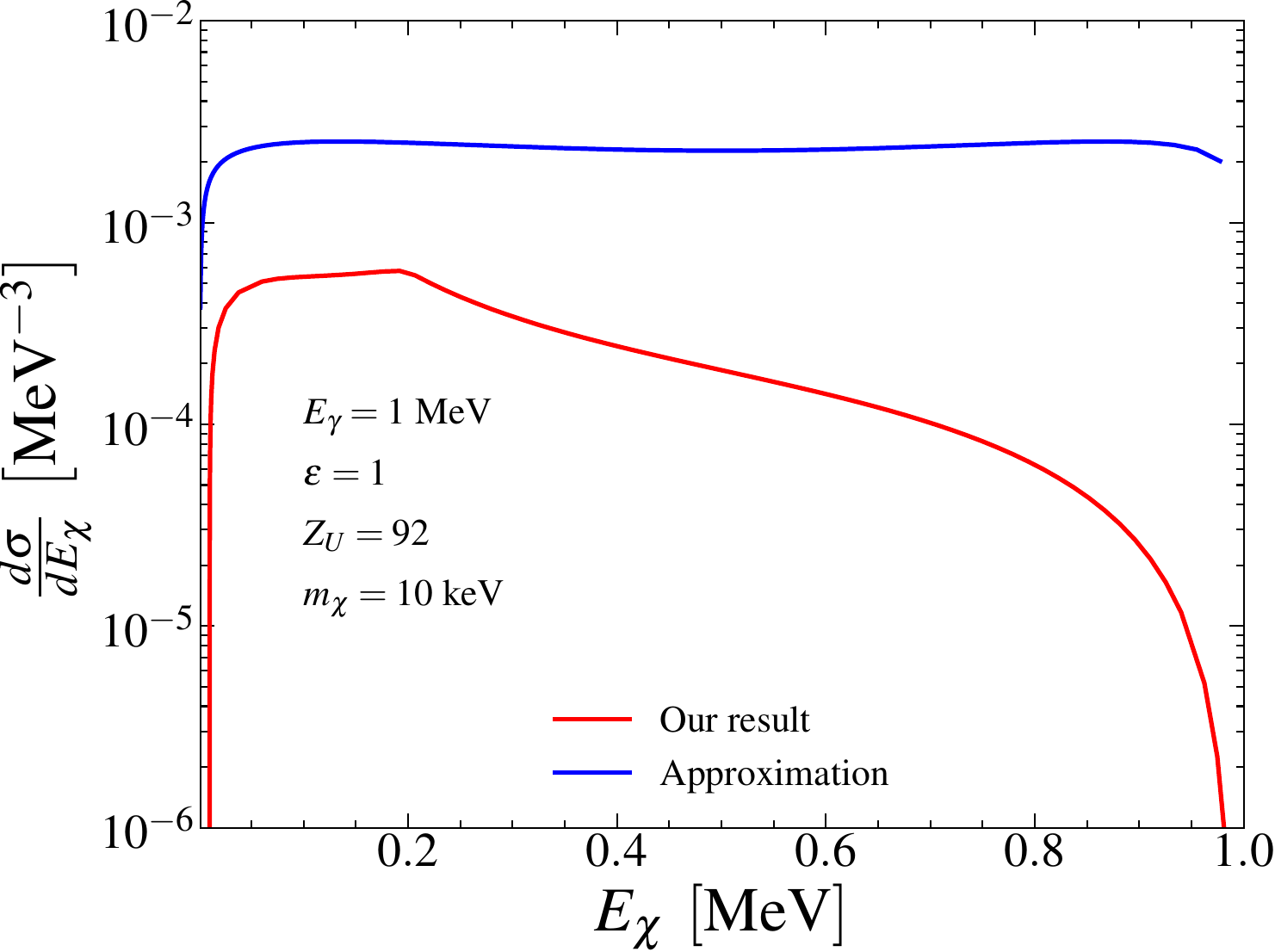}
    \caption{Comparison between the differential cross section given by our calculation (red) and previous approximated formula~\cite{TEXONO:2018nir, CONNIE:2024off} (blue).
}
    \label{fig:diff_cross_section_compare}
\end{figure}

In Fig.~\ref{fig:diff_cross_section_compare}, we have compared the result of the MCP production cross section given by our calculation and the approximated formula given by previous works~\cite{TEXONO:2018nir, CONNIE:2024off}. We can find that the approximated cross section is much larger than our result, especially in high $E_\chi$ region. 

\subsection{Angular limits at fixed observed energy}

Before fixing $E_\chi$, the integration domain is
\begin{gather}
 4\mc^2\leq Q^2\leq(\sqrt{s}-\me)^2,\nonumber\\
 -1\leq c_p,\mu\leq1,\qquad 0\leq\phi<2\pi.
 \label{eq:mcp-full-domain}
\end{gather}
The production threshold is
$E_\gamma\geq2\mc(1+\mc/\me)$.

At fixed $E_\chi$ and $Q^2$, given Eq.~\eqref{eq:mcp-energy}, we have
\begin{equation}
(E_\chi - A)^2=(B\mu+C\sqrt{1-\mu^2}\cos\phi)^2 \le B^2 + C^2,
\label{eq:cp_inequation}
\end{equation}
for $\mu \in [-1, 1]$ and $\phi \in [0, 2 \pi)$.
We therefore define the interval $I_{c_p}$ as all of $c_p$ that makes the inequality in Eq.~\eqref{eq:cp_inequation} holds. Then the interval of integration for $c_p$ is given by
\begin{equation}
I_{c_p} \cap [-1, 1].
\label{eq:c_p_region}
\end{equation} 

For $\mu$, when the $E_\chi$, $Q^2$, and $c_p$ are fixed, the only requirement is that $|\cos\phi| < 1$. Solving this inequality, we have
\begin{equation}
\mu \in I_\mu = [\mu_-, \mu_+],\qquad \mu_\pm=\mu_0\pm r,
\end{equation}
where
\begin{equation}
	\mu_0=\frac{B(E_\chi-A)}{D},\qquad
	r=\frac{|C|\sqrt{\Delta}}{D},
	\label{eq:mcp-mu-parameters}
\end{equation}
with 
\begin{equation}
 D=B^2+C^2,\qquad \Delta=D-(E_\chi-A)^2.
 \label{eq:mcp-support}
\end{equation}
Then the interval of integration for $\mu$ is given by
\begin{equation}
	I_{\mu} \cap [-1, 1].
	\label{eq:mu_region}
\end{equation} 

\subsection{Cross check}
\label{subsec:MCP_diff_xsec_2}

We also use another method to calculate the total cross section as cross check.
For the process:
\begin{equation}
 \gamma+e^-\to e^- + \gamma^* \to e^-+\chi+\bar\chi,
\end{equation}
	
The cross section can also be given by the following formula~\cite{Beranek:2013yqa, Gninenko:2018ter}
	
\begin{equation}
\begin{aligned}
d \sigma ( \gamma+e^-\to e^-+\chi+\bar\chi)=d \sigma\left( \gamma+e^-\to e^- + \gamma^* \right)\\
\times \frac{Q_\chi^2}{12 \pi^2} \frac{d q^2}{q^2} \sqrt{1-\frac{4 m_\chi^2}{q^2}}\left(1+\frac{2 m^2_{\chi}}{q^2}\right). \end{aligned}
\label{eq:n_to_nminus1}
\end{equation}

\begin{figure}
    \centering
    \includegraphics[width=0.9\linewidth]{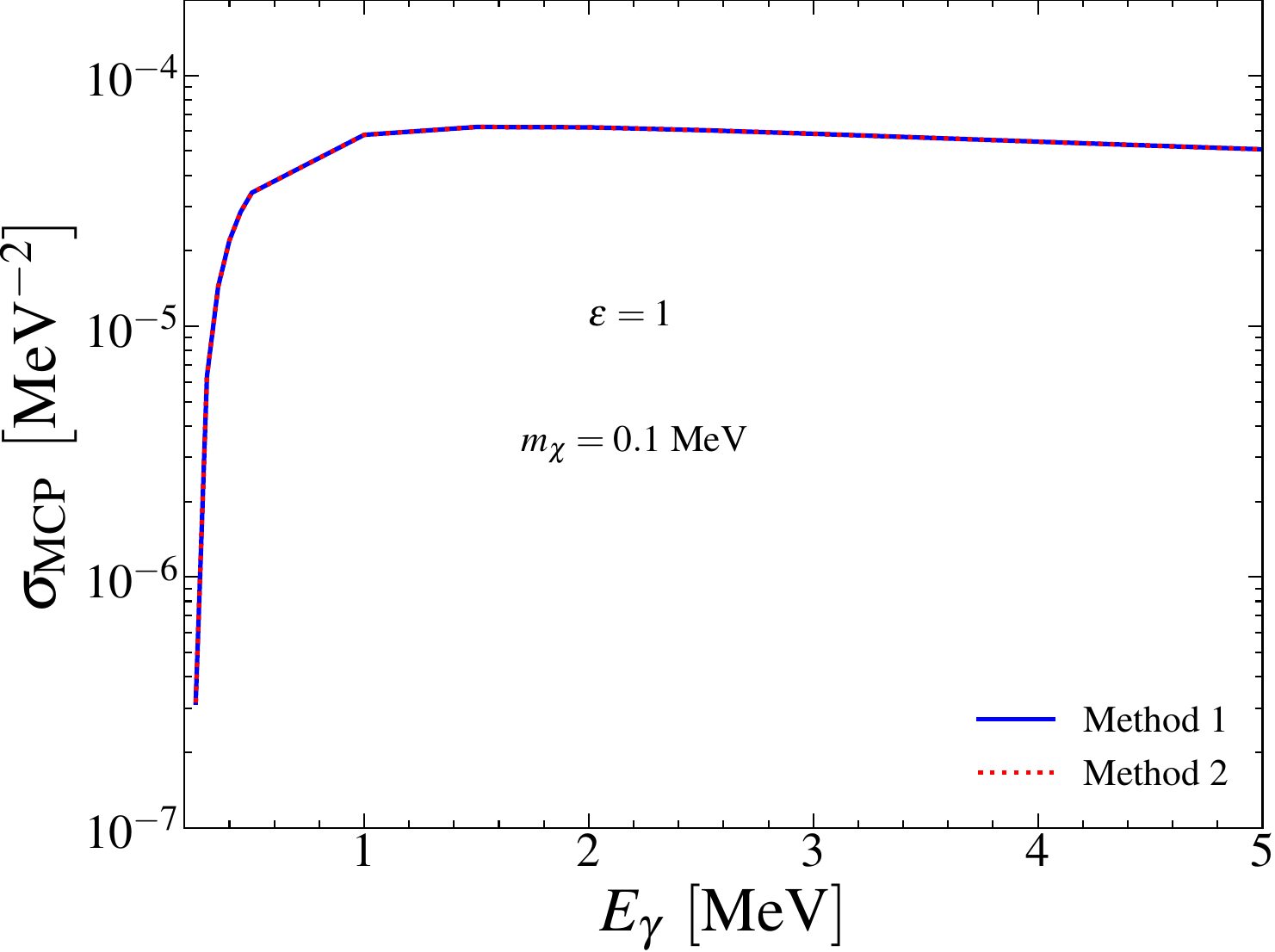}
    \caption{Comparison between the total cross section given by different methods. Method 1 (blue solid line): method given by Sec.(\ref{subsec:MCP_diff_xsec_1}), Method 2 (red dotted line): method given by Sec.(\ref{subsec:MCP_diff_xsec_2}).
}
    \label{fig:total_cross_section_check}
\end{figure}

In our case, the cross section $d \sigma\left( \gamma+e^-\to e^- + \gamma^* \right)$ is exactly the cross section of the Compton-like process of DP when taking $\epsilon = 1$ and $m_{A'} = \sqrt{Q^2}$. The region of integration of the invariant mass of the virtual photon is given by:
\begin{equation}
4 m^2_\chi <q^2 < (\sqrt{s} - m_e)^2
\end{equation} 
Therefore, we can use this formula to obtain the total cross section of the MCP production process as a cross check of the result given in Sec.(\ref{subsec:MCP_diff_xsec_1}).
In Fig.~\ref{fig:total_cross_section_check}, we have compared the total cross section given by these two methods, we can find that they fit with each other.

\section{DP cross section}
\label{app:DP-cross-section}

For an electron initially at rest, the differential cross section of the DP production process is
\begin{equation}
	\begin{aligned}
		\frac{d \sigma^C_{\rm DP}}{d E_{A'}}=&\frac{4 \pi  \alpha ^2 \epsilon^2 m_e }{\left(s -m_e^2\right)^4 \left(u - m_e^2\right)^2}\left(2 m_{A'}^4 \left(s - m_e^2\right) \left(m_e^2-u\right) \right. \\
		&\left.+2 m_{A'}^2 \left(m_e^4 (s+u)-4 m_e^2 s u+s u (s+u)\right) \right. \\
		&\left. +6 m_e^8 
		-m_e^4 \left(3 s^2+14 s u+3 u^2\right) \right. \\
		&\left.+m_e^2 (s+u) \left(s^2+6 s u+u^2\right) 
		-s u \left(s^2+u^2\right)\right)
	\end{aligned}
\end{equation}
where $s$ and $u$ are the Mandelstam variables.

After reaching the detector, dark photons can generate ER signals through inverse Compton-like scattering, absorption, or decay. The inverse Compton-like process,
\begin{equation}
	A' + e^- \rightarrow \gamma + e^- ,
\end{equation}
is related to the corresponding production process by
\begin{equation}
	\frac{d \sigma^{\rm iC}_{\rm DP}}{d E_r}
	=
	\frac{2}{3}
	\frac{\left(s-m_e^2\right)^2}
	{\left(m_{A'}^2+s-m_e^2\right)^2
		- 4 m_{A'}^2 s}
	\frac{d \sigma^C_{\rm DP}}{d E_{A'}} .
	\label{eq}
\end{equation}
In addition, dark photons can be absorbed by xenon atoms through a process analogous to photoelectric absorption. The corresponding cross section can be approximated as~\cite{Pospelov:2008jk, Bloch:2016sjj}
\begin{equation}
	\sigma^{\rm A}_{\rm DP}
	=
	\frac{\epsilon^2}{\beta_{A'}}
	\sigma_{\rm PE},
	\label{eq}
\end{equation}
where $\beta_{A'}=|\vec{p}_{A'}|/E_{A'}$ and $\sigma_{\rm PE}$ is the photoelectric cross section in xenon.

For $m_{A'}>2m_e$, the decay channel
\begin{equation}
	A' \rightarrow e^-e^+
\end{equation}
becomes kinematically accessible. In the mass range considered here, where decays into heavier charged leptons and hadrons are not relevant, the corresponding decay width is
\begin{equation}
	\Gamma_{A'\to e^-e^+}
	=
	\frac{1}{3}\epsilon^2\alpha m_{A'}
	\sqrt{1-\frac{4m_e^2}{m_{A'}^2}}
	\left(
	1+\frac{2m_e^2}{m_{A'}^2}
	\right).
	\label{eq}
\end{equation}
The survival probability during propagation and the probability for a DP to decay inside the detector are evaluated using the general formalism introduced in Sec.~\ref{sec:signal}. For the inverse Compton-like, absorption, and decay channels considered here, we assume that the visible final-state energy is fully contained in the detector and therefore take $E_{\rm dep}\simeq E_{A'}$.

\section{ALP cross section}
\label{app:ALP-cross-section}

\subsection{ALP-photon coupling}

The differential production cross section of the Primakoff process is~\cite{Aloni:2019ruo, AristizabalSierra:2020rom}
\begin{equation}
	\begin{aligned}
		\frac{d\sigma^{\rm P}_{\rm ALP}}{dt}
		&=
		2\alpha Z^2F^2(t)g_{a\gamma\gamma}^2
		\frac{m_N^4}
		{t^2(m_N^2-s)^2(t-4m_N^2)^2}
		\\
		&\quad\times
		\left[
		m_a^2t(m_N^2+s)
		-m_a^4m_N^2
		-t\left((m_N^2-s)^2+st\right)
		\right],
		\label{eq}
	\end{aligned}
\end{equation}
where $s$ and $t$ are the Mandelstam variables, $Z$ and $m_N$ are the atomic number and nuclear mass of the target, respectively, and $F(t)$ is the corresponding form factor. Following Ref.~\cite{AristizabalSierra:2020rom}, we use an atomic form factor~\cite{Tsai:1973py} at small momentum transfer and the Helm nuclear form factor~\cite{Helm:1956zz} at larger momentum transfer,
\begin{equation}
	F(t)= \begin{cases} \frac{a^2_0 t}{1 - a^2_0 t} & |t|<7.39 m^2_e \\ 3 \frac{j_1(q R_1)}{q R_1}e^{-\frac{q^2 s^2}{2}} & |t|>7.39 m^2_e \end{cases},
\end{equation}
with
\begin{equation}
	\label{eq:a-parameter-Atomic-FF}
	a_0 = \frac{184.15}{\sqrt{2.718}}\frac{1}{Z^{1/3}m_e}\ .
\end{equation}

The differential cross section of the inverse Primakoff process is
\begin{equation}
	\begin{aligned}
		&\frac{d\sigma^{\rm iP}_{\rm ALP}}{dt}
		=
		-4\alpha Z^2F^2(t)g_{a\gamma\gamma}^2
		\frac{m_N^4}
		{t^2(t-4m_N^2)^2}
		\\
		&\times
		\frac{
			m_a^4m_N^2
			-m_a^2t(m_N^2+s)
			+t\left[m_N^4-2m_N^2s+s(s+t)\right]
		}{
			m_a^4-2m_a^2(m_N^2+s)+(m_N^2-s)^2
		}.
		\label{eq}
	\end{aligned}
\end{equation}
For detection in RELICS, $Z$ and $m_N$ correspond to those of xenon.

Photon-coupled ALPs can also decay through
$a\rightarrow\gamma\gamma$, with decay width
\begin{equation}
	\Gamma_{a\rightarrow\gamma\gamma}
	=
	\frac{g_{a\gamma\gamma}^2m_a^3}{64\pi}.
	\label{eq}
\end{equation}
The survival probability from the reactor to RELICS and the probability for an ALP to decay inside the detector are evaluated using the general decay formalism introduced in Sec.~\ref{sec:signal}. Since the decay width scales as $m_a^3$, the decay contribution becomes increasingly important as the ALP mass increases.

\subsection{ALP--electron coupling}

The differential production cross section of the Compton-like process is~\cite{Brodsky:1986mi, AristizabalSierra:2020rom}
\begin{equation}
	\begin{aligned}
		\frac{d\sigma^{\rm C}_{\rm ALP}}{dE_a}
		=&
		\frac{Z\pi g_{aee}^2\alpha x}
		{4\pi(s-m_e^2)(1-x)E_{\gamma'}}
		\bigg[
		x-\frac{2m_a^2s}{(s-m_e^2)^2}
		\\
		&
		+\frac{2m_a^2}{(s-m_e^2)^2}
		\left(
		\frac{m_e^2}{1-x}
		+\frac{m_a^2}{x}
		\right)
		\bigg],
		\label{eq}
	\end{aligned}
\end{equation}
where
\begin{equation}
	x
	=
	1-\frac{E_a}{E_{\gamma'}}
	+\frac{m_a^2}{2E_{\gamma'}m_e}.
\end{equation}

The axioelectric process~\cite{Dimopoulos:1986mi, Avignone:1988bv, Pospelov:2008jk, Derevianko:2010kz, AristizabalSierra:2020rom},
\begin{equation}
	a+e^-+N\rightarrow e^-+N,
\end{equation}
is related to the photoelectric effect, with cross section
\begin{equation}
	\sigma^{\rm AE}_{\rm ALP}
	=
	\frac{g_{aee}^2}{\beta_a}
	\frac{3E_a^2}{16\pi\alpha m_e^2}
	\left(
	1-\frac{\beta_a^{2/3}}{3}
	\right)
	\sigma_{\rm PE},
	\label{eq}
\end{equation}
where $\beta_a=|\vec{p}a|/E_a$ and $\sigma_{\rm PE}$ is the photoelectric cross section in xenon~\cite{Berger2010XCOM}.

The second detection channel is inverse Compton-like scattering,
\begin{equation}
	a+e^-\rightarrow\gamma+e^- ,
\end{equation}
whose total cross section is
\begin{widetext}
	\begin{equation}
		\begin{aligned}
			\sigma^{\rm iC}_{\rm ALP}= &\frac{\alpha  g_{aee}^2}{8 m_e^2 \left(E_a^2-m_a^2\right) \left(2 E_a m_e+m_a^2\right) \left(m_e (2 E_a+m_e)+m_a^2\right)^2}\\
			& \left(\left(4 E_a^2 m_e^2+m_a^4-4 m_a^2 m_e^2\right) \left(m_e (2 E_a+m_e)+m_a^2\right)^2 \log \left(\frac{ E_a+m_e + \sqrt{E_a^2-m_a^2}}{E_a + m_e -\sqrt{E_a^2-m_a^2} }\right) \right.\\
			&\left.+2 m_e \sqrt{E_a^2-m_a^2} \left(4 m_a^2 m_e^2 \left(-E_a^2+3 E_a m_e+m_e^2\right)-4 E_a^2 m_e^3 (3 E_a+m_e)+m_a^4 m_e (5 E_a+7 m_e)+2 m_a^6\right)\right)\, .
		\end{aligned}
	\end{equation}
\end{widetext}

The decay width of 
\begin{equation}
	a\rightarrow e^+e^-
\end{equation}
is given by
\begin{equation}
	\Gamma_{a\rightarrow e^+e^-}
	=
	\frac{g_{aee}^2m_a}{8\pi}
	\sqrt{1-4\frac{m_e^2}{m_a^2}}.
	\label{eq}
\end{equation}

\subsection{ALP--nucleon coupling}

The ALP production rate for each transition can be obtained by rescaling the corresponding photon-emission rate. For the neutron-capture process $n+p\rightarrow d+a$, the ratio between the ALP and photon emission widths is~\cite{Donnelly:1978ty, Barroso:1981bp, TEXONO:2006spf}
\begin{equation}
	\label{eq:m1-transition-neutron-capture}
	\left(\frac{\Gamma_a}{\Gamma_\gamma}\right)_{\text{pn}}
	=\frac{1}{2\pi\alpha}\left(\frac{|\vec p_a|}{|\vec p_\gamma|}\right)^3
	\left(\frac{g_{ann}^{(1)}}{\mu_1}\right)^2\ ,
\end{equation}
while for the other nuclear de-excitation transitions,
\begin{equation}
	\begin{aligned}
		\left(\frac{\Gamma_a}{\Gamma_\gamma}\right)_{\text{M}J}
		=&\frac{1}{\pi\alpha}\left(\frac{1}{1+\delta^2}\right)
		\left(\frac{J}{J+1}\right)
		\left(\frac{|\vec p_a|}{|\vec p_\gamma|}\right)^{2J+1}\\
		&\left(\frac{g_{ann}^{(0)} \beta  + g_{ann}^{(1)}}
		{(\mu_0-1/2)\beta + (\mu_1 - \eta)}\right)^2\ .
		\label{eq:ALP_nucelon_de-exitation}
	\end{aligned}
\end{equation}
Here, $\mu_0=\mu_p+\mu_n\simeq0.88$ and
$\mu_1=\mu_p-\mu_n\simeq4.71$, while the nuclear parameters
$\delta$, $J$, $\beta$, and $\eta$ for the individual transitions are taken from Ref.~\cite{TEXONO:2006spf}.

Unlike ALPs produced from the continuous reactor photon spectrum, ALPs generated through these nuclear transitions have discrete energies. The differential ALP flux associated with transition $i$ is
\begin{equation}
	\label{eq:axion-line}
	\left(\frac{\text{d}\Phi_a}{\text{d}E_a}\right)_i= \frac{1}{4 \pi L^2}R_f \Phi_\gamma^i
	\left(\frac{\Gamma_a}{\Gamma_\gamma}\right)_i \mathcal{P}_\text{surv} \,  \delta(E_{\gamma^{\prime}}-E_a)\ ,
\end{equation}
where $R_f$ is the reactor fission rate, $\Phi_\gamma^i$ is the photon yield per fission for transition $i$, $E_a^i$ is the corresponding ALP energy, and $\mathcal{P}_{\rm surv}$ accounts for ALP propagation from the reactor to the detector.

\section{Material radioactivity and background decomposition}
\label{app:material}

Table~\ref{tab:material_activity_inputs} lists the radioactivity measurements used to construct the background model. Most values were measured with the GeTHU-I HPGe detector at CJPL, while the PMT-base and flange values were taken from Ref.~\cite{PandaX-4T:2021lbm}. Entries marked with $<$ represent upper limits. When used in the simulation, their numerical values are adopted as conservative activity inputs. The subscripts $e$ and $l$ denote the early and late chain segments, while PTFE and PEEK denote polytetrafluoroethylene and polyether ether ketone, respectively. For the PS veto, only $^{40}\mathrm{K}$ and the late chain segments are considered; the remaining entries are listed for completeness. For the lead shield, only the $^{210}\mathrm{Pb}$ chain is included, assuming secular equilibrium.

\begin{table*}[!t]
	\centering
	\caption{Radioactivity inputs for the background estimation. Most values were measured with the GeTHU-I HPGe detector at CJPL, while the PMT-base and flange values were taken from Ref.~\cite{PandaX-4T:2021lbm}. Entries marked with $<$ represent upper limits. When used in the simulation, their numerical values are adopted as conservative activity inputs.}
	\label{tab:material_activity_inputs}
	\small
	\begin{tabular}{lccccccccc}
		\toprule
		Component & Unit & $^{60}\mathrm{Co}$ & $^{137}\mathrm{Cs}$ & $^{40}\mathrm{K}$ & $^{232}\mathrm{Th}_{e}$ & $^{232}\mathrm{Th}_{l}$ & $^{238}\mathrm{U}_{e}$ & $^{238}\mathrm{U}_{l}$ & $^{210}\mathrm{Pb}$ \\  
		\midrule
		Steel & mBq/kg & $<1.93$ & $<1.57$ & $<31.6$ & $<5.75$ & $<1.84$ & $<65.0$ & $<6.41$ & $<284$ \\ 
		Copper & mBq/kg & $<14.5$ & $<8.74$ & $<237$ & $<22.9$ & $<32.7$ & $<662$ & $<47.3$ & $<4390$ \\ 
		PTFE & mBq/kg & $<1.70$ & $<0.54$ & $<43.1$ & $<7.30$ & $<2.06$ & $<32.4$ & $<6.09$ & $<35.1$ \\ 
		PE (Hebei) & mBq/kg & $<5.65$ & $<2.65$ & $<95.1$ & $<11.1$ & $<9.89$ & $<137$ & $<17.8$ & $<97.1$ \\ 
		PS veto & mBq/kg & $<1.02$ & $<3.43$ & $<67.0$ & $<8.35$ & $<3.16$ & $<52.3$ & $<9.70$ & $58.7 \pm 15.0$ \\ 
		PMT (R8520) & mBq/PMT & $2.40 \pm 0.06$ & $<0.07$ & $7.87 \pm 1.11$ & $<0.44$ & $<0.14$ & $<1.40$ & $<0.22$ & $<2.14$ \\ 
		PEEK & mBq/kg & $<1.56$ & $<2.37$ & $<97.7$ & $<35.8$ & $6.34 \pm 2.27$ & $176 \pm 44$ & $148 \pm 10$ & $<110$ \\ 
		PMT base & mBq/piece & $<0.07$ & $<0.13$ & $<2.36$ & $0.25 \pm 0.31$ & $<0.07$ & $1.89 \pm 0.95$ & $0.64 \pm 0.13$ & --- \\ 
		Flanges/bolts & mBq/kg & $<1.15$ & $<1.09$ & $26 \pm 13$ & $3.3 \pm 2.8$ & $2.6 \pm 1.8$ & $<16$ & $0.48 \pm 1.33$ & --- \\ 
		Lead & Bq/kg & $<0.00256$ & $<0.00819$ & $<0.0582$ & $<0.0143$ & $<0.0118$ & $<3.73$ & $0.129 \pm 0.044$ & $1567 \pm 21$ \\ 
		\bottomrule
	\end{tabular}
\end{table*}

\begin{figure*}
    \centering
    \includegraphics[width=0.95\textwidth]{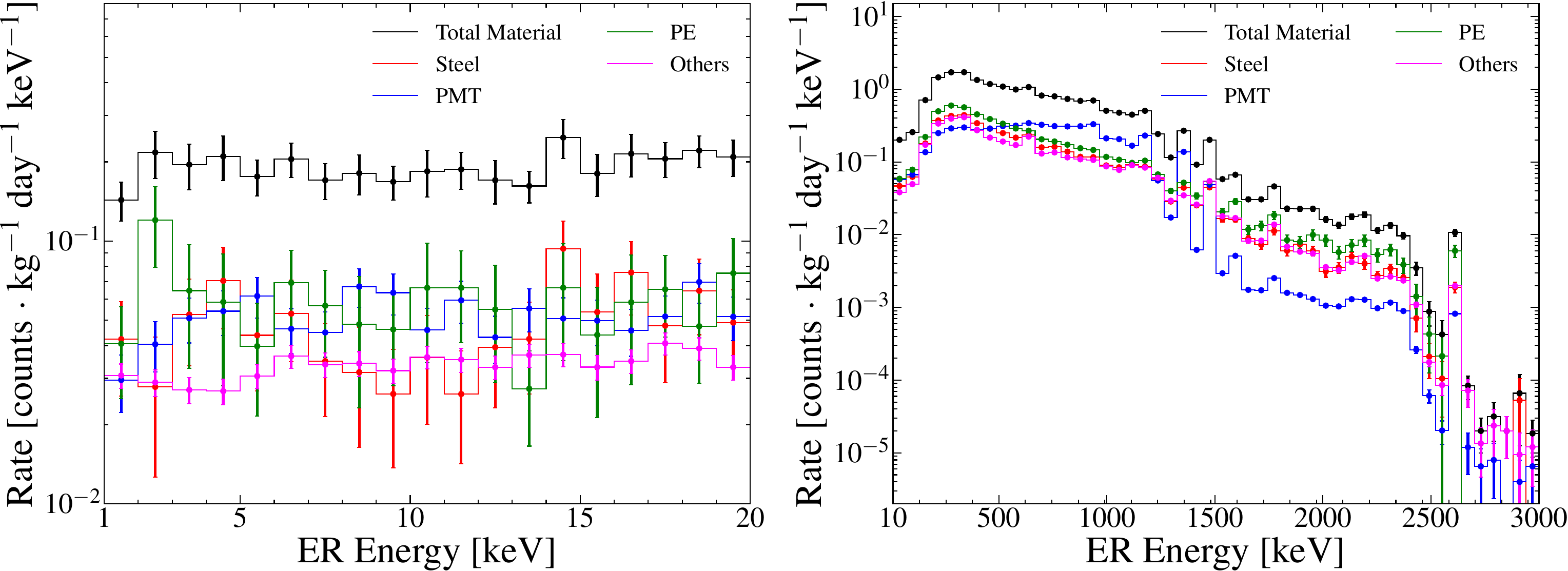}
	\caption{Material ER background distributions from steel (red), PMTs (blue), PE shielding (green), and other components (magenta). The black line represents the total material ER background. The lead shielding layer is not included; its contribution is evaluated separately in Sec.~\ref{sec:background:lead}.}
	\label{fig:material_ER_components}
\end{figure*}

\begin{figure*}
    \centering
    \includegraphics[width=0.95\textwidth]{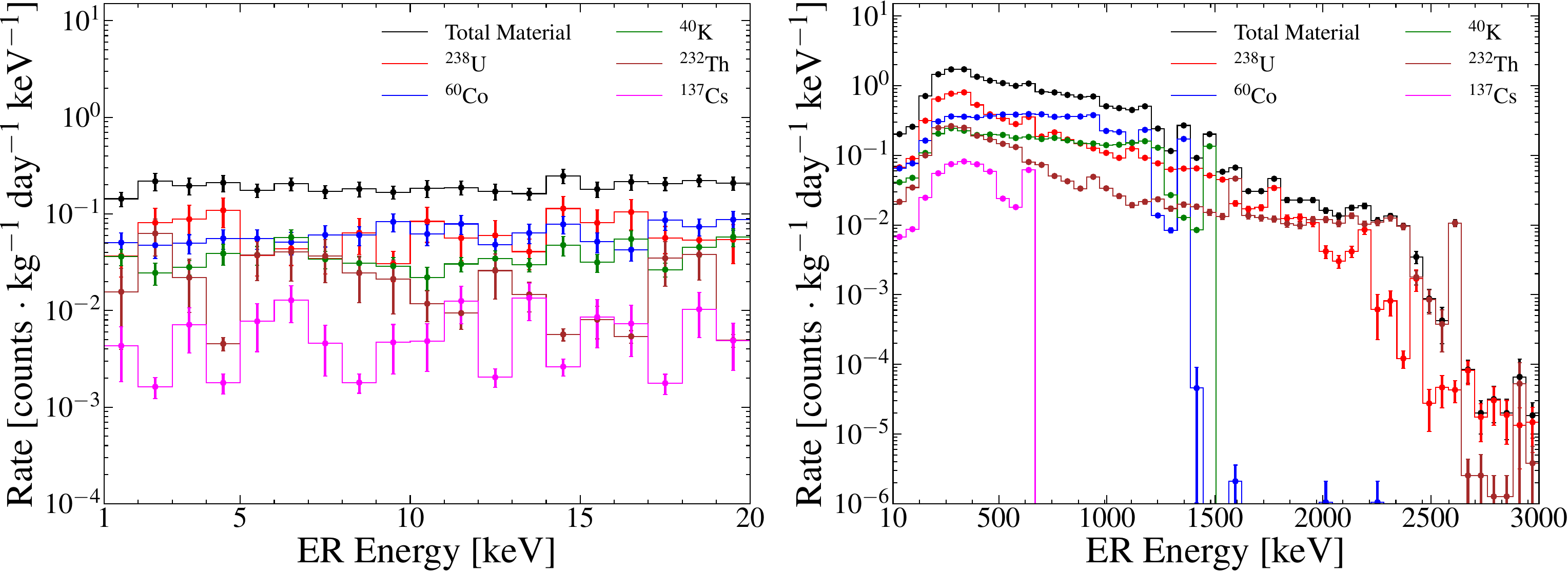}
	\caption{Material ER background spectra decomposed by contaminant nuclides in the [1, 20] keV (left) and [10, 3000] keV (right) regions, including the $^{238}\mathrm{U}$ decay chain (red), $^{60}\mathrm{Co}$ (blue), $^{40}\mathrm{K}$ (green), $^{232}\mathrm{Th}$ decay chain (brown) and $^{137}\mathrm{Cs}$ (magenta). The black line represents the total material ER background. The lead shielding layer is not included; its contribution is evaluated separately in Sec.~\ref{sec:background:lead}.}
	\label{fig:material_ER_isotopes}
\end{figure*}

Based on these inputs, the ER background from all materials except the lead shielding layer is evaluated. Its decomposition by detector component and by contaminant nuclide is shown in Figs.~\ref{fig:material_ER_components} and~\ref{fig:material_ER_isotopes}, respectively. The lead shielding layer is treated separately in Sec.~\ref{sec:background:lead} and is not included in these figures.

\clearpage
\bibliography{reference}

\begin{thebibliography}{82}%
\makeatletter
\providecommand \@ifxundefined [1]{%
 \@ifx{#1\undefined}
}%
\providecommand \@ifnum [1]{%
 \ifnum #1\expandafter \@firstoftwo
 \else \expandafter \@secondoftwo
 \fi
}%
\providecommand \@ifx [1]{%
 \ifx #1\expandafter \@firstoftwo
 \else \expandafter \@secondoftwo
 \fi
}%
\providecommand \natexlab [1]{#1}%
\providecommand \enquote  [1]{``#1''}%
\providecommand \bibnamefont  [1]{#1}%
\providecommand \bibfnamefont [1]{#1}%
\providecommand \citenamefont [1]{#1}%
\providecommand \href@noop [0]{\@secondoftwo}%
\providecommand \href [0]{\begingroup \@sanitize@url \@href}%
\providecommand \@href[1]{\@@startlink{#1}\@@href}%
\providecommand \@@href[1]{\endgroup#1\@@endlink}%
\providecommand \@sanitize@url [0]{\catcode `\\12\catcode `\$12\catcode `\&12\catcode `\#12\catcode `\^12\catcode `\_12\catcode `\%12\relax}%
\providecommand \@@startlink[1]{}%
\providecommand \@@endlink[0]{}%
\providecommand \url  [0]{\begingroup\@sanitize@url \@url }%
\providecommand \@url [1]{\endgroup\@href {#1}{\urlprefix }}%
\providecommand \urlprefix  [0]{URL }%
\providecommand \Eprint [0]{\href }%
\providecommand \doibase [0]{https://doi.org/}%
\providecommand \selectlanguage [0]{\@gobble}%
\providecommand \bibinfo  [0]{\@secondoftwo}%
\providecommand \bibfield  [0]{\@secondoftwo}%
\providecommand \translation [1]{[#1]}%
\providecommand \BibitemOpen [0]{}%
\providecommand \bibitemStop [0]{}%
\providecommand \bibitemNoStop [0]{.\EOS\space}%
\providecommand \EOS [0]{\spacefactor3000\relax}%
\providecommand \BibitemShut  [1]{\csname bibitem#1\endcsname}%
\let\auto@bib@innerbib\@empty
\bibitem [{\citenamefont {Aprile}\ \emph {et~al.}(2022)\citenamefont {Aprile} \emph {et~al.}}]{XENON:2022ltv}%
  \BibitemOpen
  \bibfield  {author} {\bibinfo {author} {\bibfnamefont {E.}~\bibnamefont {Aprile}} \emph {et~al.} (\bibinfo {collaboration} {XENON}),\ }\bibfield  {title} {\bibinfo {title} {{Search for New Physics in Electronic Recoil Data from XENONnT}},\ }\href {https://doi.org/10.1103/PhysRevLett.129.161805} {\bibfield  {journal} {\bibinfo  {journal} {Phys. Rev. Lett.}\ }\textbf {\bibinfo {volume} {129}},\ \bibinfo {pages} {161805} (\bibinfo {year} {2022})},\ \Eprint {https://arxiv.org/abs/2207.11330} {arXiv:2207.11330 [hep-ex]} \BibitemShut {NoStop}%
\bibitem [{\citenamefont {Zeng}\ \emph {et~al.}(2025)\citenamefont {Zeng} \emph {et~al.}}]{PandaX:2024cic}%
  \BibitemOpen
  \bibfield  {author} {\bibinfo {author} {\bibfnamefont {X.}~\bibnamefont {Zeng}} \emph {et~al.} (\bibinfo {collaboration} {PandaX}),\ }\bibfield  {title} {\bibinfo {title} {{Exploring New Physics with PandaX-4T Low Energy Electronic Recoil Data}},\ }\href {https://doi.org/10.1103/PhysRevLett.134.041001} {\bibfield  {journal} {\bibinfo  {journal} {Phys. Rev. Lett.}\ }\textbf {\bibinfo {volume} {134}},\ \bibinfo {pages} {041001} (\bibinfo {year} {2025})},\ \Eprint {https://arxiv.org/abs/2408.07641} {arXiv:2408.07641 [hep-ex]} \BibitemShut {NoStop}%
\bibitem [{\citenamefont {Akerib}\ \emph {et~al.}(2026)\citenamefont {Akerib} \emph {et~al.}}]{LZ:2025zpw}%
  \BibitemOpen
  \bibfield  {author} {\bibinfo {author} {\bibfnamefont {D.~S.}\ \bibnamefont {Akerib}} \emph {et~al.} (\bibinfo {collaboration} {LZ}),\ }\bibfield  {title} {\bibinfo {title} {{Search for New Physics via Low-Energy Electron Recoils with a 4.2 Tonne-Year Exposure from the LZ Experiment}},\ }\href {https://doi.org/10.1103/wnxl-yf95} {\bibfield  {journal} {\bibinfo  {journal} {Phys. Rev. Lett.}\ }\textbf {\bibinfo {volume} {137}},\ \bibinfo {pages} {101803} (\bibinfo {year} {2026})},\ \Eprint {https://arxiv.org/abs/2511.17350} {arXiv:2511.17350 [hep-ex]} \BibitemShut {NoStop}%
\bibitem [{\citenamefont {Singh}\ \emph {et~al.}(2019)\citenamefont {Singh} \emph {et~al.}}]{TEXONO:2018nir}%
  \BibitemOpen
  \bibfield  {author} {\bibinfo {author} {\bibfnamefont {L.}~\bibnamefont {Singh}} \emph {et~al.} (\bibinfo {collaboration} {TEXONO}),\ }\bibfield  {title} {\bibinfo {title} {{Constraints on millicharged particles with low threshold germanium detectors at Kuo-Sheng Reactor Neutrino Laboratory}},\ }\href {https://doi.org/10.1103/PhysRevD.99.032009} {\bibfield  {journal} {\bibinfo  {journal} {Phys. Rev. D}\ }\textbf {\bibinfo {volume} {99}},\ \bibinfo {pages} {032009} (\bibinfo {year} {2019})},\ \Eprint {https://arxiv.org/abs/1808.02719} {arXiv:1808.02719 [hep-ph]} \BibitemShut {NoStop}%
\bibitem [{\citenamefont {Aristizabal~Sierra}\ \emph {et~al.}(2021)\citenamefont {Aristizabal~Sierra}, \citenamefont {De~Romeri}, \citenamefont {Flores},\ and\ \citenamefont {Papoulias}}]{AristizabalSierra:2020rom}%
  \BibitemOpen
  \bibfield  {author} {\bibinfo {author} {\bibfnamefont {D.}~\bibnamefont {Aristizabal~Sierra}}, \bibinfo {author} {\bibfnamefont {V.}~\bibnamefont {De~Romeri}}, \bibinfo {author} {\bibfnamefont {L.~J.}\ \bibnamefont {Flores}},\ and\ \bibinfo {author} {\bibfnamefont {D.~K.}\ \bibnamefont {Papoulias}},\ }\bibfield  {title} {\bibinfo {title} {{Axionlike particles searches in reactor experiments}},\ }\href {https://doi.org/10.1007/JHEP03(2021)294} {\bibfield  {journal} {\bibinfo  {journal} {JHEP}\ }\textbf {\bibinfo {volume} {03}},\ \bibinfo {pages} {294}},\ \Eprint {https://arxiv.org/abs/2010.15712} {arXiv:2010.15712 [hep-ph]} \BibitemShut {NoStop}%
\bibitem [{\citenamefont {Koch}\ and\ \citenamefont {Schult}(1986)}]{Koch:1986aq}%
  \BibitemOpen
  \bibfield  {author} {\bibinfo {author} {\bibfnamefont {H.~R.}\ \bibnamefont {Koch}}\ and\ \bibinfo {author} {\bibfnamefont {O.~W.~B.}\ \bibnamefont {Schult}},\ }\bibfield  {title} {\bibinfo {title} {{SEARCH FOR AXIONS AT THE NUCLEAR POWER REACTOR BIBLIS-A}},\ }\href {https://doi.org/10.1007/BF02776999} {\bibfield  {journal} {\bibinfo  {journal} {Nuovo Cim. A}\ }\textbf {\bibinfo {volume} {96}},\ \bibinfo {pages} {182} (\bibinfo {year} {1986})}\BibitemShut {NoStop}%
\bibitem [{\citenamefont {Cai}\ \emph {et~al.}(2024)\citenamefont {Cai} \emph {et~al.}}]{RELICS:2024opj}%
  \BibitemOpen
  \bibfield  {author} {\bibinfo {author} {\bibfnamefont {C.}~\bibnamefont {Cai}} \emph {et~al.} (\bibinfo {collaboration} {RELICS}),\ }\bibfield  {title} {\bibinfo {title} {{Reactor neutrino liquid xenon coherent elastic scattering experiment}},\ }\href {https://doi.org/10.1103/PhysRevD.110.072011} {\bibfield  {journal} {\bibinfo  {journal} {Phys. Rev. D}\ }\textbf {\bibinfo {volume} {110}},\ \bibinfo {pages} {072011} (\bibinfo {year} {2024})},\ \Eprint {https://arxiv.org/abs/2405.05554} {arXiv:2405.05554 [hep-ex]} \BibitemShut {NoStop}%
\bibitem [{\citenamefont {Bechteler}\ \emph {et~al.}(1984)\citenamefont {Bechteler}, \citenamefont {Faissner}, \citenamefont {Yogeshwar},\ and\ \citenamefont {Seyfarth}}]{bechteler1984spectrum}%
  \BibitemOpen
  \bibfield  {author} {\bibinfo {author} {\bibfnamefont {H.}~\bibnamefont {Bechteler}}, \bibinfo {author} {\bibfnamefont {H.}~\bibnamefont {Faissner}}, \bibinfo {author} {\bibfnamefont {R.}~\bibnamefont {Yogeshwar}},\ and\ \bibinfo {author} {\bibfnamefont {H.}~\bibnamefont {Seyfarth}},\ }\href@noop {} {\emph {\bibinfo {title} {The spectrum of $\gamma$ radiation emitted in the {FRJ-1} ({Merlin}) reactor core and moderator region}}},\ \bibinfo {type} {Tech. Rep.}\ (\bibinfo {year} {1984})\BibitemShut {NoStop}%
\bibitem [{\citenamefont {Faissner}\ \emph {et~al.}(1992)\citenamefont {Faissner}, \citenamefont {Goettlicher}, \citenamefont {Matela},\ and\ \citenamefont {Samm}}]{Faissner:1992ny}%
  \BibitemOpen
  \bibfield  {author} {\bibinfo {author} {\bibfnamefont {H.}~\bibnamefont {Faissner}}, \bibinfo {author} {\bibfnamefont {P.}~\bibnamefont {Goettlicher}}, \bibinfo {author} {\bibfnamefont {H.}~\bibnamefont {Matela}},\ and\ \bibinfo {author} {\bibfnamefont {D.}~\bibnamefont {Samm}},\ }\bibfield  {title} {\bibinfo {title} {{Search for scalar and pseudoscalar bosons emitted in nuclear decays via their interactions}},\ }\href {https://doi.org/10.1007/BF01283546} {\bibfield  {journal} {\bibinfo  {journal} {Z. Phys. A}\ }\textbf {\bibinfo {volume} {341}},\ \bibinfo {pages} {359} (\bibinfo {year} {1992})}\BibitemShut {NoStop}%
\bibitem [{\citenamefont {Altmann}\ \emph {et~al.}(1995)\citenamefont {Altmann}, \citenamefont {von Feilitzsch}, \citenamefont {Hagner}, \citenamefont {Oberauer}, \citenamefont {Declais},\ and\ \citenamefont {Kajfasz}}]{Altmann:1995bw}%
  \BibitemOpen
  \bibfield  {author} {\bibinfo {author} {\bibfnamefont {M.}~\bibnamefont {Altmann}}, \bibinfo {author} {\bibfnamefont {F.}~\bibnamefont {von Feilitzsch}}, \bibinfo {author} {\bibfnamefont {C.}~\bibnamefont {Hagner}}, \bibinfo {author} {\bibfnamefont {L.}~\bibnamefont {Oberauer}}, \bibinfo {author} {\bibfnamefont {Y.}~\bibnamefont {Declais}},\ and\ \bibinfo {author} {\bibfnamefont {E.}~\bibnamefont {Kajfasz}},\ }\bibfield  {title} {\bibinfo {title} {{Search for the electron positron decay of axions and axion - like particles at a nuclear power reactor at Bugey}},\ }\href {https://doi.org/10.1007/BF01566670} {\bibfield  {journal} {\bibinfo  {journal} {Z. Phys. C}\ }\textbf {\bibinfo {volume} {68}},\ \bibinfo {pages} {221} (\bibinfo {year} {1995})}\BibitemShut {NoStop}%
\bibitem [{\citenamefont {Park}(2017)}]{Park:2017prx}%
  \BibitemOpen
  \bibfield  {author} {\bibinfo {author} {\bibfnamefont {H.}~\bibnamefont {Park}},\ }\bibfield  {title} {\bibinfo {title} {{Detecting Dark Photons with Reactor Neutrino Experiments}},\ }\href {https://doi.org/10.1103/PhysRevLett.119.081801} {\bibfield  {journal} {\bibinfo  {journal} {Phys. Rev. Lett.}\ }\textbf {\bibinfo {volume} {119}},\ \bibinfo {pages} {081801} (\bibinfo {year} {2017})},\ \Eprint {https://arxiv.org/abs/1705.02470} {arXiv:1705.02470 [hep-ph]} \BibitemShut {NoStop}%
\bibitem [{\citenamefont {Danilov}\ \emph {et~al.}(2019)\citenamefont {Danilov}, \citenamefont {Demidov},\ and\ \citenamefont {Gorbunov}}]{Danilov:2018bks}%
  \BibitemOpen
  \bibfield  {author} {\bibinfo {author} {\bibfnamefont {M.}~\bibnamefont {Danilov}}, \bibinfo {author} {\bibfnamefont {S.}~\bibnamefont {Demidov}},\ and\ \bibinfo {author} {\bibfnamefont {D.}~\bibnamefont {Gorbunov}},\ }\bibfield  {title} {\bibinfo {title} {{Constraints on hidden photons produced in nuclear reactors}},\ }\href {https://doi.org/10.1103/PhysRevLett.122.041801} {\bibfield  {journal} {\bibinfo  {journal} {Phys. Rev. Lett.}\ }\textbf {\bibinfo {volume} {122}},\ \bibinfo {pages} {041801} (\bibinfo {year} {2019})},\ \Eprint {https://arxiv.org/abs/1804.10777} {arXiv:1804.10777 [hep-ph]} \BibitemShut {NoStop}%
\bibitem [{\citenamefont {Papoulias}\ \emph {et~al.}(2022)\citenamefont {Papoulias}, \citenamefont {Aristizabal~Sierra}, \citenamefont {De~Romeri},\ and\ \citenamefont {Flores}}]{Papoulias:2022hyd}%
  \BibitemOpen
  \bibfield  {author} {\bibinfo {author} {\bibfnamefont {D.}~\bibnamefont {Papoulias}}, \bibinfo {author} {\bibfnamefont {D.}~\bibnamefont {Aristizabal~Sierra}}, \bibinfo {author} {\bibfnamefont {V.}~\bibnamefont {De~Romeri}},\ and\ \bibinfo {author} {\bibfnamefont {L.~J.}\ \bibnamefont {Flores}},\ }\bibfield  {title} {\bibinfo {title} {{Probing axion-like particles with reactor neutrino experiments}},\ }\href {https://doi.org/10.22323/1.402.0090} {\bibfield  {journal} {\bibinfo  {journal} {PoS}\ }\textbf {\bibinfo {volume} {NuFact2021}},\ \bibinfo {pages} {090} (\bibinfo {year} {2022})}\BibitemShut {NoStop}%
\bibitem [{\citenamefont {Smirnov}\ \emph {et~al.}(2021)\citenamefont {Smirnov}, \citenamefont {Yang}, \citenamefont {Liao}, \citenamefont {Hu},\ and\ \citenamefont {Ling}}]{Smirnov:2021wgi}%
  \BibitemOpen
  \bibfield  {author} {\bibinfo {author} {\bibfnamefont {M.}~\bibnamefont {Smirnov}}, \bibinfo {author} {\bibfnamefont {G.}~\bibnamefont {Yang}}, \bibinfo {author} {\bibfnamefont {J.}~\bibnamefont {Liao}}, \bibinfo {author} {\bibfnamefont {Z.}~\bibnamefont {Hu}},\ and\ \bibinfo {author} {\bibfnamefont {J.}~\bibnamefont {Ling}},\ }\bibfield  {title} {\bibinfo {title} {{Light dark bosons in the {JUNO-TAO} neutrino detector}},\ }\href {https://doi.org/10.1103/PhysRevD.104.116024} {\bibfield  {journal} {\bibinfo  {journal} {Phys. Rev. D}\ }\textbf {\bibinfo {volume} {104}},\ \bibinfo {pages} {116024} (\bibinfo {year} {2021})},\ \Eprint {https://arxiv.org/abs/2109.04276} {arXiv:2109.04276 [hep-ex]} \BibitemShut {NoStop}%
\bibitem [{\citenamefont {Aguilar-Arevalo}\ \emph {et~al.}(2025)\citenamefont {Aguilar-Arevalo} \emph {et~al.}}]{CONNIE:2024off}%
  \BibitemOpen
  \bibfield  {author} {\bibinfo {author} {\bibfnamefont {A.~A.}\ \bibnamefont {Aguilar-Arevalo}} \emph {et~al.} (\bibinfo {collaboration} {CONNIE, Atucha-II}),\ }\bibfield  {title} {\bibinfo {title} {{Search for Reactor-Produced Millicharged Particles with {Skipper-CCDs} at the {CONNIE} and Atucha-II Experiments}},\ }\href {https://doi.org/10.1103/PhysRevLett.134.071801} {\bibfield  {journal} {\bibinfo  {journal} {Phys. Rev. Lett.}\ }\textbf {\bibinfo {volume} {134}},\ \bibinfo {pages} {071801} (\bibinfo {year} {2025})},\ \Eprint {https://arxiv.org/abs/2405.16316} {arXiv:2405.16316 [hep-ex]} \BibitemShut {NoStop}%
\bibitem [{\citenamefont {Park}\ \emph {et~al.}(2025)\citenamefont {Park} \emph {et~al.}}]{NEON:2024kwv}%
  \BibitemOpen
  \bibfield  {author} {\bibinfo {author} {\bibfnamefont {B.~J.}\ \bibnamefont {Park}} \emph {et~al.} (\bibinfo {collaboration} {NEON}),\ }\bibfield  {title} {\bibinfo {title} {{New Constraints on Axionlike Particles with the {NEON} Detector at a Nuclear Reactor}},\ }\href {https://doi.org/10.1103/PhysRevLett.134.201002} {\bibfield  {journal} {\bibinfo  {journal} {Phys. Rev. Lett.}\ }\textbf {\bibinfo {volume} {134}},\ \bibinfo {pages} {201002} (\bibinfo {year} {2025})},\ \Eprint {https://arxiv.org/abs/2406.06117} {arXiv:2406.06117 [hep-ex]} \BibitemShut {NoStop}%
\bibitem [{\citenamefont {Du}\ \emph {et~al.}(2024)\citenamefont {Du}, \citenamefont {Liu}, \citenamefont {Wang},\ and\ \citenamefont {Wu}}]{Du:2023zlt}%
  \BibitemOpen
  \bibfield  {author} {\bibinfo {author} {\bibfnamefont {M.}~\bibnamefont {Du}}, \bibinfo {author} {\bibfnamefont {J.}~\bibnamefont {Liu}}, \bibinfo {author} {\bibfnamefont {X.-P.}\ \bibnamefont {Wang}},\ and\ \bibinfo {author} {\bibfnamefont {T.}~\bibnamefont {Wu}},\ }\bibfield  {title} {\bibinfo {title} {{Amplifying nonresonant production of dark sector particles in scattering dominance regime}},\ }\href {https://doi.org/10.1103/PhysRevD.109.055041} {\bibfield  {journal} {\bibinfo  {journal} {Phys. Rev. D}\ }\textbf {\bibinfo {volume} {109}},\ \bibinfo {pages} {055041} (\bibinfo {year} {2024})},\ \Eprint {https://arxiv.org/abs/2309.00231} {arXiv:2309.00231 [hep-ph]} \BibitemShut {NoStop}%
\bibitem [{\citenamefont {Demidov}\ \emph {et~al.}(2026)\citenamefont {Demidov}, \citenamefont {Gorbunov},\ and\ \citenamefont {Polonski}}]{Demidov:2025qte}%
  \BibitemOpen
  \bibfield  {author} {\bibinfo {author} {\bibfnamefont {S.~V.}\ \bibnamefont {Demidov}}, \bibinfo {author} {\bibfnamefont {D.~S.}\ \bibnamefont {Gorbunov}},\ and\ \bibinfo {author} {\bibfnamefont {A.~L.}\ \bibnamefont {Polonski}},\ }\bibfield  {title} {\bibinfo {title} {{Comment on {\textquotedblleft}Amplifying nonresonant production of dark sector particles in scattering dominance regime{\textquotedblright}}},\ }\href {https://doi.org/10.1103/48mm-2rwd} {\bibfield  {journal} {\bibinfo  {journal} {Phys. Rev. D}\ }\textbf {\bibinfo {volume} {113}},\ \bibinfo {pages} {098701} (\bibinfo {year} {2026})},\ \Eprint {https://arxiv.org/abs/2512.17652} {arXiv:2512.17652 [hep-ph]} \BibitemShut {NoStop}%
\bibitem [{\citenamefont {Ai}\ \emph {et~al.}(2026)\citenamefont {Ai}, \citenamefont {Du}, \citenamefont {Fang}, \citenamefont {Liu}, \citenamefont {Wang},\ and\ \citenamefont {Wu}}]{Ai:2026cgp}%
  \BibitemOpen
  \bibfield  {author} {\bibinfo {author} {\bibfnamefont {T.}~\bibnamefont {Ai}}, \bibinfo {author} {\bibfnamefont {M.}~\bibnamefont {Du}}, \bibinfo {author} {\bibfnamefont {R.}~\bibnamefont {Fang}}, \bibinfo {author} {\bibfnamefont {J.}~\bibnamefont {Liu}}, \bibinfo {author} {\bibfnamefont {X.-P.}\ \bibnamefont {Wang}},\ and\ \bibinfo {author} {\bibfnamefont {T.}~\bibnamefont {Wu}},\ }\bibfield  {title} {\bibinfo {title} {{Reply to {\textquotedblleft}Comment on {\textquoteleft}Amplifying nonresonant production of dark sector particles in scattering dominance regime{\textquotedblright}{\textquoteright}}},\ }\href {https://doi.org/10.1103/fqqb-lvnx} {\bibfield  {journal} {\bibinfo  {journal} {Phys. Rev. D}\ }\textbf {\bibinfo {volume} {113}},\ \bibinfo {pages} {098702} (\bibinfo {year} {2026})}\BibitemShut {NoStop}%
\bibitem [{\citenamefont {Berger}\ \emph {et~al.}(2010)\citenamefont {Berger}, \citenamefont {Hubbell}, \citenamefont {Seltzer}, \citenamefont {Chang}, \citenamefont {Coursey}, \citenamefont {Sukumar}, \citenamefont {Zucker},\ and\ \citenamefont {Olsen}}]{Berger2010XCOM}%
  \BibitemOpen
  \bibfield  {author} {\bibinfo {author} {\bibfnamefont {M.~J.}\ \bibnamefont {Berger}}, \bibinfo {author} {\bibfnamefont {J.~H.}\ \bibnamefont {Hubbell}}, \bibinfo {author} {\bibfnamefont {S.~M.}\ \bibnamefont {Seltzer}}, \bibinfo {author} {\bibfnamefont {J.}~\bibnamefont {Chang}}, \bibinfo {author} {\bibfnamefont {J.~S.}\ \bibnamefont {Coursey}}, \bibinfo {author} {\bibfnamefont {R.}~\bibnamefont {Sukumar}}, \bibinfo {author} {\bibfnamefont {D.~S.}\ \bibnamefont {Zucker}},\ and\ \bibinfo {author} {\bibfnamefont {K.}~\bibnamefont {Olsen}},\ }\href {https://doi.org/10.18434/T48G6X} {\bibinfo {title} {{XCOM}: Photon cross sections database}} (\bibinfo {year} {2010}),\ \bibinfo {note} {nIST Standard Reference Database 8}\BibitemShut {NoStop}%
\bibitem [{\citenamefont {Lindner}\ \emph {et~al.}(2017)\citenamefont {Lindner}, \citenamefont {Radov{\v{c}}i{\'c}},\ and\ \citenamefont {Welter}}]{Lindner:2017uvt}%
  \BibitemOpen
  \bibfield  {author} {\bibinfo {author} {\bibfnamefont {M.}~\bibnamefont {Lindner}}, \bibinfo {author} {\bibfnamefont {B.}~\bibnamefont {Radov{\v{c}}i{\'c}}},\ and\ \bibinfo {author} {\bibfnamefont {J.}~\bibnamefont {Welter}},\ }\bibfield  {title} {\bibinfo {title} {{Revisiting Large Neutrino Magnetic Moments}},\ }\href {https://doi.org/10.1007/JHEP07(2017)139} {\bibfield  {journal} {\bibinfo  {journal} {JHEP}\ }\textbf {\bibinfo {volume} {07}},\ \bibinfo {pages} {139}},\ \Eprint {https://arxiv.org/abs/1706.02555} {arXiv:1706.02555 [hep-ph]} \BibitemShut {NoStop}%
\bibitem [{\citenamefont {Giunti}\ \emph {et~al.}(2025)\citenamefont {Giunti}, \citenamefont {Kouzakov}, \citenamefont {Li},\ and\ \citenamefont {Studenikin}}]{Giunti:2024gec}%
  \BibitemOpen
  \bibfield  {author} {\bibinfo {author} {\bibfnamefont {C.}~\bibnamefont {Giunti}}, \bibinfo {author} {\bibfnamefont {K.}~\bibnamefont {Kouzakov}}, \bibinfo {author} {\bibfnamefont {Y.-F.}\ \bibnamefont {Li}},\ and\ \bibinfo {author} {\bibfnamefont {A.}~\bibnamefont {Studenikin}},\ }\bibfield  {title} {\bibinfo {title} {{Neutrino Electromagnetic Properties}},\ }\href {https://doi.org/10.1146/annurev-nucl-102122-023242} {\bibfield  {journal} {\bibinfo  {journal} {Ann. Rev. Nucl. Part. Sci.}\ }\textbf {\bibinfo {volume} {75}},\ \bibinfo {pages} {1} (\bibinfo {year} {2025})},\ \Eprint {https://arxiv.org/abs/2411.03122} {arXiv:2411.03122 [hep-ph]} \BibitemShut {NoStop}%
\bibitem [{\citenamefont {Vogel}\ and\ \citenamefont {Engel}(1989)}]{Vogel:1989iv}%
  \BibitemOpen
  \bibfield  {author} {\bibinfo {author} {\bibfnamefont {P.}~\bibnamefont {Vogel}}\ and\ \bibinfo {author} {\bibfnamefont {J.}~\bibnamefont {Engel}},\ }\bibfield  {title} {\bibinfo {title} {{Neutrino Electromagnetic Form-Factors}},\ }\href {https://doi.org/10.1103/PhysRevD.39.3378} {\bibfield  {journal} {\bibinfo  {journal} {Phys. Rev. D}\ }\textbf {\bibinfo {volume} {39}},\ \bibinfo {pages} {3378} (\bibinfo {year} {1989})}\BibitemShut {NoStop}%
\bibitem [{\citenamefont {Holdom}(1986{\natexlab{a}})}]{Holdom:1985ag}%
  \BibitemOpen
  \bibfield  {author} {\bibinfo {author} {\bibfnamefont {B.}~\bibnamefont {Holdom}},\ }\bibfield  {title} {\bibinfo {title} {{Two U(1)'s and Epsilon Charge Shifts}},\ }\href {https://doi.org/10.1016/0370-2693(86)91377-8} {\bibfield  {journal} {\bibinfo  {journal} {Phys. Lett. B}\ }\textbf {\bibinfo {volume} {166}},\ \bibinfo {pages} {196} (\bibinfo {year} {1986}{\natexlab{a}})}\BibitemShut {NoStop}%
\bibitem [{\citenamefont {Holdom}(1986{\natexlab{b}})}]{Holdom:1986eq}%
  \BibitemOpen
  \bibfield  {author} {\bibinfo {author} {\bibfnamefont {B.}~\bibnamefont {Holdom}},\ }\bibfield  {title} {\bibinfo {title} {{Searching for $\epsilon$ Charges and a New U(1)}},\ }\href {https://doi.org/10.1016/0370-2693(86)90470-3} {\bibfield  {journal} {\bibinfo  {journal} {Phys. Lett. B}\ }\textbf {\bibinfo {volume} {178}},\ \bibinfo {pages} {65} (\bibinfo {year} {1986}{\natexlab{b}})}\BibitemShut {NoStop}%
\bibitem [{\citenamefont {Foot}\ and\ \citenamefont {He}(1991)}]{Foot:1991kb}%
  \BibitemOpen
  \bibfield  {author} {\bibinfo {author} {\bibfnamefont {R.}~\bibnamefont {Foot}}\ and\ \bibinfo {author} {\bibfnamefont {X.-G.}\ \bibnamefont {He}},\ }\bibfield  {title} {\bibinfo {title} {{Comment on {Z} {Z}-prime mixing in extended gauge theories}},\ }\href {https://doi.org/10.1016/0370-2693(91)90901-2} {\bibfield  {journal} {\bibinfo  {journal} {Phys. Lett. B}\ }\textbf {\bibinfo {volume} {267}},\ \bibinfo {pages} {509} (\bibinfo {year} {1991})}\BibitemShut {NoStop}%
\bibitem [{\citenamefont {Kors}\ and\ \citenamefont {Nath}(2004)}]{Kors:2004dx}%
  \BibitemOpen
  \bibfield  {author} {\bibinfo {author} {\bibfnamefont {B.}~\bibnamefont {Kors}}\ and\ \bibinfo {author} {\bibfnamefont {P.}~\bibnamefont {Nath}},\ }\bibfield  {title} {\bibinfo {title} {{A Stueckelberg extension of the standard model}},\ }\href {https://doi.org/10.1016/j.physletb.2004.02.051} {\bibfield  {journal} {\bibinfo  {journal} {Phys. Lett. B}\ }\textbf {\bibinfo {volume} {586}},\ \bibinfo {pages} {366} (\bibinfo {year} {2004})},\ \Eprint {https://arxiv.org/abs/hep-ph/0402047} {arXiv:hep-ph/0402047} \BibitemShut {NoStop}%
\bibitem [{\citenamefont {Cheung}\ and\ \citenamefont {Yuan}(2007)}]{Cheung:2007ut}%
  \BibitemOpen
  \bibfield  {author} {\bibinfo {author} {\bibfnamefont {K.}~\bibnamefont {Cheung}}\ and\ \bibinfo {author} {\bibfnamefont {T.-C.}\ \bibnamefont {Yuan}},\ }\bibfield  {title} {\bibinfo {title} {{Hidden fermion as milli-charged dark matter in Stueckelberg Z- prime model}},\ }\href {https://doi.org/10.1088/1126-6708/2007/03/120} {\bibfield  {journal} {\bibinfo  {journal} {JHEP}\ }\textbf {\bibinfo {volume} {03}},\ \bibinfo {pages} {120}},\ \Eprint {https://arxiv.org/abs/hep-ph/0701107} {arXiv:hep-ph/0701107} \BibitemShut {NoStop}%
\bibitem [{\citenamefont {Feldman}\ \emph {et~al.}(2007)\citenamefont {Feldman}, \citenamefont {Liu},\ and\ \citenamefont {Nath}}]{Feldman:2007wj}%
  \BibitemOpen
  \bibfield  {author} {\bibinfo {author} {\bibfnamefont {D.}~\bibnamefont {Feldman}}, \bibinfo {author} {\bibfnamefont {Z.}~\bibnamefont {Liu}},\ and\ \bibinfo {author} {\bibfnamefont {P.}~\bibnamefont {Nath}},\ }\bibfield  {title} {\bibinfo {title} {{The Stueckelberg Z-prime Extension with Kinetic Mixing and Milli-Charged Dark Matter From the Hidden Sector}},\ }\href {https://doi.org/10.1103/PhysRevD.75.115001} {\bibfield  {journal} {\bibinfo  {journal} {Phys. Rev. D}\ }\textbf {\bibinfo {volume} {75}},\ \bibinfo {pages} {115001} (\bibinfo {year} {2007})},\ \Eprint {https://arxiv.org/abs/hep-ph/0702123} {arXiv:hep-ph/0702123} \BibitemShut {NoStop}%
\bibitem [{\citenamefont {Magill}\ \emph {et~al.}(2019)\citenamefont {Magill}, \citenamefont {Plestid}, \citenamefont {Pospelov},\ and\ \citenamefont {Tsai}}]{Magill:2018tbb}%
  \BibitemOpen
  \bibfield  {author} {\bibinfo {author} {\bibfnamefont {G.}~\bibnamefont {Magill}}, \bibinfo {author} {\bibfnamefont {R.}~\bibnamefont {Plestid}}, \bibinfo {author} {\bibfnamefont {M.}~\bibnamefont {Pospelov}},\ and\ \bibinfo {author} {\bibfnamefont {Y.-D.}\ \bibnamefont {Tsai}},\ }\bibfield  {title} {\bibinfo {title} {{Millicharged particles in neutrino experiments}},\ }\href {https://doi.org/10.1103/PhysRevLett.122.071801} {\bibfield  {journal} {\bibinfo  {journal} {Phys. Rev. Lett.}\ }\textbf {\bibinfo {volume} {122}},\ \bibinfo {pages} {071801} (\bibinfo {year} {2019})},\ \Eprint {https://arxiv.org/abs/1806.03310} {arXiv:1806.03310 [hep-ph]} \BibitemShut {NoStop}%
\bibitem [{\citenamefont {Pospelov}\ \emph {et~al.}(2008)\citenamefont {Pospelov}, \citenamefont {Ritz},\ and\ \citenamefont {Voloshin}}]{Pospelov:2008jk}%
  \BibitemOpen
  \bibfield  {author} {\bibinfo {author} {\bibfnamefont {M.}~\bibnamefont {Pospelov}}, \bibinfo {author} {\bibfnamefont {A.}~\bibnamefont {Ritz}},\ and\ \bibinfo {author} {\bibfnamefont {M.~B.}\ \bibnamefont {Voloshin}},\ }\bibfield  {title} {\bibinfo {title} {{Bosonic super-WIMPs as keV-scale dark matter}},\ }\href {https://doi.org/10.1103/PhysRevD.78.115012} {\bibfield  {journal} {\bibinfo  {journal} {Phys. Rev. D}\ }\textbf {\bibinfo {volume} {78}},\ \bibinfo {pages} {115012} (\bibinfo {year} {2008})},\ \Eprint {https://arxiv.org/abs/0807.3279} {arXiv:0807.3279 [hep-ph]} \BibitemShut {NoStop}%
\bibitem [{\citenamefont {Bloch}\ \emph {et~al.}(2017)\citenamefont {Bloch}, \citenamefont {Essig}, \citenamefont {Tobioka}, \citenamefont {Volansky},\ and\ \citenamefont {Yu}}]{Bloch:2016sjj}%
  \BibitemOpen
  \bibfield  {author} {\bibinfo {author} {\bibfnamefont {I.~M.}\ \bibnamefont {Bloch}}, \bibinfo {author} {\bibfnamefont {R.}~\bibnamefont {Essig}}, \bibinfo {author} {\bibfnamefont {K.}~\bibnamefont {Tobioka}}, \bibinfo {author} {\bibfnamefont {T.}~\bibnamefont {Volansky}},\ and\ \bibinfo {author} {\bibfnamefont {T.-T.}\ \bibnamefont {Yu}},\ }\bibfield  {title} {\bibinfo {title} {{Searching for Dark Absorption with Direct Detection Experiments}},\ }\href {https://doi.org/10.1007/JHEP06(2017)087} {\bibfield  {journal} {\bibinfo  {journal} {JHEP}\ }\textbf {\bibinfo {volume} {06}},\ \bibinfo {pages} {087}},\ \Eprint {https://arxiv.org/abs/1608.02123} {arXiv:1608.02123 [hep-ph]} \BibitemShut {NoStop}%
\bibitem [{\citenamefont {Peccei}\ and\ \citenamefont {Quinn}(1977{\natexlab{a}})}]{Peccei:1977hh}%
  \BibitemOpen
  \bibfield  {author} {\bibinfo {author} {\bibfnamefont {R.~D.}\ \bibnamefont {Peccei}}\ and\ \bibinfo {author} {\bibfnamefont {H.~R.}\ \bibnamefont {Quinn}},\ }\bibfield  {title} {\bibinfo {title} {{CP Conservation in the Presence of Instantons}},\ }\href {https://doi.org/10.1103/PhysRevLett.38.1440} {\bibfield  {journal} {\bibinfo  {journal} {Phys. Rev. Lett.}\ }\textbf {\bibinfo {volume} {38}},\ \bibinfo {pages} {1440} (\bibinfo {year} {1977}{\natexlab{a}})}\BibitemShut {NoStop}%
\bibitem [{\citenamefont {Peccei}\ and\ \citenamefont {Quinn}(1977{\natexlab{b}})}]{Peccei:1977ur}%
  \BibitemOpen
  \bibfield  {author} {\bibinfo {author} {\bibfnamefont {R.~D.}\ \bibnamefont {Peccei}}\ and\ \bibinfo {author} {\bibfnamefont {H.~R.}\ \bibnamefont {Quinn}},\ }\bibfield  {title} {\bibinfo {title} {{Constraints Imposed by CP Conservation in the Presence of Instantons}},\ }\href {https://doi.org/10.1103/PhysRevD.16.1791} {\bibfield  {journal} {\bibinfo  {journal} {Phys. Rev. D}\ }\textbf {\bibinfo {volume} {16}},\ \bibinfo {pages} {1791} (\bibinfo {year} {1977}{\natexlab{b}})}\BibitemShut {NoStop}%
\bibitem [{\citenamefont {Weinberg}(1978)}]{Weinberg:1977ma}%
  \BibitemOpen
  \bibfield  {author} {\bibinfo {author} {\bibfnamefont {S.}~\bibnamefont {Weinberg}},\ }\bibfield  {title} {\bibinfo {title} {{A New Light Boson?}},\ }\href {https://doi.org/10.1103/PhysRevLett.40.223} {\bibfield  {journal} {\bibinfo  {journal} {Phys. Rev. Lett.}\ }\textbf {\bibinfo {volume} {40}},\ \bibinfo {pages} {223} (\bibinfo {year} {1978})}\BibitemShut {NoStop}%
\bibitem [{\citenamefont {Wilczek}(1978)}]{Wilczek:1977pj}%
  \BibitemOpen
  \bibfield  {author} {\bibinfo {author} {\bibfnamefont {F.}~\bibnamefont {Wilczek}},\ }\bibfield  {title} {\bibinfo {title} {{Problem of Strong $P$ and $T$ Invariance in the Presence of Instantons}},\ }\href {https://doi.org/10.1103/PhysRevLett.40.279} {\bibfield  {journal} {\bibinfo  {journal} {Phys. Rev. Lett.}\ }\textbf {\bibinfo {volume} {40}},\ \bibinfo {pages} {279} (\bibinfo {year} {1978})}\BibitemShut {NoStop}%
\bibitem [{\citenamefont {Witten}(1984)}]{Witten:1984dg}%
  \BibitemOpen
  \bibfield  {author} {\bibinfo {author} {\bibfnamefont {E.}~\bibnamefont {Witten}},\ }\bibfield  {title} {\bibinfo {title} {{Some Properties of O(32) Superstrings}},\ }\href {https://doi.org/10.1016/0370-2693(84)90422-2} {\bibfield  {journal} {\bibinfo  {journal} {Phys. Lett. B}\ }\textbf {\bibinfo {volume} {149}},\ \bibinfo {pages} {351} (\bibinfo {year} {1984})}\BibitemShut {NoStop}%
\bibitem [{\citenamefont {Aloni}\ \emph {et~al.}(2019)\citenamefont {Aloni}, \citenamefont {Fanelli}, \citenamefont {Soreq},\ and\ \citenamefont {Williams}}]{Aloni:2019ruo}%
  \BibitemOpen
  \bibfield  {author} {\bibinfo {author} {\bibfnamefont {D.}~\bibnamefont {Aloni}}, \bibinfo {author} {\bibfnamefont {C.}~\bibnamefont {Fanelli}}, \bibinfo {author} {\bibfnamefont {Y.}~\bibnamefont {Soreq}},\ and\ \bibinfo {author} {\bibfnamefont {M.}~\bibnamefont {Williams}},\ }\bibfield  {title} {\bibinfo {title} {{Photoproduction of Axionlike Particles}},\ }\href {https://doi.org/10.1103/PhysRevLett.123.071801} {\bibfield  {journal} {\bibinfo  {journal} {Phys. Rev. Lett.}\ }\textbf {\bibinfo {volume} {123}},\ \bibinfo {pages} {071801} (\bibinfo {year} {2019})},\ \Eprint {https://arxiv.org/abs/1903.03586} {arXiv:1903.03586 [hep-ph]} \BibitemShut {NoStop}%
\bibitem [{\citenamefont {Brodsky}\ \emph {et~al.}(1986)\citenamefont {Brodsky}, \citenamefont {Mottola}, \citenamefont {Muzinich},\ and\ \citenamefont {Soldate}}]{Brodsky:1986mi}%
  \BibitemOpen
  \bibfield  {author} {\bibinfo {author} {\bibfnamefont {S.~J.}\ \bibnamefont {Brodsky}}, \bibinfo {author} {\bibfnamefont {E.}~\bibnamefont {Mottola}}, \bibinfo {author} {\bibfnamefont {I.~J.}\ \bibnamefont {Muzinich}},\ and\ \bibinfo {author} {\bibfnamefont {M.}~\bibnamefont {Soldate}},\ }\bibfield  {title} {\bibinfo {title} {{LASER INDUCED AXION PHOTOPRODUCTION}},\ }\href {https://doi.org/10.1103/PhysRevLett.56.1763} {\bibfield  {journal} {\bibinfo  {journal} {Phys. Rev. Lett.}\ }\textbf {\bibinfo {volume} {56}},\ \bibinfo {pages} {1763} (\bibinfo {year} {1986})},\ \bibinfo {note} {[Erratum: Phys.Rev.Lett. 57, 502 (1986)]}\BibitemShut {NoStop}%
\bibitem [{\citenamefont {Dimopoulos}\ \emph {et~al.}(1986)\citenamefont {Dimopoulos}, \citenamefont {Starkman},\ and\ \citenamefont {Lynn}}]{Dimopoulos:1986mi}%
  \BibitemOpen
  \bibfield  {author} {\bibinfo {author} {\bibfnamefont {S.}~\bibnamefont {Dimopoulos}}, \bibinfo {author} {\bibfnamefont {G.~D.}\ \bibnamefont {Starkman}},\ and\ \bibinfo {author} {\bibfnamefont {B.~W.}\ \bibnamefont {Lynn}},\ }\bibfield  {title} {\bibinfo {title} {{Atomic Enhancements in the Detection of Axions}},\ }\href {https://doi.org/10.1142/S0217732386000622} {\bibfield  {journal} {\bibinfo  {journal} {Mod. Phys. Lett. A}\ }\textbf {\bibinfo {volume} {1}},\ \bibinfo {pages} {491} (\bibinfo {year} {1986})}\BibitemShut {NoStop}%
\bibitem [{\citenamefont {Avignone}\ \emph {et~al.}(1988)\citenamefont {Avignone}, \citenamefont {Baktash}, \citenamefont {Barker}, \citenamefont {Calaprice}, \citenamefont {Dunford}, \citenamefont {Haxton}, \citenamefont {Kahana}, \citenamefont {Kouzes}, \citenamefont {Miley},\ and\ \citenamefont {Moltz}}]{Avignone:1988bv}%
  \BibitemOpen
  \bibfield  {author} {\bibinfo {author} {\bibfnamefont {F.~T.}\ \bibnamefont {Avignone}}, \bibinfo {author} {\bibfnamefont {C.}~\bibnamefont {Baktash}}, \bibinfo {author} {\bibfnamefont {W.~C.}\ \bibnamefont {Barker}}, \bibinfo {author} {\bibfnamefont {F.~P.}\ \bibnamefont {Calaprice}}, \bibinfo {author} {\bibfnamefont {R.~W.}\ \bibnamefont {Dunford}}, \bibinfo {author} {\bibfnamefont {W.~C.}\ \bibnamefont {Haxton}}, \bibinfo {author} {\bibfnamefont {D.}~\bibnamefont {Kahana}}, \bibinfo {author} {\bibfnamefont {R.~T.}\ \bibnamefont {Kouzes}}, \bibinfo {author} {\bibfnamefont {H.~S.}\ \bibnamefont {Miley}},\ and\ \bibinfo {author} {\bibfnamefont {D.~M.}\ \bibnamefont {Moltz}},\ }\bibfield  {title} {\bibinfo {title} {{Search for Axions From the 1115-kev Transition of $^{65}$Cu}},\ }\href {https://doi.org/10.1103/PhysRevD.37.618} {\bibfield  {journal} {\bibinfo  {journal} {Phys. Rev. D}\ }\textbf {\bibinfo {volume} {37}},\ \bibinfo {pages} {618} (\bibinfo {year} {1988})}\BibitemShut {NoStop}%
\bibitem [{\citenamefont {Derevianko}\ \emph {et~al.}(2010)\citenamefont {Derevianko}, \citenamefont {Dzuba}, \citenamefont {Flambaum},\ and\ \citenamefont {Pospelov}}]{Derevianko:2010kz}%
  \BibitemOpen
  \bibfield  {author} {\bibinfo {author} {\bibfnamefont {A.}~\bibnamefont {Derevianko}}, \bibinfo {author} {\bibfnamefont {V.~A.}\ \bibnamefont {Dzuba}}, \bibinfo {author} {\bibfnamefont {V.~V.}\ \bibnamefont {Flambaum}},\ and\ \bibinfo {author} {\bibfnamefont {M.}~\bibnamefont {Pospelov}},\ }\bibfield  {title} {\bibinfo {title} {{Axio-electric effect}},\ }\href {https://doi.org/10.1103/PhysRevD.82.065006} {\bibfield  {journal} {\bibinfo  {journal} {Phys. Rev. D}\ }\textbf {\bibinfo {volume} {82}},\ \bibinfo {pages} {065006} (\bibinfo {year} {2010})},\ \Eprint {https://arxiv.org/abs/1007.1833} {arXiv:1007.1833 [hep-ph]} \BibitemShut {NoStop}%
\bibitem [{\citenamefont {Donnelly}\ \emph {et~al.}(1978)\citenamefont {Donnelly}, \citenamefont {Freedman}, \citenamefont {Lytel}, \citenamefont {Peccei},\ and\ \citenamefont {Schwartz}}]{Donnelly:1978ty}%
  \BibitemOpen
  \bibfield  {author} {\bibinfo {author} {\bibfnamefont {T.~W.}\ \bibnamefont {Donnelly}}, \bibinfo {author} {\bibfnamefont {S.~J.}\ \bibnamefont {Freedman}}, \bibinfo {author} {\bibfnamefont {R.~S.}\ \bibnamefont {Lytel}}, \bibinfo {author} {\bibfnamefont {R.~D.}\ \bibnamefont {Peccei}},\ and\ \bibinfo {author} {\bibfnamefont {M.}~\bibnamefont {Schwartz}},\ }\bibfield  {title} {\bibinfo {title} {{Do Axions Exist?}},\ }\href {https://doi.org/10.1103/PhysRevD.18.1607} {\bibfield  {journal} {\bibinfo  {journal} {Phys. Rev. D}\ }\textbf {\bibinfo {volume} {18}},\ \bibinfo {pages} {1607} (\bibinfo {year} {1978})}\BibitemShut {NoStop}%
\bibitem [{\citenamefont {Barroso}\ and\ \citenamefont {Mukhopadhyay}(1981)}]{Barroso:1981bp}%
  \BibitemOpen
  \bibfield  {author} {\bibinfo {author} {\bibfnamefont {A.}~\bibnamefont {Barroso}}\ and\ \bibinfo {author} {\bibfnamefont {N.~C.}\ \bibnamefont {Mukhopadhyay}},\ }\bibfield  {title} {\bibinfo {title} {{Nuclear axion decay}},\ }\href {https://doi.org/10.1103/PhysRevC.24.2382} {\bibfield  {journal} {\bibinfo  {journal} {Phys. Rev. C}\ }\textbf {\bibinfo {volume} {24}},\ \bibinfo {pages} {2382} (\bibinfo {year} {1981})}\BibitemShut {NoStop}%
\bibitem [{\citenamefont {Chang}\ \emph {et~al.}(2007)\citenamefont {Chang} \emph {et~al.}}]{TEXONO:2006spf}%
  \BibitemOpen
  \bibfield  {author} {\bibinfo {author} {\bibfnamefont {H.~M.}\ \bibnamefont {Chang}} \emph {et~al.} (\bibinfo {collaboration} {TEXONO}),\ }\bibfield  {title} {\bibinfo {title} {{Search of axions at the Kuo-Sheng nuclear power station with a high-purity germanium detector}},\ }\href {https://doi.org/10.1103/PhysRevD.75.052004} {\bibfield  {journal} {\bibinfo  {journal} {Phys. Rev. D}\ }\textbf {\bibinfo {volume} {75}},\ \bibinfo {pages} {052004} (\bibinfo {year} {2007})},\ \Eprint {https://arxiv.org/abs/hep-ex/0609001} {arXiv:hep-ex/0609001} \BibitemShut {NoStop}%
\bibitem [{\citenamefont {Chen}\ \emph {et~al.}(2021)\citenamefont {Chen} \emph {et~al.}}]{Chen:2021asx}%
  \BibitemOpen
  \bibfield  {author} {\bibinfo {author} {\bibfnamefont {X.}~\bibnamefont {Chen}} \emph {et~al.},\ }\bibfield  {title} {\bibinfo {title} {{BambooMC {\textemdash} A Geant4-based simulation program for the PandaX experiments}},\ }\href {https://doi.org/10.1088/1748-0221/16/09/T09004} {\bibfield  {journal} {\bibinfo  {journal} {JINST}\ }\textbf {\bibinfo {volume} {16}}\bibfield  {number} {\bibinfo  {number} { (09)},\ \bibinfo {pages} {T09004}},\ }\Eprint {https://arxiv.org/abs/2107.05935} {arXiv:2107.05935 [physics.ins-det]} \BibitemShut {NoStop}%
\bibitem [{\citenamefont {Abdukerim}\ \emph {et~al.}(2025)\citenamefont {Abdukerim} \emph {et~al.}}]{PANDA-X:2024dlo}%
  \BibitemOpen
  \bibfield  {author} {\bibinfo {author} {\bibfnamefont {A.}~\bibnamefont {Abdukerim}} \emph {et~al.} (\bibinfo {collaboration} {PANDA-X, PandaX}),\ }\bibfield  {title} {\bibinfo {title} {{PandaX-xT{\textemdash}A deep underground multi-ten-tonne liquid xenon observatory}},\ }\href {https://doi.org/10.1007/s11433-024-2539-y} {\bibfield  {journal} {\bibinfo  {journal} {Sci. China Phys. Mech. Astron.}\ }\textbf {\bibinfo {volume} {68}},\ \bibinfo {pages} {221011} (\bibinfo {year} {2025})},\ \Eprint {https://arxiv.org/abs/2402.03596} {arXiv:2402.03596 [hep-ex]} \BibitemShut {NoStop}%
\bibitem [{\citenamefont {Ashenfelter}\ \emph {et~al.}(2016)\citenamefont {Ashenfelter} \emph {et~al.}}]{PROSPECT:2015eri}%
  \BibitemOpen
  \bibfield  {author} {\bibinfo {author} {\bibfnamefont {J.}~\bibnamefont {Ashenfelter}} \emph {et~al.} (\bibinfo {collaboration} {PROSPECT}),\ }\bibfield  {title} {\bibinfo {title} {{Background Radiation Measurements at High Power Research Reactors}},\ }\href {https://doi.org/10.1016/j.nima.2015.10.023} {\bibfield  {journal} {\bibinfo  {journal} {Nucl. Instrum. Meth. A}\ }\textbf {\bibinfo {volume} {806}},\ \bibinfo {pages} {401} (\bibinfo {year} {2016})},\ \Eprint {https://arxiv.org/abs/1506.03547} {arXiv:1506.03547 [physics.ins-det]} \BibitemShut {NoStop}%
\bibitem [{\citenamefont {Zeng}\ \emph {et~al.}(2014)\citenamefont {Zeng}, \citenamefont {Mi}, \citenamefont {Ma}, \citenamefont {Cheng}, \citenamefont {Su},\ and\ \citenamefont {Yue}}]{zeng2014characteristics}%
  \BibitemOpen
  \bibfield  {author} {\bibinfo {author} {\bibfnamefont {Z.}~\bibnamefont {Zeng}}, \bibinfo {author} {\bibfnamefont {Y.}~\bibnamefont {Mi}}, \bibinfo {author} {\bibfnamefont {H.}~\bibnamefont {Ma}}, \bibinfo {author} {\bibfnamefont {J.}~\bibnamefont {Cheng}}, \bibinfo {author} {\bibfnamefont {J.}~\bibnamefont {Su}},\ and\ \bibinfo {author} {\bibfnamefont {Q.}~\bibnamefont {Yue}},\ }\bibfield  {title} {\bibinfo {title} {The characteristics of a low background germanium gamma ray spectrometer at china jinping underground laboratory},\ }\href@noop {} {\bibfield  {journal} {\bibinfo  {journal} {Applied Radiation and Isotopes}\ }\textbf {\bibinfo {volume} {91}},\ \bibinfo {pages} {165} (\bibinfo {year} {2014})}\BibitemShut {NoStop}%
\bibitem [{\citenamefont {Tudyka}\ \emph {et~al.}(2021)\citenamefont {Tudyka}, \citenamefont {Por{\k{e}}ba}, \citenamefont {Szymak}, \citenamefont {Rocznik}, \citenamefont {Pluta}, \citenamefont {Sch{\"u}ler}, \citenamefont {Kolb},\ and\ \citenamefont {Murray}}]{tudyka2021systematic}%
  \BibitemOpen
  \bibfield  {author} {\bibinfo {author} {\bibfnamefont {K.}~\bibnamefont {Tudyka}}, \bibinfo {author} {\bibfnamefont {G.}~\bibnamefont {Por{\k{e}}ba}}, \bibinfo {author} {\bibfnamefont {A.}~\bibnamefont {Szymak}}, \bibinfo {author} {\bibfnamefont {J.}~\bibnamefont {Rocznik}}, \bibinfo {author} {\bibfnamefont {J.}~\bibnamefont {Pluta}}, \bibinfo {author} {\bibfnamefont {T.}~\bibnamefont {Sch{\"u}ler}}, \bibinfo {author} {\bibfnamefont {T.}~\bibnamefont {Kolb}},\ and\ \bibinfo {author} {\bibfnamefont {A.}~\bibnamefont {Murray}},\ }\bibfield  {title} {\bibinfo {title} {Systematic error in 238u decay chain radionuclides measurements due to 222rn emanation from reference materials},\ }\href@noop {} {\bibfield  {journal} {\bibinfo  {journal} {Measurement}\ }\textbf {\bibinfo {volume} {184}},\ \bibinfo {pages} {109893} (\bibinfo {year} {2021})}\BibitemShut {NoStop}%
\bibitem [{\citenamefont {Qian}\ \emph {et~al.}(2022)\citenamefont {Qian} \emph {et~al.}}]{PandaX-4T:2021lbm}%
  \BibitemOpen
  \bibfield  {author} {\bibinfo {author} {\bibfnamefont {Z.}~\bibnamefont {Qian}} \emph {et~al.} (\bibinfo {collaboration} {PandaX-4T}),\ }\bibfield  {title} {\bibinfo {title} {{Low radioactive material screening and background control for the PandaX-4T experiment}},\ }\href {https://doi.org/10.1007/JHEP06(2022)147} {\bibfield  {journal} {\bibinfo  {journal} {JHEP}\ }\textbf {\bibinfo {volume} {06}},\ \bibinfo {pages} {147}},\ \Eprint {https://arxiv.org/abs/2112.02892} {arXiv:2112.02892 [physics.ins-det]} \BibitemShut {NoStop}%
\bibitem [{\citenamefont {Becchetti}\ \emph {et~al.}(2015)\citenamefont {Becchetti}, \citenamefont {Flaska}, \citenamefont {Clarke},\ and\ \citenamefont {Pozzi}}]{becchetti2015measurements}%
  \BibitemOpen
  \bibfield  {author} {\bibinfo {author} {\bibfnamefont {M.}~\bibnamefont {Becchetti}}, \bibinfo {author} {\bibfnamefont {M.}~\bibnamefont {Flaska}}, \bibinfo {author} {\bibfnamefont {S.}~\bibnamefont {Clarke}},\ and\ \bibinfo {author} {\bibfnamefont {S.}~\bibnamefont {Pozzi}},\ }\bibfield  {title} {\bibinfo {title} {Measurements and simulations of the cosmic-ray-induced neutron background},\ }\href@noop {} {\bibfield  {journal} {\bibinfo  {journal} {Nuclear Instruments and Methods in Physics Research Section A: Accelerators, Spectrometers, Detectors and Associated Equipment}\ }\textbf {\bibinfo {volume} {777}},\ \bibinfo {pages} {1} (\bibinfo {year} {2015})}\BibitemShut {NoStop}%
\bibitem [{\citenamefont {Liu}\ \emph {et~al.}(2021)\citenamefont {Liu}, \citenamefont {Hou}, \citenamefont {Li}, \citenamefont {Song}, \citenamefont {Hu},\ and\ \citenamefont {Liang}}]{Liu:2021trd}%
  \BibitemOpen
  \bibfield  {author} {\bibinfo {author} {\bibfnamefont {H.}~\bibnamefont {Liu}}, \bibinfo {author} {\bibfnamefont {Y.}~\bibnamefont {Hou}}, \bibinfo {author} {\bibfnamefont {H.}~\bibnamefont {Li}}, \bibinfo {author} {\bibfnamefont {Y.}~\bibnamefont {Song}}, \bibinfo {author} {\bibfnamefont {L.}~\bibnamefont {Hu}},\ and\ \bibinfo {author} {\bibfnamefont {M.}~\bibnamefont {Liang}},\ }\bibfield  {title} {\bibinfo {title} {{Cosmic-ray neutron fluxes and spectra at different altitudes based on Monte Carlo simulations}},\ }\href {https://doi.org/10.1016/j.apradiso.2021.109800} {\bibfield  {journal} {\bibinfo  {journal} {Appl. Radiat. Isot.}\ }\textbf {\bibinfo {volume} {175}},\ \bibinfo {pages} {109800} (\bibinfo {year} {2021})}\BibitemShut {NoStop}%
\bibitem [{\citenamefont {Hagmann}\ \emph {et~al.}(2007)\citenamefont {Hagmann}, \citenamefont {Lange},\ and\ \citenamefont {Wright}}]{Hagmann:2007ziw}%
  \BibitemOpen
  \bibfield  {author} {\bibinfo {author} {\bibfnamefont {C.}~\bibnamefont {Hagmann}}, \bibinfo {author} {\bibfnamefont {D.}~\bibnamefont {Lange}},\ and\ \bibinfo {author} {\bibfnamefont {D.}~\bibnamefont {Wright}},\ }\bibfield  {title} {\bibinfo {title} {{Cosmic-ray shower generator (CRY) for Monte Carlo transport codes}}\ }(\bibinfo {year} {2007})\BibitemShut {NoStop}%
\bibitem [{\citenamefont {Groom}\ \emph {et~al.}(2001)\citenamefont {Groom}, \citenamefont {Mokhov},\ and\ \citenamefont {Striganov}}]{Groom:2001kq}%
  \BibitemOpen
  \bibfield  {author} {\bibinfo {author} {\bibfnamefont {D.~E.}\ \bibnamefont {Groom}}, \bibinfo {author} {\bibfnamefont {N.~V.}\ \bibnamefont {Mokhov}},\ and\ \bibinfo {author} {\bibfnamefont {S.~I.}\ \bibnamefont {Striganov}},\ }\bibfield  {title} {\bibinfo {title} {{Muon stopping power and range tables 10-MeV to 100-TeV}},\ }\href {https://doi.org/10.1006/adnd.2001.0861} {\bibfield  {journal} {\bibinfo  {journal} {Atom. Data Nucl. Data Tabl.}\ }\textbf {\bibinfo {volume} {78}},\ \bibinfo {pages} {183} (\bibinfo {year} {2001})}\BibitemShut {NoStop}%
\bibitem [{\citenamefont {Baudis}\ \emph {et~al.}(2015)\citenamefont {Baudis}, \citenamefont {Kish}, \citenamefont {Piastra},\ and\ \citenamefont {Schumann}}]{Baudis:2015kqa}%
  \BibitemOpen
  \bibfield  {author} {\bibinfo {author} {\bibfnamefont {L.}~\bibnamefont {Baudis}}, \bibinfo {author} {\bibfnamefont {A.}~\bibnamefont {Kish}}, \bibinfo {author} {\bibfnamefont {F.}~\bibnamefont {Piastra}},\ and\ \bibinfo {author} {\bibfnamefont {M.}~\bibnamefont {Schumann}},\ }\bibfield  {title} {\bibinfo {title} {{Cosmogenic activation of xenon and copper}},\ }\href {https://doi.org/10.1140/epjc/s10052-015-3711-3} {\bibfield  {journal} {\bibinfo  {journal} {Eur. Phys. J. C}\ }\textbf {\bibinfo {volume} {75}},\ \bibinfo {pages} {485} (\bibinfo {year} {2015})},\ \Eprint {https://arxiv.org/abs/1507.03792} {arXiv:1507.03792 [astro-ph.IM]} \BibitemShut {NoStop}%
\bibitem [{\citenamefont {P{\v{e}}{\v{c}}}\ \emph {et~al.}(2024)\citenamefont {P{\v{e}}{\v{c}}}, \citenamefont {Kudryavtsev}, \citenamefont {Ara{\'u}jo},\ and\ \citenamefont {Sumner}}]{Pec:2023yic}%
  \BibitemOpen
  \bibfield  {author} {\bibinfo {author} {\bibfnamefont {V.}~\bibnamefont {P{\v{e}}{\v{c}}}}, \bibinfo {author} {\bibfnamefont {V.~A.}\ \bibnamefont {Kudryavtsev}}, \bibinfo {author} {\bibfnamefont {H.~M.}\ \bibnamefont {Ara{\'u}jo}},\ and\ \bibinfo {author} {\bibfnamefont {T.~J.}\ \bibnamefont {Sumner}},\ }\bibfield  {title} {\bibinfo {title} {{Muon-induced background in a next-generation dark matter experiment based on liquid xenon}},\ }\href {https://doi.org/10.1140/epjc/s10052-024-12768-9} {\bibfield  {journal} {\bibinfo  {journal} {Eur. Phys. J. C}\ }\textbf {\bibinfo {volume} {84}},\ \bibinfo {pages} {481} (\bibinfo {year} {2024})},\ \Eprint {https://arxiv.org/abs/2310.16586} {arXiv:2310.16586 [hep-ex]} \BibitemShut {NoStop}%
\bibitem [{\citenamefont {Boehm}\ \emph {et~al.}(2000)\citenamefont {Boehm} \emph {et~al.}}]{Boehm:2000ru}%
  \BibitemOpen
  \bibfield  {author} {\bibinfo {author} {\bibfnamefont {F.}~\bibnamefont {Boehm}} \emph {et~al.},\ }\bibfield  {title} {\bibinfo {title} {{Neutron production by cosmic ray muons at shallow depth}},\ }\href {https://doi.org/10.1103/PhysRevD.62.092005} {\bibfield  {journal} {\bibinfo  {journal} {Phys. Rev. D}\ }\textbf {\bibinfo {volume} {62}},\ \bibinfo {pages} {092005} (\bibinfo {year} {2000})},\ \Eprint {https://arxiv.org/abs/hep-ex/0006014} {arXiv:hep-ex/0006014} \BibitemShut {NoStop}%
\bibitem [{\citenamefont {Akerib}\ \emph {et~al.}(2017)\citenamefont {Akerib} \emph {et~al.}}]{LUX:2017ojt}%
  \BibitemOpen
  \bibfield  {author} {\bibinfo {author} {\bibfnamefont {D.~S.}\ \bibnamefont {Akerib}} \emph {et~al.} (\bibinfo {collaboration} {LUX}),\ }\bibfield  {title} {\bibinfo {title} {{Ultralow energy calibration of LUX detector using $^{127}$Xe electron capture}},\ }\href {https://doi.org/10.1103/PhysRevD.96.112011} {\bibfield  {journal} {\bibinfo  {journal} {Phys. Rev. D}\ }\textbf {\bibinfo {volume} {96}},\ \bibinfo {pages} {112011} (\bibinfo {year} {2017})},\ \Eprint {https://arxiv.org/abs/1709.00800} {arXiv:1709.00800 [physics.ins-det]} \BibitemShut {NoStop}%
\bibitem [{\citenamefont {Shukla}\ and\ \citenamefont {Sankrith}(2018)}]{Shukla:2016nio}%
  \BibitemOpen
  \bibfield  {author} {\bibinfo {author} {\bibfnamefont {P.}~\bibnamefont {Shukla}}\ and\ \bibinfo {author} {\bibfnamefont {S.}~\bibnamefont {Sankrith}},\ }\bibfield  {title} {\bibinfo {title} {{Energy and angular distributions of atmospheric muons at the Earth}},\ }\href {https://doi.org/10.1142/S0217751X18501750} {\bibfield  {journal} {\bibinfo  {journal} {Int. J. Mod. Phys. A}\ }\textbf {\bibinfo {volume} {33}},\ \bibinfo {pages} {1850175} (\bibinfo {year} {2018})},\ \Eprint {https://arxiv.org/abs/1606.06907} {arXiv:1606.06907 [hep-ph]} \BibitemShut {NoStop}%
\bibitem [{\citenamefont {Aprile}\ \emph {et~al.}(2011)\citenamefont {Aprile} \emph {et~al.}}]{XENON100:2011ufy}%
  \BibitemOpen
  \bibfield  {author} {\bibinfo {author} {\bibfnamefont {E.}~\bibnamefont {Aprile}} \emph {et~al.} (\bibinfo {collaboration} {XENON100}),\ }\bibfield  {title} {\bibinfo {title} {{Study of the electromagnetic background in the XENON100 experiment}},\ }\href {https://doi.org/10.1103/PhysRevD.83.082001} {\bibfield  {journal} {\bibinfo  {journal} {Phys. Rev. D}\ }\textbf {\bibinfo {volume} {83}},\ \bibinfo {pages} {082001} (\bibinfo {year} {2011})},\ \bibinfo {note} {[Erratum: Phys.Rev.D 85, 029904 (2012)]},\ \Eprint {https://arxiv.org/abs/1101.3866} {arXiv:1101.3866 [astro-ph.IM]} \BibitemShut {NoStop}%
\bibitem [{\citenamefont {Huber}(2011)}]{Huber:2011wv}%
  \BibitemOpen
  \bibfield  {author} {\bibinfo {author} {\bibfnamefont {P.}~\bibnamefont {Huber}},\ }\bibfield  {title} {\bibinfo {title} {{On the determination of anti-neutrino spectra from nuclear reactors}},\ }\href {https://doi.org/10.1103/PhysRevC.85.029901} {\bibfield  {journal} {\bibinfo  {journal} {Phys. Rev. C}\ }\textbf {\bibinfo {volume} {84}},\ \bibinfo {pages} {024617} (\bibinfo {year} {2011})},\ \bibinfo {note} {[Erratum: Phys.Rev.C 85, 029901 (2012)]},\ \Eprint {https://arxiv.org/abs/1106.0687} {arXiv:1106.0687 [hep-ph]} \BibitemShut {NoStop}%
\bibitem [{\citenamefont {Mueller}\ \emph {et~al.}(2011)\citenamefont {Mueller} \emph {et~al.}}]{Mueller:2011nm}%
  \BibitemOpen
  \bibfield  {author} {\bibinfo {author} {\bibfnamefont {T.~A.}\ \bibnamefont {Mueller}} \emph {et~al.},\ }\bibfield  {title} {\bibinfo {title} {{Improved Predictions of Reactor Antineutrino Spectra}},\ }\href {https://doi.org/10.1103/PhysRevC.83.054615} {\bibfield  {journal} {\bibinfo  {journal} {Phys. Rev. C}\ }\textbf {\bibinfo {volume} {83}},\ \bibinfo {pages} {054615} (\bibinfo {year} {2011})},\ \Eprint {https://arxiv.org/abs/1101.2663} {arXiv:1101.2663 [hep-ex]} \BibitemShut {NoStop}%
\bibitem [{\citenamefont {Cowan}\ \emph {et~al.}(2011)\citenamefont {Cowan}, \citenamefont {Cranmer}, \citenamefont {Gross},\ and\ \citenamefont {Vitells}}]{Cowan:2010js}%
  \BibitemOpen
  \bibfield  {author} {\bibinfo {author} {\bibfnamefont {G.}~\bibnamefont {Cowan}}, \bibinfo {author} {\bibfnamefont {K.}~\bibnamefont {Cranmer}}, \bibinfo {author} {\bibfnamefont {E.}~\bibnamefont {Gross}},\ and\ \bibinfo {author} {\bibfnamefont {O.}~\bibnamefont {Vitells}},\ }\bibfield  {title} {\bibinfo {title} {{Asymptotic formulae for likelihood-based tests of new physics}},\ }\href {https://doi.org/10.1140/epjc/s10052-011-1554-0} {\bibfield  {journal} {\bibinfo  {journal} {Eur. Phys. J. C}\ }\textbf {\bibinfo {volume} {71}},\ \bibinfo {pages} {1554} (\bibinfo {year} {2011})},\ \bibinfo {note} {[Erratum: Eur.Phys.J.C 73, 2501 (2013)]},\ \Eprint {https://arxiv.org/abs/1007.1727} {arXiv:1007.1727 [physics.data-an]} \BibitemShut {NoStop}%
\bibitem [{\citenamefont {Xie}\ \emph {et~al.}(2026)\citenamefont {Xie} \emph {et~al.}}]{Xie:2025frh}%
  \BibitemOpen
  \bibfield  {author} {\bibinfo {author} {\bibfnamefont {L.}~\bibnamefont {Xie}} \emph {et~al.},\ }\bibfield  {title} {\bibinfo {title} {{Development of a dual-phase xenon time projection chamber prototype for the RELICS experiment}},\ }\href {https://doi.org/10.1140/epjc/s10052-026-15529-y} {\bibfield  {journal} {\bibinfo  {journal} {Eur. Phys. J. C}\ }\textbf {\bibinfo {volume} {86}},\ \bibinfo {pages} {348} (\bibinfo {year} {2026})},\ \Eprint {https://arxiv.org/abs/2511.18693} {arXiv:2511.18693 [physics.ins-det]} \BibitemShut {NoStop}%
\bibitem [{\citenamefont {Szydagis}\ \emph {et~al.}(2024)\citenamefont {Szydagis} \emph {et~al.}}]{Szydagis:2022ikv}%
  \BibitemOpen
  \bibfield  {author} {\bibinfo {author} {\bibfnamefont {M.}~\bibnamefont {Szydagis}} \emph {et~al.},\ }\bibfield  {title} {\bibinfo {title} {{A review of NEST models for liquid xenon and an exhaustive comparison with other approaches}},\ }\href {https://doi.org/10.3389/fdest.2024.1480975} {\bibfield  {journal} {\bibinfo  {journal} {Front. Detect. Sci. Tech.}\ }\textbf {\bibinfo {volume} {2}},\ \bibinfo {pages} {1480975} (\bibinfo {year} {2024})},\ \Eprint {https://arxiv.org/abs/2211.10726} {arXiv:2211.10726 [hep-ex]} \BibitemShut {NoStop}%
\bibitem [{\citenamefont {Bonet}\ \emph {et~al.}(2022)\citenamefont {Bonet} \emph {et~al.}}]{CONUS:2022qbb}%
  \BibitemOpen
  \bibfield  {author} {\bibinfo {author} {\bibfnamefont {H.}~\bibnamefont {Bonet}} \emph {et~al.} (\bibinfo {collaboration} {CONUS}),\ }\bibfield  {title} {\bibinfo {title} {{First upper limits on neutrino electromagnetic properties from the CONUS experiment}},\ }\href {https://doi.org/10.1140/epjc/s10052-022-10722-1} {\bibfield  {journal} {\bibinfo  {journal} {Eur. Phys. J. C}\ }\textbf {\bibinfo {volume} {82}},\ \bibinfo {pages} {813} (\bibinfo {year} {2022})},\ \Eprint {https://arxiv.org/abs/2201.12257} {arXiv:2201.12257 [hep-ex]} \BibitemShut {NoStop}%
\bibitem [{\citenamefont {Beda}\ \emph {et~al.}(2013)\citenamefont {Beda}, \citenamefont {Brudanin}, \citenamefont {Egorov}, \citenamefont {Medvedev}, \citenamefont {Pogosov}, \citenamefont {Shevchik}, \citenamefont {Shirchenko}, \citenamefont {Starostin},\ and\ \citenamefont {Zhitnikov}}]{Beda:2013mta}%
  \BibitemOpen
  \bibfield  {author} {\bibinfo {author} {\bibfnamefont {A.~G.}\ \bibnamefont {Beda}}, \bibinfo {author} {\bibfnamefont {V.~B.}\ \bibnamefont {Brudanin}}, \bibinfo {author} {\bibfnamefont {V.~G.}\ \bibnamefont {Egorov}}, \bibinfo {author} {\bibfnamefont {D.~V.}\ \bibnamefont {Medvedev}}, \bibinfo {author} {\bibfnamefont {V.~S.}\ \bibnamefont {Pogosov}}, \bibinfo {author} {\bibfnamefont {E.~A.}\ \bibnamefont {Shevchik}}, \bibinfo {author} {\bibfnamefont {M.~V.}\ \bibnamefont {Shirchenko}}, \bibinfo {author} {\bibfnamefont {A.~S.}\ \bibnamefont {Starostin}},\ and\ \bibinfo {author} {\bibfnamefont {I.~V.}\ \bibnamefont {Zhitnikov}},\ }\bibfield  {title} {\bibinfo {title} {{Gemma experiment: The results of neutrino magnetic moment search}},\ }\href {https://doi.org/10.1134/S1547477113020027} {\bibfield  {journal} {\bibinfo  {journal} {Phys. Part. Nucl. Lett.}\ }\textbf {\bibinfo {volume} {10}},\ \bibinfo {pages} {139} (\bibinfo {year} {2013})}\BibitemShut {NoStop}%
\bibitem [{\citenamefont {Agostini}\ \emph {et~al.}(2017)\citenamefont {Agostini} \emph {et~al.}}]{Borexino:2017fbd}%
  \BibitemOpen
  \bibfield  {author} {\bibinfo {author} {\bibfnamefont {M.}~\bibnamefont {Agostini}} \emph {et~al.} (\bibinfo {collaboration} {Borexino}),\ }\bibfield  {title} {\bibinfo {title} {{Limiting neutrino magnetic moments with Borexino Phase-II solar neutrino data}},\ }\href {https://doi.org/10.1103/PhysRevD.96.091103} {\bibfield  {journal} {\bibinfo  {journal} {Phys. Rev. D}\ }\textbf {\bibinfo {volume} {96}},\ \bibinfo {pages} {091103} (\bibinfo {year} {2017})},\ \Eprint {https://arxiv.org/abs/1707.09355} {arXiv:1707.09355 [hep-ex]} \BibitemShut {NoStop}%
\bibitem [{\citenamefont {C.}\ \emph {et~al.}(2026)\citenamefont {C.} \emph {et~al.}}]{TEXONO:2026koh}%
  \BibitemOpen
  \bibfield  {author} {\bibinfo {author} {\bibfnamefont {G.}~\bibnamefont {C.}} \emph {et~al.} (\bibinfo {collaboration} {TEXONO}),\ }\bibfield  {title} {\bibinfo {title} {{Constraining Axion-Like-Particles with germanium detector at the Kuo-Sheng Reactor Neutrino Laboratory}},\ }\href@noop {} {\  (\bibinfo {year} {2026})},\ \Eprint {https://arxiv.org/abs/2607.29205} {arXiv:2607.29205 [hep-ex]} \BibitemShut {NoStop}%
\bibitem [{\citenamefont {Mirzakhani}\ \emph {et~al.}(2025)\citenamefont {Mirzakhani} \emph {et~al.}}]{Mirzakhani:2025bqz}%
  \BibitemOpen
  \bibfield  {author} {\bibinfo {author} {\bibfnamefont {M.}~\bibnamefont {Mirzakhani}} \emph {et~al.},\ }\bibfield  {title} {\bibinfo {title} {{MINER reactor based search for axionlike particles using sapphire (Al2O3) detectors}},\ }\href {https://doi.org/10.1103/tbwx-b5lx} {\bibfield  {journal} {\bibinfo  {journal} {Phys. Rev. D}\ }\textbf {\bibinfo {volume} {112}},\ \bibinfo {pages} {032013} (\bibinfo {year} {2025})},\ \Eprint {https://arxiv.org/abs/2504.20960} {arXiv:2504.20960 [hep-ex]} \BibitemShut {NoStop}%
\bibitem [{\citenamefont {Arik}\ \emph {et~al.}(2009)\citenamefont {Arik} \emph {et~al.}}]{CAST:2008ixs}%
  \BibitemOpen
  \bibfield  {author} {\bibinfo {author} {\bibfnamefont {E.}~\bibnamefont {Arik}} \emph {et~al.} (\bibinfo {collaboration} {CAST}),\ }\bibfield  {title} {\bibinfo {title} {{Probing eV-scale axions with CAST}},\ }\href {https://doi.org/10.1088/1475-7516/2009/02/008} {\bibfield  {journal} {\bibinfo  {journal} {JCAP}\ }\textbf {\bibinfo {volume} {02}},\ \bibinfo {pages} {008}},\ \Eprint {https://arxiv.org/abs/0810.4482} {arXiv:0810.4482 [hep-ex]} \BibitemShut {NoStop}%
\bibitem [{\citenamefont {Minowa}\ \emph {et~al.}(1999)\citenamefont {Minowa}, \citenamefont {Moriyama}, \citenamefont {Inoue}, \citenamefont {Namba}, \citenamefont {Takasu},\ and\ \citenamefont {Yamamoto}}]{Minowa:1998sj}%
  \BibitemOpen
  \bibfield  {author} {\bibinfo {author} {\bibfnamefont {M.}~\bibnamefont {Minowa}}, \bibinfo {author} {\bibfnamefont {S.}~\bibnamefont {Moriyama}}, \bibinfo {author} {\bibfnamefont {Y.}~\bibnamefont {Inoue}}, \bibinfo {author} {\bibfnamefont {T.}~\bibnamefont {Namba}}, \bibinfo {author} {\bibfnamefont {Y.}~\bibnamefont {Takasu}},\ and\ \bibinfo {author} {\bibfnamefont {A.}~\bibnamefont {Yamamoto}},\ }\bibfield  {title} {\bibinfo {title} {{The Tokyo axion helioscope experiment}},\ }\href {https://doi.org/10.1016/S0920-5632(98)00520-9} {\bibfield  {journal} {\bibinfo  {journal} {Nucl. Phys. B Proc. Suppl.}\ }\textbf {\bibinfo {volume} {72}},\ \bibinfo {pages} {171} (\bibinfo {year} {1999})},\ \Eprint {https://arxiv.org/abs/hep-ex/9806015} {arXiv:hep-ex/9806015} \BibitemShut {NoStop}%
\bibitem [{\citenamefont {Hearty}\ \emph {et~al.}(1989)\citenamefont {Hearty} \emph {et~al.}}]{Hearty:1989pq}%
  \BibitemOpen
  \bibfield  {author} {\bibinfo {author} {\bibfnamefont {C.}~\bibnamefont {Hearty}} \emph {et~al.},\ }\bibfield  {title} {\bibinfo {title} {{Search for the Anomalous Production of Single Photons in $e^+ e^-$ Annihilation at $\sqrt{s}=29$-{GeV}}},\ }\href {https://doi.org/10.1103/PhysRevD.39.3207} {\bibfield  {journal} {\bibinfo  {journal} {Phys. Rev. D}\ }\textbf {\bibinfo {volume} {39}},\ \bibinfo {pages} {3207} (\bibinfo {year} {1989})}\BibitemShut {NoStop}%
\bibitem [{\citenamefont {Jaeckel}\ and\ \citenamefont {Spannowsky}(2016)}]{Jaeckel:2015jla}%
  \BibitemOpen
  \bibfield  {author} {\bibinfo {author} {\bibfnamefont {J.}~\bibnamefont {Jaeckel}}\ and\ \bibinfo {author} {\bibfnamefont {M.}~\bibnamefont {Spannowsky}},\ }\bibfield  {title} {\bibinfo {title} {{Probing MeV to 90 GeV axion-like particles with LEP and LHC}},\ }\href {https://doi.org/10.1016/j.physletb.2015.12.037} {\bibfield  {journal} {\bibinfo  {journal} {Phys. Lett. B}\ }\textbf {\bibinfo {volume} {753}},\ \bibinfo {pages} {482} (\bibinfo {year} {2016})},\ \Eprint {https://arxiv.org/abs/1509.00476} {arXiv:1509.00476 [hep-ph]} \BibitemShut {NoStop}%
\bibitem [{\citenamefont {Dolan}\ \emph {et~al.}(2017)\citenamefont {Dolan}, \citenamefont {Ferber}, \citenamefont {Hearty}, \citenamefont {Kahlhoefer},\ and\ \citenamefont {Schmidt-Hoberg}}]{Dolan:2017osp}%
  \BibitemOpen
  \bibfield  {author} {\bibinfo {author} {\bibfnamefont {M.~J.}\ \bibnamefont {Dolan}}, \bibinfo {author} {\bibfnamefont {T.}~\bibnamefont {Ferber}}, \bibinfo {author} {\bibfnamefont {C.}~\bibnamefont {Hearty}}, \bibinfo {author} {\bibfnamefont {F.}~\bibnamefont {Kahlhoefer}},\ and\ \bibinfo {author} {\bibfnamefont {K.}~\bibnamefont {Schmidt-Hoberg}},\ }\bibfield  {title} {\bibinfo {title} {{Revised constraints and Belle II sensitivity for visible and invisible axion-like particles}},\ }\href {https://doi.org/10.1007/JHEP12(2017)094} {\bibfield  {journal} {\bibinfo  {journal} {JHEP}\ }\textbf {\bibinfo {volume} {12}},\ \bibinfo {pages} {094}},\ \bibinfo {note} {[Erratum: JHEP 03, 190 (2021)]},\ \Eprint {https://arxiv.org/abs/1709.00009} {arXiv:1709.00009 [hep-ph]} \BibitemShut {NoStop}%
\bibitem [{\citenamefont {Caputo}\ \emph {et~al.}(2022)\citenamefont {Caputo}, \citenamefont {Janka}, \citenamefont {Raffelt},\ and\ \citenamefont {Vitagliano}}]{Caputo:2022mah}%
  \BibitemOpen
  \bibfield  {author} {\bibinfo {author} {\bibfnamefont {A.}~\bibnamefont {Caputo}}, \bibinfo {author} {\bibfnamefont {H.-T.}\ \bibnamefont {Janka}}, \bibinfo {author} {\bibfnamefont {G.}~\bibnamefont {Raffelt}},\ and\ \bibinfo {author} {\bibfnamefont {E.}~\bibnamefont {Vitagliano}},\ }\bibfield  {title} {\bibinfo {title} {{Low-Energy Supernovae Severely Constrain Radiative Particle Decays}},\ }\href {https://doi.org/10.1103/PhysRevLett.128.221103} {\bibfield  {journal} {\bibinfo  {journal} {Phys. Rev. Lett.}\ }\textbf {\bibinfo {volume} {128}},\ \bibinfo {pages} {221103} (\bibinfo {year} {2022})},\ \Eprint {https://arxiv.org/abs/2201.09890} {arXiv:2201.09890 [astro-ph.HE]} \BibitemShut {NoStop}%
\bibitem [{\citenamefont {Waites}\ \emph {et~al.}(2023)\citenamefont {Waites}, \citenamefont {Thompson}, \citenamefont {Bungau}, \citenamefont {Conrad}, \citenamefont {Dutta}, \citenamefont {Huang}, \citenamefont {Kim}, \citenamefont {Shaevitz},\ and\ \citenamefont {Spitz}}]{Waites:2022tov}%
  \BibitemOpen
  \bibfield  {author} {\bibinfo {author} {\bibfnamefont {L.}~\bibnamefont {Waites}}, \bibinfo {author} {\bibfnamefont {A.}~\bibnamefont {Thompson}}, \bibinfo {author} {\bibfnamefont {A.}~\bibnamefont {Bungau}}, \bibinfo {author} {\bibfnamefont {J.~M.}\ \bibnamefont {Conrad}}, \bibinfo {author} {\bibfnamefont {B.}~\bibnamefont {Dutta}}, \bibinfo {author} {\bibfnamefont {W.-C.}\ \bibnamefont {Huang}}, \bibinfo {author} {\bibfnamefont {D.}~\bibnamefont {Kim}}, \bibinfo {author} {\bibfnamefont {M.}~\bibnamefont {Shaevitz}},\ and\ \bibinfo {author} {\bibfnamefont {J.}~\bibnamefont {Spitz}},\ }\bibfield  {title} {\bibinfo {title} {{Axionlike particle production at beam dump experiments with distinct nuclear excitation lines}},\ }\href {https://doi.org/10.1103/PhysRevD.107.095010} {\bibfield  {journal} {\bibinfo  {journal} {Phys. Rev. D}\ }\textbf {\bibinfo {volume} {107}},\ \bibinfo {pages} {095010} (\bibinfo {year} {2023})},\ \Eprint {https://arxiv.org/abs/2207.13659} {arXiv:2207.13659 [hep-ph]} \BibitemShut
  {NoStop}%
\bibitem [{\citenamefont {Beranek}\ \emph {et~al.}(2013)\citenamefont {Beranek}, \citenamefont {Merkel},\ and\ \citenamefont {Vanderhaeghen}}]{Beranek:2013yqa}%
  \BibitemOpen
  \bibfield  {author} {\bibinfo {author} {\bibfnamefont {T.}~\bibnamefont {Beranek}}, \bibinfo {author} {\bibfnamefont {H.}~\bibnamefont {Merkel}},\ and\ \bibinfo {author} {\bibfnamefont {M.}~\bibnamefont {Vanderhaeghen}},\ }\bibfield  {title} {\bibinfo {title} {{Theoretical framework to analyze searches for hidden light gauge bosons in electron scattering fixed target experiments}},\ }\href {https://doi.org/10.1103/PhysRevD.88.015032} {\bibfield  {journal} {\bibinfo  {journal} {Phys. Rev. D}\ }\textbf {\bibinfo {volume} {88}},\ \bibinfo {pages} {015032} (\bibinfo {year} {2013})},\ \Eprint {https://arxiv.org/abs/1303.2540} {arXiv:1303.2540 [hep-ph]} \BibitemShut {NoStop}%
\bibitem [{\citenamefont {Gninenko}\ \emph {et~al.}(2019)\citenamefont {Gninenko}, \citenamefont {Kirpichnikov},\ and\ \citenamefont {Krasnikov}}]{Gninenko:2018ter}%
  \BibitemOpen
  \bibfield  {author} {\bibinfo {author} {\bibfnamefont {S.~N.}\ \bibnamefont {Gninenko}}, \bibinfo {author} {\bibfnamefont {D.~V.}\ \bibnamefont {Kirpichnikov}},\ and\ \bibinfo {author} {\bibfnamefont {N.~V.}\ \bibnamefont {Krasnikov}},\ }\bibfield  {title} {\bibinfo {title} {{Probing millicharged particles with NA64 experiment at CERN}},\ }\href {https://doi.org/10.1103/PhysRevD.100.035003} {\bibfield  {journal} {\bibinfo  {journal} {Phys. Rev. D}\ }\textbf {\bibinfo {volume} {100}},\ \bibinfo {pages} {035003} (\bibinfo {year} {2019})},\ \Eprint {https://arxiv.org/abs/1810.06856} {arXiv:1810.06856 [hep-ph]} \BibitemShut {NoStop}%
\bibitem [{\citenamefont {Tsai}(1974)}]{Tsai:1973py}%
  \BibitemOpen
  \bibfield  {author} {\bibinfo {author} {\bibfnamefont {Y.-S.}\ \bibnamefont {Tsai}},\ }\bibfield  {title} {\bibinfo {title} {{Pair Production and Bremsstrahlung of Charged Leptons}},\ }\href {https://doi.org/10.1103/RevModPhys.46.815} {\bibfield  {journal} {\bibinfo  {journal} {Rev. Mod. Phys.}\ }\textbf {\bibinfo {volume} {46}},\ \bibinfo {pages} {815} (\bibinfo {year} {1974})},\ \bibinfo {note} {[Erratum: Rev.Mod.Phys. 49, 421--423 (1977)]}\BibitemShut {NoStop}%
\bibitem [{\citenamefont {Helm}(1956)}]{Helm:1956zz}%
  \BibitemOpen
  \bibfield  {author} {\bibinfo {author} {\bibfnamefont {R.~H.}\ \bibnamefont {Helm}},\ }\bibfield  {title} {\bibinfo {title} {{Inelastic and Elastic Scattering of 187-Mev Electrons from Selected Even-Even Nuclei}},\ }\href {https://doi.org/10.1103/PhysRev.104.1466} {\bibfield  {journal} {\bibinfo  {journal} {Phys. Rev.}\ }\textbf {\bibinfo {volume} {104}},\ \bibinfo {pages} {1466} (\bibinfo {year} {1956})}\BibitemShut {NoStop}%
\end{thebibliography}%

\end{document}